\documentclass[11pt]{article}
\pdfoutput=1
\usepackage[utf8]{inputenc}
\usepackage[english]{babel}
\usepackage{scrextend}
\usepackage{jheppub} 
\usepackage{mathtools,amsthm}
\usepackage{tikz}
\usepackage{xcolor}
\usepackage{enumitem}
\usepackage{comment}
\usepackage{mathrsfs}
\usepackage{braket}
\deffootnote{1.5em}{0em}{\thefootnotemark\ \ }
\DeclarePairedDelimiter{\abs}{\lvert}{\rvert}

\graphicspath{{./}{dS3_OTOCs_final_draft/}}
\definecolor{webgreen}{rgb}{0, 0.55, 0}
\definecolor{webblue}{rgb}{0.2, 0.2, 0.8}
\definecolor{webred}{rgb}{0.7, 0., 0.}
\definecolor{darkgreen}{rgb}{0,0.5,0}

\usepackage{bbold}

\def\tdb{\textcolor{\darkblue}}

\def\tred{\textcolor{red}}

\excludecomment{excludedsection}
\newcommand{\me}{\mathcal{E}}
\newcommand{\mbc}{\mathbb{C}}

\def\darkgreen{green!50!black}
\def\ii{{\mathrm i}}
\def\i{\mathrm{i}}
\global\long\def\dd{{\rm d}}%

\def\i{\mathrm{i}}
\global\long\def\pp{\prime}%
\def\i{{\rm i}}
\def\bea{\begin{eqnarray}}
\def\eea{\end{eqnarray}}
\newcommand{\slt}{$\TT{SL}(2,\mathbb{C})$}

\newcommand{\ca}{\mathcal}
\newcommand{\LL}{\left}
\newcommand{\RR}{\right}
\newcommand{\TT}{\text}

\def\sfq{{\mathsf q}}

\newcommand{\be}{\begin{equation}}

\def\darkblue{blue!50!black}
\def\darkred{red!80!black}
\def\darkgreen{green!40!black}
\usetikzlibrary{decorations.pathmorphing}
\definecolor{vertexgreen}{RGB}{30,155,82}
\definecolor{plaquettered}{RGB}{211,43,49}
\tikzset{
  edge/.style={draw=black!70,line width=0.65pt,line cap=round,line join=round},
  vertex/.style={draw=vertexgreen,line width=1.5pt,line cap=round,line join=round},
  plaquette/.style={draw=plaquettered,line width=1.5pt,line cap=round,line join=round}
}
\tikzset{
    partial ellipse/.style args={#1:#2:#3}{
        insert path={+ (#1:#3) arc (#1:#2:#3)}
    }
}
\usetikzlibrary{patterns}

\def\d{{\rm d}}
\newcommand{\ee}{\end{equation}}

\newcommand{\sixj}[6]{\biggl\{\!\mbox{$\begin{array}{ccc} #1 \! & #2 \! & #3 \\[0mm]  #4  & #5  & #6  \end{array}$}\!\biggr\}}
\newcommand{\HHCapSaddle}[1][0.60]{%
  \vcenter{\hbox{\scalebox{#1}{%
\begin{tikzpicture}[
  x=1.08cm,y=.73cm,
  font=\small,
  line cap=round,line join=round,
  outline/.style={draw=hhOutline,line width=0.85pt},
  guide/.style={draw=hhGuide,line width=0.55pt},
  legtwo/.style={draw=red,line width=1.1pt},  
  legone/.style={draw=black,line width=1.3pt},
  annotation/.style={text=hhOutline,align=left},
  anchorpoint/.style={circle,fill=hhLeg,inner sep=1.65pt}
]
  \def\R{1.9}
  \def\H{3.65}
  \def\E{0.36}
  \coordinate (pole) at (0,-\R);
  \coordinate (P1) at ({\R*cos(226)},{\H+\E*sin(226)});
  \coordinate (P2) at (0,{\H-\E});
  \coordinate (P3) at ({\R*cos(314)},{\H+\E*sin(314)});
  \path[fill=hhEuclidean]
    (-\R,0) arc[start angle=180,end angle=360,radius=\R]
    arc[start angle=0,end angle=180,x radius=\R,y radius=\E]
    -- cycle;
  \path[fill=hhLorentzian]
    (-\R,0) -- (-\R,\H)
    arc[start angle=180,end angle=0,x radius=\R,y radius=\E]
    -- (\R,0)
    arc[start angle=0,end angle=-180,x radius=\R,y radius=\E]
    -- cycle;
  \draw[outline]
    (-\R,0) arc[start angle=180,end angle=360,radius=\R];
  \draw[outline] (-\R,0) -- (-\R,\H);
  \draw[outline] (\R,0) -- (\R,\H);
  \draw[guide,dash pattern=on 2.2pt off 2.1pt]
    (-\R,0) arc[start angle=180,end angle=0,x radius=\R,y radius=\E];
  \draw[guide]
    (-\R,0) arc[start angle=180,end angle=360,x radius=\R,y radius=\E];

  \draw[outline,dash pattern=on 2.7pt off 2.1pt]
    (-\R,\H) arc[start angle=180,end angle=0,x radius=\R,y radius=\E];
  \draw[outline]
    (-\R,\H) arc[start angle=180,end angle=360,x radius=\R,y radius=\E];
  \draw[legone]
    (pole) .. controls (-0.25,-1.62) and (-1.10,-1.04) .. (-1.23,-0.20)
    .. controls (-1.32,0.83) and (-1.32,2.48) .. (P1);
  \draw[legtwo] (pole) -- (P2);
  \draw[legone]
    (pole) .. controls (0.25,-1.62) and (1.10,-1.04) .. (1.23,-0.20)
    .. controls (1.32,0.83) and (1.32,2.48) .. (P3);
  \foreach \i in {1,2,3}{ \node[anchorpoint] at (P\i) {}; \node[text=hhLeg,anchor=south,inner sep=2pt,black]   at ($(P\i)+(0,0.09)$) {{$z_{\i}$} 
  };}
  \node[annotation,align=center] at (0,{\H+0.83})
    {\large $\mathscr I^+$};
  \node[annotation,align=center,red] at (.2,1)
    {\large \ $s_2$};
  \node[annotation,align=center] at (-1.1,1)
    {\large \ $s_1$};
  \node[annotation,align=center] at (1.1,1)
    {\large $s_3$\ };
  \fill[white] (pole) circle[radius=0.105];
  \draw[draw=hhOutline,line width=1.45pt]
    ($(pole)+(-0.083,-0.083)$) -- ($(pole)+(0.083,0.083)$)
    ($(pole)+(-0.083,0.083)$) -- ($(pole)+(0.083,-0.083)$);
  \draw[guide] (\R,1.84) -- (2.45,1.84);
  \node[annotation,anchor=west] at (2.52,1.84)
    {\large $\mathrm{dS}_3$};
  \draw[guide] (\R,0) -- (2.45,0);
  \node[annotation,anchor=west] at (2.52,0)
    {\large   $S^2$};
  \draw[guide] ({\R*cos(306)},{\R*sin(306)}) -- (2.05,-1.53);
  \node[annotation,anchor=west] at (2.22,-1.6)
    {\large $\tfrac12 S^3$};
  \draw[guide,-{Stealth[length=2.1mm,width=1.45mm]}](-2.17,1) -- (-2.17,2.5);
  \node[text=hhOutline,rotate=90,anchor=south]
    at (-2.2,1.88) {\large $\tau$};
\end{tikzpicture}
  }}}%
}
\def\ca{\mathcal}
\usepackage{comment}
\usepackage{simpler-wick}

\definecolor{hhOutline}{HTML}{34434B}
\definecolor{hhLorentzian}{HTML}{EAF2F6}
\definecolor{hhEuclidean}{HTML}{F4E8D6}
\definecolor{hhLeg}{HTML}{96413D}
\definecolor{hhGuide}{HTML}{8B959B}
\usetikzlibrary{arrows.meta}
\usetikzlibrary{arrows.meta,decorations.markings,calc}
\tikzset{snake it/.style={decorate, decoration=snake}}

\def\mbc{}

\def\is{\! &  =  &  }

\def\spc{\hspace{1pt}}
\def\nspc{\hspace{-.5pt}}
\def\smpc{\hspace{.5pt}}
\def\sfq{\mathsf{q}}

\def\LL{\left}
\def\RR{\right}

\def\darkblue{blue!90!black}

\def\darkred{red!60!black}

\definecolor{particleblue}{RGB}{30,103,190}
\newif\ifwiggles
\wigglestrue
\tikzset{
  observer/.style={
    draw=black,
    line width=1.25pt,
    line cap=round
  },
  particle/.style={
    draw=blue,
    line width=0.95pt,
    line cap=round,
    line join=round
  },
  particletwo/.style={
    draw=red,
    line width=0.95pt,
    line cap=round,
    line join=round
  },
  particleALT/.style={
    draw=\darkblue,
    line width=0.95pt,
    line cap=round,
    line join=round
  },
  panel label/.style={
    font=\small,
    anchor=north,
    inner sep=0pt
  },
  pole label/.style={
    font=\small,
    anchor=south,
    inner sep=0pt
  }
}
\ifwiggles
  \tikzset{particle/.append style={
    decorate,
    decoration={snake,amplitude=1.45pt,segment length=7pt,
                pre length=0pt,post length=0pt}
  }}
  \tikzset{particletwo/.append style={
    decorate,
    decoration={snake,amplitude=1.45pt,segment length=7pt,
                pre length=0pt,post length=0pt}
  }}
  \tikzset{particleALT/.append style={
    decorate,
    decoration={snake,amplitude=1.45pt,segment length=7pt,
                pre length=0pt,post length=0pt}
  }}
\fi

\begin{document}
 \setlength{\parskip}{0.12cm} 

\title{\centering 
Diagrammatic rules for de Sitter worldline correlators:\\[2mm] Some positive news for static patch observers}
\author[a]{Dongyeob Kim,}

\author[a]{Tommaso Marini,}

\author[a]{Damiano Tietto,}

\author[a,b]{Herman Verlinde,}

\author[c]{Jiuci Xu}

\affiliation[a]{Department of Physics, Princeton University, Princeton, NJ 08544, USA}
\affiliation[b]{Leinweber Forum for Theoretical Physics, Princeton University, Princeton, NJ 08544, USA}
\affiliation[c]{Center for Theoretical Physics - a Leinweber Institute, Massachusetts Institute of Technology, Cambridge, MA 02139, USA}


\abstract{We formulate diagrammatic rules for computing time-ordered and out-of-time-ordered scattering amplitudes in 3D de Sitter spacetime describing the emission and absorption of scalar particles by an observer. The observer is modeled by a dynamical worldline with a clock. The rules follow uniquely from SL(2,$\mathbb{C}$) symmetry and the split representation of de Sitter Green functions. The elementary units from which the TOCs and OTOCs are assembled are the antipodal Green function, the three point couplings and the crossing kernel. We determine that the natural holographic screen on which the candidate dual quantum theory lives is placed halfway between the north and south pole observers.
We apply our formalism to prove that the OTOC satisfies the positivity bound. We explain why our  setup and choice of holographic screen evade previous no-go results. A key ingredient in the proof is that the crossing kernel is unitary on the Hilbert space spanned by all SL(2,$\mathbb{C}$) representations. 
}

\maketitle

\newpage 

\section{Introduction}
\label{sec:introduction}
\vspace{-1mm}

De Sitter space has no asymptotic timelike boundary on which to anchor an experiment. A bulk coordinate does not specify a physical
insertion by itself: the insertion must be defined relative to a
reference system. An observer worldline provides such a reference frame and its study has revealed useful structures in static-patch propagators~\cite{Anninos_2012} and in algebras of
gravitationally dressed observables~\cite{Chandrasekaran:2022cip,Witten:2023xze}.

In static patch de Sitter holography, one starts with the experiments available to the geodesic observer: the emission of one or more particles, their 
propagation and interaction via the surrounding spacetime, and their subsequent
absorption. Correlation functions of these events should incorporate the backreaction on the quantum state of the observer and on the ambient geometry through which the particles propagate~\cite{Kolchmeyer:2024fly}. In this paper we will develop a combinatorial toolbox for computing such observer anchored correlation functions in 3D de Sitter spacetime. 
Our aim is to organize these correlation functions in a form that makes the geometry of the scattering process explicit.

At finite $G_N$, gravity remains dynamical at the observer's location and a worldline observatory does not come with a unique set of gravitational boundary conditions~\cite{Anninos:CosmologicalObservatories,Blommaert:ObserverQuantization}. One possible construction would be to
excise a small tubular neighborhood of the trajectory, retain the modes
on the resulting boundary, and eventually trace over them. In 3D this naturally leads to a description in
terms of a boundary CFT with complex central charge \cite{Verlinde:2024zrh, Collier:dS3}. Here we take a more direct and practical route and represent the observer by a pointlike heavy matter source, whose rest mass supplies the energy of the reference system. This leads to a
concrete prescription without the need for a complete dynamical theory of boundary modes. Here we focus on the $G_N\to 0$ limit, leaving the finite $G_N$ case to a forthcoming paper \cite{Verlinde:2026SYK}.

We denote an
invariant insertion of an operator that creates or annihilates a particle of spectral label $s$ by $\Phi_s(t)$. Here $t$ specifies the proper time on the observer's clock. This operator can change the observer energy and trajectory and its spectral matrix elements thus carry three representation labels: the particle mass and the energy of the observer before and after the event.
The basic correlation functions we will study are the two-point function and the time-ordered
and out-of-time-ordered four-point functions. As shown below, we consider three geometric settings, emission and absorption by a single observer, exchange diagrams between two antipodal observers, or Euclidean amplitudes with a circular observer trajectory.
\smallskip

\begin{tikzpicture}[x=1cm,y=1cm,xscale=-.88,yscale=.88]
  \path[use as bounding box] (-2.00,-2.38) rectangle (12.10,1.8);
  \begin{scope}
    \draw[observer] (0,0) circle[radius=1.4cm];
    \draw[particle] (220:1.4) -- (40:1.4);
    \fill[black] (220:1.4) circle[radius=1.7pt];
    \fill[black] ( 40:1.4) circle[radius=1.7pt];
    \node[panel label] at (0,-1.85) {(c) Euclidean observer};
  \end{scope}
  \begin{scope}[xshift=4.8cm,xscale=1.1,yscale=.9]
    \draw[observer] (-1,-1.55) -- (-1,1.55);
    \draw[observer] ( 1,-1.55) -- ( 1,1.55);
    \draw[particle] (-1,-0.95) -- (1,0.95);
    \fill[black] (-1,-0.95) circle[radius=1.7pt];
    \fill[black] ( 1, 0.95) circle[radius=1.7pt];
    \node[pole label] at (-1.25,0) {$N$};
    \node[pole label] at ( 1.25,0) {$S$};
    \node[panel label] at (0,-2) {(b) Pole-to-pole exchange};
  \end{scope}

  \begin{scope}[xshift=9.6cm,xscale=.95,yscale=.9]
    \draw[observer] (-0.65,-1.55) -- (-0.65,1.55);
    \draw[particle] (-0.65,-0.95)
      .. controls (.8,-0.95) and (.8,0.95) .. (-0.65,0.95);
    \fill[black] (-0.65,-0.95) circle[radius=1.5pt];
    \fill[black] (-0.65, 0.95) circle[radius=1.5pt];
    \node[panel label] at (0,-2) {(a) Single observer};
  \end{scope}
\end{tikzpicture}

\newcommand{\crossingDiagramWidth}{0.15\textwidth}
\newcommand{\crossingDiagramWidthf}{0.19\textwidth}

Similarly, out-of-time-ordered correlators (OTOCs) can be studied as one-sided real time  amplitudes~\cite{Shenker:2014cwa}, as finite temperature correlators along the thermal circle, or as a two-sided Lorentzian scattering  amplitude, as depicted below
\vspace{-1mm}
\begin{figure}[hbtp]
\centering
\raisebox{-5mm}{\begin{tikzpicture}[scale=.86]
  \path[use as bounding box] (-2.00,-2.38) rectangle (4.50,2.05);
  \begin{scope}[x=1cm,y=1cm,xscale=.95,yscale=-.95]
    \draw[observer] (-0.65,-1.7) -- (-0.65,1.7);
    \draw[particleALT] (-0.65,-1.35)
      .. controls (-1.8,-1.35) and (-1.8,0.55) .. (-0.65,0.55);
    \draw[particletwo] (-0.65,-0.55)
      .. controls (-1.8,-0.55) and (-1.8,1.35) .. (-0.65,1.35);
    \fill[black] (-0.65,-0.55) circle[radius=1.5pt];
    \fill[black] (-0.65, 0.55) circle[radius=1.5pt];
    \fill[black] (-0.65,-1.35) circle[radius=1.5pt];
    \fill[black] (-0.65, 1.35) circle[radius=1.5pt];
  \end{scope}
   \begin{scope}[xshift=3.5cm,xscale=1,yscale=1]
    \draw[observer] (0,0) circle[radius=1.4cm];
    \draw[particletwo] (225:1.4) -- (45:1.4);
    \draw[particleALT] (135:1.4) -- (315:1.4);
    \fill[black] (45:1.4) circle[radius=1.5pt];
    \fill[black] (135:1.4) circle[radius=1.5pt];
    \fill[black] (225:1.4) circle[radius=1.5pt];
    \fill[black] (315:1.4) circle[radius=1.5pt];
  \end{scope}
\end{tikzpicture}}~~~~~~~~~~~~~~~\begin{tikzpicture}[xscale=-.68,yscale=.58]
    \draw (6.5,-1.5) node {\tred{\small $\Phi_s$}};
\draw (1.5,2.5) node {\tred{\small $\Phi_s$}};
\draw (6.5,2.5) node {\tdb{\small $\Phi_{s'}$}};
\draw (1.5,-1.5) node {\tdb{\small $\Phi_{s'}$}};
\draw[thick,\darkblue] (2,-2) -- (6,-2);
\draw[thick,\darkblue] (2,3) -- (6,3);
\draw[very thick,black] (2,-2) -- (2,3);
\draw[very thick,black] (6,-2) -- (6,3);
\draw[very thick,red] (6,-1.6) -- (2,2.6);
\draw[very thick,blue] (2,-1.6) -- (6,2.6);
\draw[thick,->,\darkblue] (4,.5) -- (5,1.55);
\draw[thick,->,\darkblue] (2,-1.6) -- (3,-.55);
\draw[thick,->,red] (6,-1.6) -- (5,-.55);
\draw[thick,->,red] (4,.5) -- (3,1.55);
\draw[thick,dashed,\darkgreen] (2,-2) -- (4.25,0.25);
\draw[thick,dashed,\darkgreen] (6,-2) -- (3.75,0.25);
\draw[thick,dashed,\darkgreen] (3.75,.75) -- (6,3);
\draw[thick,dashed,\darkgreen] (2,3) -- (4.25,0.75);
    \fill[black] (6,-1.6) circle[radius=1.75pt];
    \fill[black] (6,2.6) circle[radius=1.75pt];
    \fill[black] (2,2.6) circle[radius=1.75pt];
    \fill[black] (2,-1.6) circle[radius=1.75pt];
\end{tikzpicture}\quad
  \end{figure}
  \vspace{-4mm}
 
  \noindent
  As shown on the right, the OTOC can be analytically continued to an amplitude of two pairs of operators $\tred{\Phi_s}$ and $\tdb{\Phi_{s'}}$, describing the exchange of two particles between the north and south observers. The gravitational backreaction of the particle trajectories connecting the $\tred{\Phi_s}$ and $\tdb{\Phi_{s'}}$ pairs leads to an elongation of the de Sitter Penrose diagram~\cite{Hotta:1992qy,Leblond:2002ns}, thus enabling the particles to reach their destination within finite time~\cite{Aalsma:2021kle}. This characteristic property of the de Sitter horizon leads to an apparent obstruction to finding a straightforward realization of static patch de Sitter holography \cite{Chen:2026boh,Harlow:2026pwe,Cui:2026bcd,Milekhin:2026tbi}.

 In static patch holography one commonly starts from the premise that the dual microscopic theory is placed at the worldline of the observer~\cite{Anninos_2012,Chandrasekaran:2022cip,Harlow:2026pwe,Kolchmeyer:2024fly,Cui:2026bcd,Milekhin:2026tbi}. This is a natural starting hypothesis since the notion of the static patch is observer dependent, hence it is logical that the observer location plays a preferred role in the holographic dictionary. 
 In this setup, the observer worldline and the microscopic theory would share the same location and time coordinate, and the two point function 
\bea
           G_s(t_{12}) 	& \equiv {\rm Tr}\bigl(\tdb{\wick{\c1 \Phi_{s}(t_{1}) \c1 \Phi_{s}(t_{2})}}\bigr)
\eea
of two microscopic operators separated by time $t_{12}$ would map to a one-sided two-point function at the same proper time separation along the observer worldline.
The tension with this conjecture emerges in the four-point function  \cite{Chen:2026boh,Harlow:2026pwe,Milekhin:2026tbi,Cui:2026bcd}. At an AdS black hole horizon, the time delay produced by a shockwave causes the regularized OTOC to fall below its disconnected value, the product of two two-point functions~\cite{Shenker:2014cwa}. At a de Sitter horizon, a homogeneous positive-energy shockwave produces a time advance~\cite{Hotta:1992qy,Aalsma:2021kle,anegawa2023shockwavesdelayhyperfast}. The leading correction then has the opposite sign, and the regularized worldline OTOC initially rises above its disconnected value. This behavior is called \emph{anti-scrambling}.
The worldline trace conjecture would require the microscopic OTOC to exhibit the same initial growth, which conflicts with trace positivity under the analyticity assumptions of the chaos-bound argument~\cite{Maldacena:2015waa}. Related obstructions to cyclicity and to the KMS condition are discussed in~\cite{Chen:2026boh,Cui:2026bcd}.

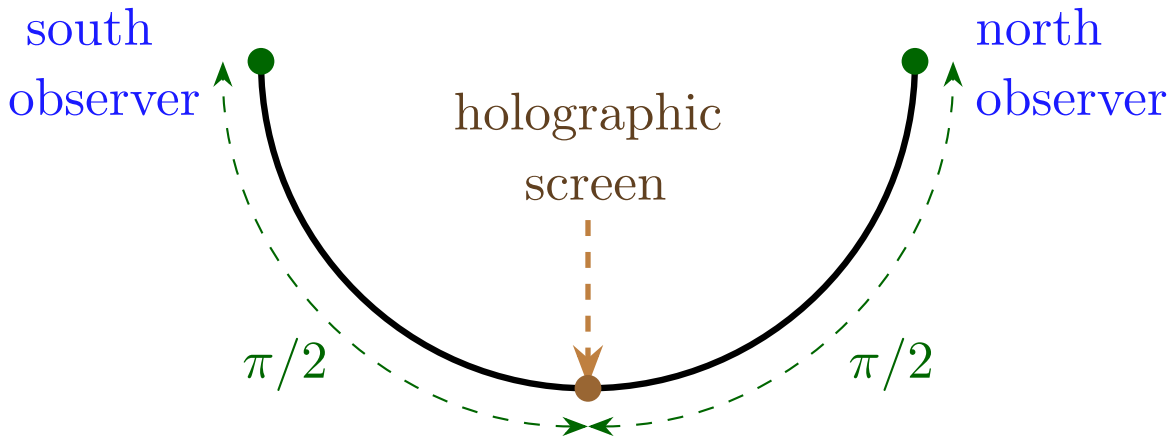
\begin{figure}[t]\centering
\begin{tikzpicture}[scale=2.1,>=Stealth,font=\small]
 \label{fig:screen}
 \begin{scope}
  \draw[black,line width=1.2pt] (180:1.03) arc[start angle=180,end angle=360,radius=1.03];
  \coordinate (W1) at (0:1.05);
  \coordinate (W3) at (180:1.05);
  \coordinate (V2) at (90:1.05);
  \coordinate (V4) at (270:1.08);
  \draw[brown,->,dashed, line width=1.0pt] (0,-.5)--(270:1.02);
  \draw[\darkgreen,dashed,<->] (270:1.15) arc[start angle=270,end angle=360,radius=1.15];
  \draw[\darkgreen,dashed,<->] (270:1.15) arc[start angle=270,end angle=180,radius=1.15];
  \node[\darkgreen] at (315:1.35) { $\pi/2$}; 
  \node[\darkgreen] at (225:1.35) { $\pi/2$};
  \foreach \a in {0,180} \fill[\darkgreen] (\a:1.03) circle (1.2pt);
  \foreach \a in {270} \fill[brown!80!black] (\a:1.03) circle (1.2pt);
  \node[brown!50!black,align=left,anchor=south] at (0,-.5) {\small holographic\\ \ \  \ \ screen};
\node[blue,opacity=.9,align=left,anchor=west] at (1.1,0) {\small \  north\\ \ observer};
\node[blue,opacity=.9,align=left,anchor=east] at (-1.1,0) {\small \  south\\  observer\ \ };
 \end{scope}
 \end{tikzpicture}
 \caption{The holographic screen is displaced by a $\pi/2$ Euclidean time evolution relative to the location of the observers at the north and south pole.}
 \label{fig:holoscreen}
  \vspace{-3mm}
   \end{figure}

The {dS/SYK holographic dictionary} put forward in \cite{Narovlansky:2023lfz} contains an important clue for how to evade this obstruction.  The worldline trace conjecture places both insertions on a single observer's worldline, whereas the dS/SYK proposal identifies the microscopic two-point function at infinite temperature with the {\it antipodal} two-point function in dS$_3$.
A de Sitter Green function behaves as a thermal propagator with inverse temperature~$\beta = 2\pi$~\cite{Gibbons:1977mu}. The same-sided and antipodal Green functions 
$G_P(t)$ and $G_A(t)$ are thus related via a $\beta/2 = \pi$ shift 
\bea
\label{eq:green-time-shift}
G_P(t) \is  G_A(t\nspc +\nspc \ii  \pi)
\eea
in Euclidean time. This suggests that we should think of the microscopic dual theory as living halfway through the thermal half-circle that prepares the dS$_3$ vacuum state \cite{Narovlansky:2023lfz}, as indicated in figure \ref{fig:holoscreen}.
 As we will show, this modification of the standard dictionary is sufficient to explain how the apparent anti-scrambling behavior can preserve the positivity bound. 
   
\subsection*{Diagrammatic rules}
\label{sec:intro:rules}

\vspace{-1mm}

In sections \ref{sec:invariant_operator} and \ref{sec:time-ordered-amplitudes} we will develop a geometric and diagrammatic toolbox for computing correlation functions anchored on the worldline of an observer in 3D de Sitter spacetime, with the goal of obtaining concrete quantitative insights into the principles that govern worldline holography. We will work in the probe limit, in which the gravitational backreaction on the spacetime geometry can be ignored.  In this limit, the observer anchored correlation functions form a network of massive propagators, with the positions of its vertices integrated over.
We will show how this network can be evaluated by exploiting the symmetries of the problem.
Throughout the paper, we will use de Sitter units with $\ell_{\rm dS} = 1$.

 A key step in our analysis is the treatment of the propagators through the so-called split representation~\cite{Sleight:2019hfp,Loparco:2023rug,Goto:2026ipq}, explained in section \ref{sec:invariant_operator}. This treatment will enable us to bypass subtleties due to UV divergences when endpoints of propagators coincide. The resulting explicit expressions for the amplitudes can be summarized in the form of simple combinatorial energy space rules, in the spirit of \cite{Mertens_2017,Berkooz:2018jqr}. The ingredients are a spectral measure, propagation
along each observer segment, a trivalent weight at each operator insertion, and a crossing kernel when matter lines cross. We now give a summary of the diagrammatic rules.

The key step is that wavefunctions and propagators of particles of a given mass in 3D de Sitter space are fully categorized by representations of the SL(2,$\mathbb{C}$) isometry group. General SL(2,$\mathbb{C}$) representations are labeled by a continuous spin $s \in\mathbb{R}$ and a half-integer spin $n$ with $n\in \mathbb{Z}/2$. It is useful to combine the two into a single complex label $s- \i n/2$. 
To write the rules, we introduce the \slt{} Plancherel measure 
on the space of representations~\cite{Ismagilov2007RacahOperators,Derkachev:2019bcl, Derkachov_2022}
\bea
\mu\Big(s-\frac{ \i n}{2}\Big) = {n^2 + 4 s^2}\,.
\eea 
Below, we will often restrict to spinless particles with 
 $m_s^2=\Delta_s(2-\Delta_s)=1+4s^2$ transforming in the principal series representations with $n=0$, and make use of the shadow invariance to further restrict $s \in \mathbb{R}_+$. We associate a diagram to every correlator by drawing the matter particle's and observer's worldlines and assign an energy $\mathcal{E}(s) = m_s = \sqrt{1+4s^2}$ to each observer leg. We will usually consider the regime where $s\gg 1$ and we can set $\mathcal{E}(s) = 2s$. The procedure for evaluating the diagram is as follows:
\begin{itemize}
 \item We assign to each propagator a factor\footnote{Here we use the short-hand notation $f(a\pm b) = f(a+b)f(a-b)$.} 
\bea\label{eq:propagator}
\vcenter{\hbox{%
\resizebox{!}{0.09\textwidth}{%
\begin{tikzpicture}[
    x=0.75pt,
    y=0.75pt,
    yscale=-1,
    line width=1.25pt,
    every node/.style={font=\Large, inner sep=0.75pt}
]
    \path[use as bounding box] (-15,-35) rectangle (15,35);
   \draw (0,-42) -- (0,42);
    \node[anchor=east] at (-4,0)  {$s$};
\end{tikzpicture}%
}%
}}
= \;\; \frac{1}{\Gamma(1\pm 2 \i s)} \; \equiv \; \rho(s)
\eea
 \item Next we assign to each emission or absorption event a vertex factor
\bea\label{eq:vertex}
\vcenter{\hbox{%
\resizebox{!}{0.13\textwidth}{%
\begin{tikzpicture}[
    x=0.75pt,
    y=0.75pt,
    yscale=-1,
    line width=1.75pt,
    every node/.style={font=\Large, inner sep=0.75pt}
]
    \draw (0,-55) -- (0,55);
    \draw (0,0) -- (75,0);
    \fill (0,0) circle[radius=2pt];

    \node[anchor=east]  at (-7,-40) {$s_2$};
    \node[anchor=east]  at (-7,40)  {$s_1$};
    \node[anchor=south] at (48,-7)  {$s_3$};
\end{tikzpicture}%
}%
}}
\ = \ 
\sqrt{\Gamma_8(s_1,s_2,s_3)} 
\eea
with $\Gamma_8(s_1,s_2,s_3)$ given below in equation \eqref{eq:gammaeight}.
     \item Whenever we encounter a crossed pair of matter particle propagators, we uncross them via a crossing kernel which is the $\TT{SL}(2,\mathbb{C})$ $6j$-symbol, given in section \ref{sec:OTOC:exact}
\begin{equation}\label{eq:uncrossing}
\vcenter{\hbox{%
\resizebox{\crossingDiagramWidth}{!}
{%
\begin{tikzpicture}[
    x=0.75pt,
    y=0.75pt,
    yscale=-1,
    line width=1.25pt,
    every node/.style={font=\large, inner sep=0.75pt}
]
    \draw (0,-55) -- (0,55);

    \draw (0,35) -- (70,-35);
    \draw (0,-35) -- (30,-5);
    \draw (40,5) -- (70,35);

    \fill (0,-35) circle[radius=2pt];
    \fill (0,35) circle[radius=2pt];

    \node[anchor=south] at (-12,-40)  {$s_1$};
    \node[anchor=east]  at (-4.9,0)   {$s_4$};
    \node[anchor=north] at (-12,40)   {$s_3$};
    \node[anchor=west]  at (75,-35) {$s$};
    \node[anchor=west]  at (75,35)  {$s'$};
\end{tikzpicture}%
}%
}}\
= \ \sum_{n\in \mathbb{Z}} \int_0^{\infty}\! \d \mu(s_2- \mbox{$\frac {\i n} 2 $})\,
\sixj{s_1}{\, s_2\nspc -\nspc  \mbox{$\frac {\i n} 2$}}{\, s'}{s_3}{\, s_4}{\, s}
\quad
\vcenter{\hbox{%
\resizebox{\crossingDiagramWidthf}{!}{%
\begin{tikzpicture}[
    x=0.75pt,
    y=0.75pt,
    yscale=-1,
    line width=1.25pt,
    every node/.style={font=\Large, inner sep=0.75pt}
]
    \draw (0,-55) -- (0,55);
    \draw (0,-35) -- (70,-35);
    \draw (0,35) -- (70,35);

    \fill (0,-35) circle[radius=2pt];
    \fill (0,35) circle[radius=2pt];

    \node[anchor=south] at (-12,-40)  {$s_1$};
    \node[anchor=east]  at (-5,0)   {$s_2\nspc-\nspc \mbox{$\frac {\i n}{2}$}$};
    \node[anchor=north] at (-12,40)   {$s_3$};
    \node[anchor=west]  at (75,-35) {$s$};
    \node[anchor=west]  at (75,35)  {$s'$};
\end{tikzpicture}%
}%
}}
\quad\end{equation}
\item To evaluate the resulting TOC, we detach each uncrossed observer anchored matter propagator and form a ``bubble diagram''
\begin{equation}\label{eq:TOC removal}
\vcenter{\hbox{%
\resizebox{!}{0.18\textwidth}{%
\begin{tikzpicture}[
    x=0.75pt,
    y=0.75pt,
    yscale=-1,
    line width=1.25pt,
    every node/.style={font=\large, inner sep=0.75pt}
]
    \path[use as bounding box] (-25,-65) rectangle (80,65);

    \draw (0,-55) -- (0,55);
    \draw (0,-35) .. controls (50,-30) and (50,30) .. (0,35);

    \fill (0,-35) circle[radius=2pt];
    \fill (0,35) circle[radius=2pt];

    \node[anchor=east] at (-2,-48) {$s_1'$};
    \node[anchor=east] at (-2,0)   {$s_2$};
    \node[anchor=east] at (-2,48)  {$s_1$};
    \node[anchor=west] at (40,0)   {$s_3$};
\end{tikzpicture}%
}%
}}
=\
 \, \frac{\delta(s_1-s_1')}{\mu(s_1)}
\quad\qquad
\vcenter{\hbox{%
\resizebox{!}{0.19\textwidth}{%
\begin{tikzpicture}[
    x=0.75pt,
    y=0.75pt,
    yscale=-1,
    line width=1.25pt,
    every node/.style={font=\large, inner sep=0.75pt}
]
    \path[use as bounding box] (-25,-65) rectangle (155,65);

    \draw (38,0) circle[radius=38];
    \draw (38,-38) -- (38,38);
    \draw (-35,-45) -- (-35,45);

    \fill (38,-38) circle[radius=2pt];
    \fill (38,38) circle[radius=2pt];

    \node[anchor=east] at (17,0)   {$\ s_1$};
    \node[anchor=west] at (40,0)   {$s_2$};
    \node[anchor=west] at (79,0)   {$s_3$};
    \node[anchor=east] at (-40,0)  {$s_1$};
\end{tikzpicture}%
}%
}}
\quad \end{equation}
 \end{itemize}

\noindent
The bubble diagram is non-zero only if the vertices obey the fusion rules. Using the above rules, it evaluates to a fusion coefficient \eqref{eq:gammaeight}
\bea\label{eq:bubble}
\hspace{0.5 in}
\vcenter{\hbox{%
\resizebox{!}{0.123\textwidth}{%
\begin{tikzpicture}[
    x=0.75pt,
    y=0.75pt,
    scale=.9,
    line width=1pt,
    every node/.style={font=\small, inner sep=0.75pt}
]
    \draw (35,0) circle[radius=38];
    \draw (35,-38) -- (35,38);

    \fill (35,-38) circle[radius=2pt];
    \fill (35,38) circle[radius=2pt];

    \node[anchor=east] at (-4,0) {$s_1$};
    \node[anchor=west] at (15,0) {$s_2$};
    \node[anchor=west] at (53,0) {$s_3$};
\end{tikzpicture}%
}}}
\ \
=\ N_{123}
\,. \notag
\eea
The fusion coefficient is particularly simple between spinless principal series representations
\bea
N_{123} =
\Bigl(\; \prod_{i=1}^3\rho(s_i)\Bigr)\, \Gamma_{8}(s_1, s_2, s_3) = \frac{\Gamma\bigl(\frac{1}{2} \pm \i s_1 \pm \i  s_2 \pm \i  s_3 \bigr)}{\prod_{i=1}^3 \Gamma(1\pm 2\ii s_i)} \, .
 \label{eq:gammaeight}
\eea
The above diagrammatic rules follow directly from the split representation of the propagators and SL(2,$\mathbb{C}$) representation theory \cite{Derkachev:2019bcl}. They hold for generic bulk points and can thus be used inside any correlator.

The trivalent vertex and the $\TT{SL}(2, \mathbb{C})$ $6j$-symbol are the building blocks of worldline correlators in energy space. As we will see, correlators of the invariant operator defined in the next section can be obtained by Fourier transforming the energy space diagrams with respect to the observer energies conjugate to the proper time difference between particles emissions.
A segment of the observer trajectory stretching between two proper time instances $t_1$ and $t_2$ can then be expressed as
\bea
\notag\\[-2mm] \label{eq:propagator-two}
\raisebox{-8mm}{\begin{tikzpicture}[x=0.75pt, y=0.75pt, scale=.85, line width=1pt,
    every node/.style={font=\small, inner sep=0.75pt}
]
    \path[use as bounding box] (-15,-35) rectangle (15,35);
   \draw (0,-38) -- (0,38);
    \node[anchor=east] at (-4,35)  {$t_2$};
    \node[anchor=east] at (-4,-35)  {$t_1$};
    \fill (0,38) circle[radius=1.5pt];
    \fill (0,-38) circle[radius=1.5pt];
\end{tikzpicture}} \ \ = \ \ \int_0^\infty\!\!\!\d\mu(s)\, e^{-\i{\cal E}(s) (t_2-t_1)} \ \raisebox{-8mm}{\begin{tikzpicture}[
    x=0.75pt,
    y=0.75pt,
    scale=-.85,
    line width=1pt,
    every node/.style={font=\normalsize, inner sep=0.75pt}
]
    \path[use as bounding box] (-15,-35) rectangle (15,35);
   \draw (0,-40) -- (0,40);
    \node[anchor=west] at (-4,0)  {$s$}; 
\end{tikzpicture}}\\[-1mm] \notag
\eea
In sections \ref{sec:time-ordered-amplitudes} and \ref{sec:probe:OTOC} we use these results to compute time ordered (TOC) and out of time ordered correlators (OTOC) along the observer's worldline.

\smallskip

\subsection*{Positivity bound}
\vspace{-1mm}
In section \ref{sec:positivity} we compare our definition of the invariant OTOC obtained from our diagrammatic rules with the two observer centric amplitudes ${\cal F}_\pm$ derived from the de Sitter shockwave amplitude in \cite{Chen:2026boh}. We will find that the two shockwave amplitudes ${\cal F}_\pm$  can be expressed in terms of our invariant OTOC amplitude via 
\bea
\label{eq:basic-otoc}
{
{\mathcal F}_\pm(T) =
\textstyle {\mathcal F}_{\rm OTOC}(T\nspc \pm \nspc {\ii  \pi}/{2}) \, .
}
\eea
This imaginary time shift is the OTOC analog of the imaginary time shift \eqref{eq:green-time-shift} between the same-sided observer centric Green function and the microscopic antipodal Green function. 
Indeed, the invariant OTOC ${\mathcal F}_{\rm OTOC}$ does not correspond to an observer anchored amplitude. We will argue, based on our combinatorial rules, that the amplitude ${\mathcal F}_{\rm OTOC}$ is a natural candidate to be identified with an OTOC of the microscopic theory that should be placed on the holographic screen depicted in figure~\ref{fig:holoscreen}. We explain how this choice resolves the contradiction found in \cite{Chen:2026boh}. In particular, we will show that the basic OTOC \eqref{eq:basic-otoc} satisfies the Cauchy-Schwarz inequality 
and exhibits normal scrambling behavior
\bea
|{\mathcal F}_{\rm OTOC}(T)|  & \leq& |{\mathcal A}_{\rm TOC}(T)|,\quad \quad
|{\mathcal F}_{\rm OTOC}(T)| \, \leq\,  |{\mathcal {F}_{\rm OTOC}}(0)|, \quad \forall T \in \mathbb{R},
\eea
even though the reconstructed physical observer anchored OTOCs defined by the relation \eqref{eq:basic-otoc} do exhibit anti-scrambling behavior and seemingly violate positivity. However, as we will explain in section \ref{sec:positivity}, a careful definition of the relevant TOC amplitude shows that the positivity bound remains in place even for the reconstructed observer operators (see figure \ref{fig: strip-positivity}). A key ingredient in the proof is that the uncrossing relation \eqref{eq:uncrossing} is a unitary operation on the Hilbert space spanned by all SL(2,$\mathbb{C}$) representations.

\addtolength{\baselineskip}{.1mm}
\addtolength{\abovedisplayskip}{.5mm}
\addtolength{\belowdisplayskip}{.5mm}

\bigskip

\allowdisplaybreaks[1]

\setcounter{section}{1}
\section{Invariant operator and Hartle--Hawking vertex}
\label{sec:invariant_operator}
\vspace{-1mm}
In this section we define invariant operators for emission and absorption of particles along an observer worldline. We work in the probe limit in which both the particle and observer masses are negligibly small compared to $1/G_N$ so that gravitational backreaction can be neglected. The spacetime background is then given by global de Sitter space dS$_3$. We define an invariant operator by assigning a propagator to the observer worldline.  Using the split representation for de Sitter propagators, this procedure leads to the notion of a de Sitter invariant emission or absorption vertex, which we construct as a Hartle--Hawking contact state.

\subsection{A simple model for a de Sitter observer}
\label{sec:probe:operators}
\vspace{-1mm}

The observer's energy $\mathcal E$ is dual to a clock time variable $\mathcal T$~\cite{Chandrasekaran:2022cip,Witten:2023xze}. We postulate the  following reparametrization invariant worldline action of the observer
\bea
\label{eq:worldline-action}
    I_{\rm obs}=\frac 1 2 \int^1_{0}\!\!\dd u\, \left(e^{-1} {g_{\mu\nu}\dot{X}^{\mu}\dot{X}^{\nu}} +e\, m^{2}(\me) +\i\mathcal{T}\dot{\me}\right).
\eea
The variables $X^\mu$, $\mathcal E$, $\mathcal T$, and the einbein $e$ are all dynamical. We  fix the worldline reparameterization freedom by setting the einbein to $e = 2T $, where $T$ is the proper time along the worldline.
On worldline segments between events, the observer energy ${\mathcal E}$ is conserved. In a given energy eigensector ${\mathcal E}$,  the observer worldline action looks like that of a particle with mass  $m^2(\mathcal E)$.
The $T$ integral then projects onto states satisfying the on-shell condition 
\bea
g^{\mu\nu}P_\mu P_\nu - m^2(\mathcal{E}) = 0.
\eea
We label scalar particles as principal-series representations of the dS$_3$ isometry group~SL(2,$\mathbb{C})$
\bea
 \Delta_s= 1+2\i s ,\qquad
 m_s^2=\Delta_s(2-\Delta_s)=1+4s^2,
 \qquad s>0.
 \label{eq:probe:weights}
\eea
 The shadow representation with $\widetilde\Delta_s=2-\Delta_s$ describes a particle with the same mass. 
For convenience, we choose $m_s (\mathcal E) = \mathcal{E}$. 
We will mainly work in the regime where the observer mass obeys
$1\ll m(\mathcal E)\ll G_N^{-1}$, so that we can ignore gravitational backreaction and adopt the approximation $\mathcal E \simeq 2s$. For convenience, we will from here on denote the energy eigenvalues by their SL(2,$\mathbb{C})$ representation label $s$.

Let $\Pi_s$ denote the projection onto a given energy sector.
The total observer Hilbert space allows a spectral decomposition into energy eigensectors 
\bea
\mathbb{1} = \int \! \dd\mu(s) \, \Pi_s
\eea
with some suitable spectral measure $\d \mu(s) = \mu(s) \d s$ that we will determine later on.

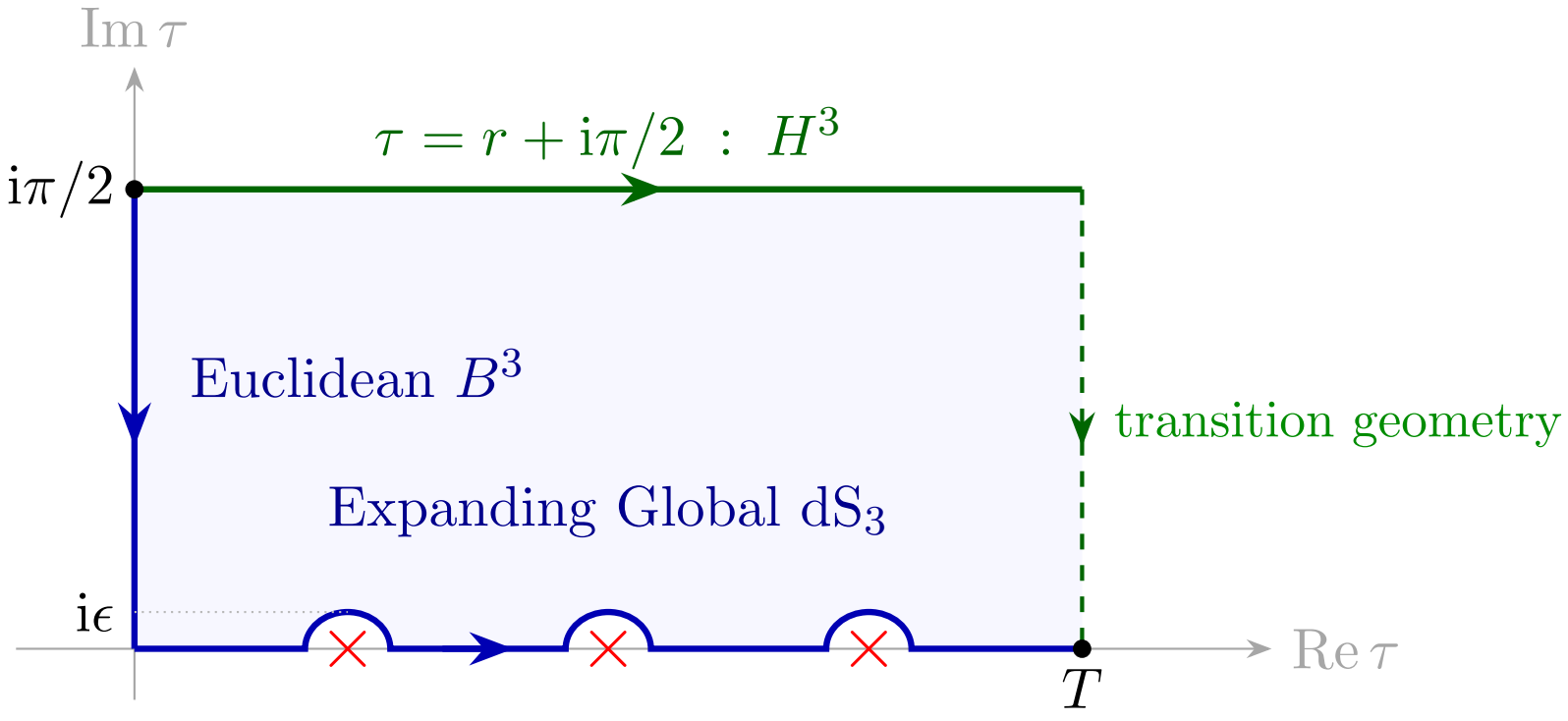
\begin{figure}[t]
\centering


\begin{tikzpicture}[
    x=1.45cm,y=1.25cm,scale =1.1,>=Stealth,
    directed/.style={
        postaction={decorate},
        decoration={markings,
            mark=at position 0.56 with {\arrow{Stealth}}
        }
    }
]
 \def\eps{0.18}

 \fill[blue!3]
     (0,0)
     --({0.9-\eps},0)
     arc[start angle=180,end angle=0,radius=\eps]
     --({2-\eps},0)
     arc[start angle=180,end angle=0,radius=\eps]
     --({3.1-\eps},0)
     arc[start angle=180,end angle=0,radius=\eps]
     --(4,0)
     --(4,2.25)
     --(0,2.25)
     --cycle;

 \draw[->,gray!70] (-0.5,0)--(4.8,0)
     node[right] {$\operatorname{Re}\tau$};
 \draw[->,gray!70] (0,-0.25)--(0,2.85)
     node[above] {$\operatorname{Im}\tau$};

 \draw[blue!70!black,very thick,directed]
     (0,2.25)--(0,0);

 \draw[blue!70!black,very thick]
     (0,0)
     --({0.9-\eps},0)
     arc[start angle=180,end angle=0,radius=\eps]
     --({2-\eps},0)
     arc[start angle=180,end angle=0,radius=\eps]
     --({3.1-\eps},0)
     arc[start angle=180,end angle=0,radius=\eps]
     --(4,0);

 \draw[blue!70!black,very thick,->]
     (1.3,0)--(1.6,0);

 \draw[green!40!black,very thick,directed]
     (0,2.25)--(4,2.25);
 \draw[green!40!black,thick,dashed,directed]
     (4,2.25)--(4,0);

 \foreach \s in {0.9,2,3.1}{
     \node[text=red,font=\Large,inner sep=0pt]
         at (\s,0) {$\times$};
 }

 \draw[gray!55,densely dotted] (0,\eps)--(0.9,\eps);
 \node[left] at (0,\eps) {$\i\epsilon$};

 \fill (0,2.25) circle (1.6pt);
 \fill (4,0) circle (1.6pt);

 \node[left] at (0,2.25) {$\i\pi/2$};
 \node[below] at (4,0) {$T$};

 \node[above,text=green!40!black] at (2,2.25)
     {$\tau=r+\i\pi/2\;:\;H^3$};
 \node[above,text=blue!55!black] at (2,0.45)
     {Expanding Global dS$_3$};
 \node[right,text=blue!55!black,align=left] at (0.15,1.35)
     {Euclidean\ $B^3$};
 \node[
    overlay,
    right,
    text=green!55!black,
    align=left,
    font=\small
] at (4.05,1.1) {transition geometry};
\end{tikzpicture}
\caption{The regulated upper Hartle--Hawking contour (blue) and its deformation (green), with the same endpoints. The shaded strip contains no singularities of the trivalent vertex kernel (depicted as red crosses). This contour choice corresponds to the $\i \epsilon$ prescription of \eqref{eq:split representation-one} below, and eventually leads to the antipodal Green function. The contribution from the transition geometry vanishes as we take $T\to\infty$ (before $\epsilon\to 0$). 
}
\label{fig:contourfigure}
\end{figure}

Next, we couple the observer to a scalar particle. Let $\varphi_s$ denote a free bulk scalar matter field with mass $m_s$. A pragmatic definition of an invariant scalar field insertion is to join the matter
field $\varphi_{s}(X)$ to the observer worldline at a common bulk point $X$~\footnote{We use capital letters to denote the embedding coordinates of bulk points: using the embedding metric $(-,+,+,+)$, we specify dS$_3$ via $X\cdot X =1$.} and integrate over that point\footnote{Here the superscript + indicated the creation part. The dressing in \eqref{eq:dS3-Phi-position} realizes a specific invariant operator. Its correlators in the invariant state are computed by the \slt{} diagrammatic rules developed below and determine the inner products in the associated GNS Hilbert space. Appendix~\ref{app:observer-with-clock} discusses more details based on the observer-with-a-clock model. Section~\ref{sec:holoscreen} discusses a complex scalar whose charge-conjugate fields are related by the antipodal map (cf.\ the fields in~\cite[eq.~(61)]{Narovlansky:2023lfz}).
}:
\bea \label{eq:Phis-def}
 \Phi_s= 
 \int_{\mathcal C_+}\!\!\! \dd^3 X\,
       \left( \varphi^+_{s}(X)\otimes\mathcal V(X)  +  {\rm h.c.} 
       \right)\, .
 \label{eq:dS3-Phi-position}
\eea
Here $\mathcal V(X)$ is the local insertion on the observer Hilbert space that joins an incoming and an outgoing observer wavefunction at $X$. 
Schematically, we can write
\bea
\mathcal V(X) \is | X \rangle \langle X |,
\eea 
where $\ket{X}$ denotes a formal position eigenstate of the observer. Appendix~\ref{app:observer-with-clock} derives the matrix elements of this insertion from the observer path integral.

For the integration domain $\mathcal C_+$ in equation \eqref{eq:dS3-Phi-position}, we will choose the Hartle--Hawking contour~\cite{Hartle:1983ai} consisting of a Euclidean hemisphere followed by
Lorentzian time evolution along a future-half-dS$^3$, spanning from the $t=0$ slice to future infinity, see figure \ref{fig:contourfigure}. In global time, the Lorentzian part of the geometry runs from
$\i\pi/2$ to $0$ and then to $T\to\infty$. 

The transition matrix element 
$\braket{X_1|X_2}$ 
between two position eigenstates represents the amplitude for the observer to propagate from $X_1$ to $X_2$. In our simple model, this amplitude can be formally computed by the worldline path integral \eqref{eq:worldline-action} as follows
\bea
    \braket{X_1|X_2}=\int \dd\mu(s) \braket{X_1|\Pi_s| X_2} =  \int \dd\mu(s) \,G_{s}(X_1, X_2).
\eea
Here we used that the path integral of the observer worldline action \eqref{eq:worldline-action} in a given energy eigen sector gives the scalar propagator $G_s(X,Y)$. We will discuss this propagator in more detail below.  

Let $|s,z,\bar z\rangle$ denote a (past or future) boundary-anchored one-particle position eigenstate for a particle of mass $m_s$, specified by the point $(z,\bar{z}) \in \mathscr{I}^\pm$. These boundary-anchored states form a complete basis of the one-particle Hilbert space.
The bulk-to-boundary kernel that describes the propagation from a bulk point $X$ to the boundary point $(z,\bar{z})$ is given by\footnote{
We define points on $\mathscr{I}^\pm$ via
\bea
Z(z)=\textstyle{\left(\frac{1+|z|^2}{2},\operatorname{Re}z,
             \operatorname{Im}z, \frac{1-|z|^2}{2}\right)},
 \qquad -2Z_i\nspc\cdot\nspc Z_j=|z_i-z_j|^2.
\eea}
\bea
 \Psi^\pm_{s}(X;z) = \langle s, z,\bar{z} | X \rangle 
 = \bigl(-2X\nspc\cdot\nspc Z \pm \ii\epsilon\bigr)^{-\Delta}\, .
 \label{eq:dS3-b-t0-b-kernel}
\eea
The superscript specifies whether the wave function is anchored at future or past infinity. 
We can similarly introduce a boundary-anchored basis $|s_i, z_i,\bar{z}_i\rangle$ for the Hilbert space of the observer with given rest mass $m_{s_i}$.
The observer Hamiltonian and clock convention are 
\bea
 H|s_i,z_i,\bar z_i \rangle=\mathcal E_{s_i}|s_i,z_i,\bar z_i \rangle,\qquad
 \Phi_s(t)=e^{\i tH}\Phi_s e^{-\i tH} .
 \label{eq:energy-eigenvalue}
\eea

\medskip

\subsection{The three-point contact amplitude}
\label{sec:probe:contact}

We are interested in computing the $n$-point functions of the invariant operators $\Phi_s$.  Assuming the completeness of the $\ket{s, z}$ basis,  it is enough to compute the overlap of the state $|\Phi_s\rangle$ created by the invariant operator with the triple product $|123\rangle \equiv |s_1,z_1\rangle|s_2,z_2\rangle |s_3,z_3\rangle$ of boundary position eigenstates of the observer and the scalar particle. 

We define the three point Hartle--Hawking vertex\footnote{Here $\d^3 X$ stands for the $\rm{dS}_3$ measure $\sqrt{g}\,\d^3x$.}  
\bea
\langle 1\smpc 2\smpc 3\smpc |\Phi\rangle \, \equiv\, 
\int_{\mathcal C_+}\! \dd^3X\prod_{i=1}^3\, \Psi_{s_i}^+(X;z_i)\,  \, = \ 
 \ifdefined\HHCapSaddle
  \HHCapSaddle[0.8]
 \fi
 \label{eq:HHvertex}
\eea
or in more schematic notation
\bea \label{eq:phi-vertex-simple}
\langle 1\smpc 2\smpc 3\smpc |\Phi\rangle   
\, = 
\quad \raisebox{-1cm}{\begin{tikzpicture}[
    x=0.75pt,
    y=0.75pt,
    scale=1.05, rotate=0,
    line width=1.15pt,
    every node/.style={font=\large, inner sep=0.75pt},
  glue/.style={
      circle,draw=blue,fill=white,
      line width=0.65pt,inner sep=1.2pt
    }]
   \draw[thick] (0,0) arc (180:360:38);
    \draw[red] (38,-38) -- (38,0);  
    \fill[\darkgreen] (38,-38) circle[radius=1.5pt];
    \node[glue] at (38,0) {};
      \node[glue] at (0,0) {};  
      \node[glue] at (76,0) {};
     \node at (38,-49) {\small \textcolor{\darkgreen}{$\Phi$}};
      \node at (38,10) {\small \textcolor{blue}{$z_2$}};
      \node at (0,10) {\small \textcolor{blue}{$z_1$}};
      \node at (70,10) {\small \textcolor{blue}{$z_3$}};
\end{tikzpicture}}
\eea
The integral in \eqref{eq:HHvertex}  runs over the Hartle--Hawking contour $\mathcal C^+$, as illustrated in figure \ref{fig:contourfigure}.
 One of the three labels of the vertex is the emitted matter particle and the other two are observer labels. 
 The vertex has a manifest \slt{} symmetry. 

With the $\i\epsilon$ prescription of \eqref{eq:HHvertex}, the $\mathcal{C}^+$ contour can be deformed to $H_3$ (see~\cite{Sleight_2021,Di_Pietro_2022} for the continuation between de Sitter and Euclidean AdS diagrams); for distinct boundary points $z_i$, the connecting
segment at asymptotic time $T$ vanishes as we take $T\to\infty$ (before taking $\epsilon \to 0$). The contact amplitude thus takes the form of an $H^3$ Witten diagram and can be reduced to conformal propagators via
\bea \label{witten diagram identity}
\langle 1\smpc 2\smpc 3\smpc |\Phi\rangle   = C_{123} \left\langle \ca{O}_1 \ca{O}_2 \ca{O}_3 \right\rangle\, ,
\eea  
where the bare conformal three-point function reads (here $[z_{ij}] = |z_i - z_j|^2$)
\begin{equation} \label{conformal 3-pt bare}
    \left\langle \ca{O}_1 \ca{O}_2 \ca{O}_3 \right\rangle = \frac{1}{[z_{12}]^{(\Delta_1+\Delta_2-\Delta_3)/2}[z_{23}]^{(\Delta_2+\Delta_3-\Delta_1)/2}[z_{13}]^{(\Delta_1+\Delta_3-\Delta_2)/2}}  \, .
\end{equation}
The contact term OPE coefficient is given by \cite{Freedman:1998tz}
\begin{equation}\label{eq:witten diagram}
    C_{123} = \frac{1}{\prod_{i=1}^3 \Gamma(1+2 \i s_i)} \prod_{(\sigma_1,\sigma_2,\sigma_3) \in \mathbf{\bar{\sigma}}}\textstyle \Gamma\bigl(\frac{1}{2}+ \i \sigma_1 s_1 + \i \sigma_2 s_2 + \i \sigma_3 s_3 \bigr) \, ,
\end{equation}
where the triplet $(\sigma_1,\sigma_2,\sigma_3)$ takes values in $\bar{\sigma} = \big( \{+++\} , \{-++\} , \{+-+\} , \{++-\} \big)$.

\par We note that \eqref{conformal 3-pt bare} is the $3j$-symbol for $\TT{SL}(2,\mathbb{C})$ principal series representations \cite{Derkachev:2019bcl}. It is convenient to absorb part of the phase in front of $C_{123}$ in the normalization of the $3j$-symbol. For three generic principal series representations with integer spin, we define the \slt{} $3j$-symbol as\footnote{Note that $\phi_{123} = - \phi_{\tilde{1} \tilde{2} \tilde{3} }$, for any principal series representation.}
\bea \label{3j symbol definition}
    & & \qquad\qquad \ \ \biggl(\begin{array}{ccc}
        s_1 & s_2 & s_3 \\
        z_1 & z_2 & z_3
    \end{array}\biggr) \; \equiv\;  e^{\i \phi_{123}}  \left\langle \ca{O}_1 \ca{O}_2 \ca{O}_3 \right\rangle\, ,\\[3mm]
  & & e^{\i \phi_{123}}=\prod_{\sigma \in \bar{\sigma}} \mathrm{G}\left(x_\sigma\right), \quad \mathrm{G}(x)=\sqrt{\frac{\Gamma(\frac{1}{2}+x)}{\Gamma(\frac{1}{2}+x^*)}}, \quad x_\sigma=\i\sum_{i=1}^3 \sigma_i s_i    .
\eea
The three-point contact amplitude then turns into the \slt{} $3j$-symbol
\bea 
\label{witten-diagram-3j-symbol}
\langle 1\smpc 2\smpc 3\smpc |\Phi\rangle \,  \is\,  \frac{\sqrt{\strut\Gamma_{8}(s_1,s_2,s_3)}}{\prod_i \strut\Gamma(1+2 \i s_i)}  \, \biggl( \begin{array}{ccc}
       \spc s_1 & s_2 & s_3 \spc \\
       \spc z_1 & z_2 & z_3\spc
    \end{array}\biggr).
\eea
The precoefficient, for spinless particles, equals the square root of the eight-fold product of Gamma functions\footnote{Since this function is real and positive, the square root is  uniquely defined.}
\bea
 \Gamma_8(s_1,s_2,s_3)
 \is \prod_{\sigma_1,\sigma_2,\sigma_3=\pm1}
  \mbox{$\Gamma\!\left(\frac12+\i(\sigma_1s_1
                       +\sigma_2s_2+\sigma_3s_3)\right)$}.
 \label{eq:a3:gamma8}
\eea

\subsection{Split representation of the Green function}

\vspace{-1mm}
Bulk-to-bulk propagators can be obtained by gluing two bulk-to-boundary propagators together by integrating over $\mathscr{I}^\pm$~\cite{Bros:1995js,Sleight:2019hfp,Goto:2026ipq}.
The 3D de Sitter propagator between spacetime points $X$ and $Y$ is expressed in terms of the Gauss hypergeometric function
\bea
 {}_2F_1\!\left(1+2\i s,1-2\i s;\frac32;\frac{1+Z}{2}\right) \equiv F_s\!\left(\frac{1+Z}{2}\right),
 \qquad Z=X\cdot Y.
 \label{eq:probe:BD}
\eea
$Z$ specifies the geodesic distance via $Z= \cos(r) <1$ (spacelike) or $Z= \cosh t >1$  (time like). The Gauss hypergeometric function has branch cuts that require a choice of $\ii \epsilon$-prescription. 
 In addition, flipping the sign of \(Z\to -Z\) sends one insertion to its antipode. Hence we can define two natural propagators, a same-sided one and an antipodal one~\cite{Bousso_2002, Narovlansky:2023lfz}
\bea
G_{P}(X,Y)\is 
- \frac{\sin(2s(t+\ii \pi))}{2s\,\sinh t}, \ \ 
\qquad
G_{A}(X,Y)\spc = \spc G_P(X,Y_A) = 
\frac{\sin(2st)}{2s\,\sinh t}.
\eea
We normalize the antipodal propagator by $G_A(X, X)=1$. The same-sided propagator $G_P$ is obtained by the continuation $G_P(t)=G_A(t+i \pi)$, with its Lorentzian boundary value taken from the strip $-2 \pi<\operatorname{Im} t<0$.

Hence we have several Green functions to choose from as our propagator. We now specify this choice. This choice is guided by the following property of the antipodal propagator
\bea\label{eq:split representation-one}
G_{A}(X_1,X_2)\, = & &\hspace{-2mm} 
-\frac{1}{\pi} \int_{\mathbb{C}}\d^2 z\,\Psi^+_s(X_1;z)\Psi^+_{-s}(X_2;z)\, ,\\[2mm]
\Psi^\pm_{s}(X;z)\hspace{-2mm} & & \, = \, \bigl(-2X\nspc\cdot\nspc Z \pm \ii\epsilon\bigr)^{-\Delta_s}.
\eea
Note that the label $\Delta_s$ is naturally coupled to its shadow $\widetilde{\Delta}_s = 2-\Delta_s=1-2\i s$; this property will be key to connect our formulas to known \slt{} representation theory results.

Our motivation for this particular choice of Green function is two-fold. Our intention is to write correlation functions of the invariant operator as a product of Hartle--Hawking vertices \eqref{witten-diagram-3j-symbol}. To do this, it is necessary that all bulk-to-boundary propagators have common $+\i\epsilon$ so that we can  deform the $\mathcal{C}^+$ contour to $H^3$ (see figure \ref{fig:contourfigure}). The antipodal propagator $G_A(X_1, X_2)$ is necessary to write the Hartle--Hawking vertex as in \eqref{witten-diagram-3j-symbol}. More practically, it will allow us to derive the combinatorial rules anticipated in the Introduction without running into any divergent integrals. From here on we will set the notation $G_s(X,Y) \equiv G_A(X,Y)$.

As we will explain, this choice of propagator and the result \eqref{witten-diagram-3j-symbol} for the Hartle--Hawking vertex are sufficient to derive the rules stated in the Introduction\footnote{Although we choose the antipodal two point function as the basic building block of our rules, our dictionary will be able to incorporate one-sided correlators as seen by a single observer.}.  If we choose this as the $\braket{X_1|X_2}$ propagator, the split representation amounts to a completeness relation 
\bea
\label{eq:completeness}
    G_{s}(X_1, X_2)\is \braket{X_1|\Pi_s|X_2}= \int_{\mathbb{C}}\d^2z\braket{X_1|s, z}\braket{s,z|X_2}.
\eea
The shadow pairing of bulk to boundary propagators is natural from the point of view of \slt{} representation theory, and, as we will now explain, directly leads to the diagrammatic rules.

\section{Time ordered amplitudes}
\label{sec:time-ordered-amplitudes}
 \vspace{-1mm}
 
We now outline our general strategy for computing $n$ point functions of invariant operators. In the energy basis, the $n$-point amplitude anchored on a circular observer trajectory with intermediate energies $m_i$\footnote{We will comment on the definition of the Hilbert space trace in this equation at the beginning of the next subsection and in Appendix \ref{app:observer-with-clock}.}
\bea
{\mathcal A}(s_1,\ldots, s_n| m_1,\ldots, m_n) = {\rm Tr}\Bigl(\Phi_{s_1} \Pi_{m_1} \Phi_{s_2}\Pi_{m_2} \ldots \Pi_{_{m_n-1}} \Phi_{s_n}\Pi_{m_n} \Bigr) 
\eea
forms a web of propagators with masses $s_i$ and $m_j$ integrated over the location of the emission/absorptions of all matter particles. Our general strategy for evaluating such a web of scalar propagators is as follows:
\begin{enumerate}[leftmargin=*]\addtolength{\parskip}{-1.5mm}
 \item We write the web of antipodal propagators without integrating over any of the vertex locations, and factorize all propagators into invariant three-point functions via the split representation \eqref{eq:split representation-one}.  The  shadow pairing plays an important role here: the $s$ label in one propagator is paired with the $-s$ in the other, and this is precisely the structure that appears in the relevant \slt{} relations collected in appendix \ref{app:sl2c identities}. 
    \item  We then integrate over all bulk vertex locations. This turns the connected web of propagators into a connected web of connected three-point Witten diagrams, each taking the form of an \slt{} $3j$-symbol \eqref{witten-diagram-3j-symbol}. 
    \item Finally, we use known orthogonality and fusion properties of \slt{} $3j$-symbols \cite{Ismagilov2007RacahOperators,Derkachev:2019bcl}
    to evaluate the integrals over $\mathscr{I}^+$ of the product of Witten three-point diagrams. 
\addtolength{\parskip}{1.5mm}
\end{enumerate}
This procedure can be condensed into a remarkably simple set of combinatorial rules, summarized in the Introduction in equations \eqref{eq:propagator}-\eqref{eq:bubble}. The form of these rules is akin to those for JT gravity \cite{Mertens_2017}, though based on the \slt{} isometry group of dS$_3$ rather than the SL$(2,\mathbb{R})$ isometry group of AdS$_2$. The rules can be used to directly compute arbitrary time-ordered webs of propagators labeled by generic principal series representations.

The choice of $\i \epsilon$ prescription used in \eqref{eq:split representation-one} is a key step in our construction. It allows for a split representation with the same $\mathcal{C}^+$ Hartle--Hawking contour for all insertions, thus producing the antipodal Green function. This prescription automatically regulates all potential UV divergences, as the antipodal propagator does not have singularities when both endpoints are in $\mathcal{C}^+$. This choice of regulator looks like a merely technical point; however, we will see that it will also give us valuable insight into the possible routes to finding an underlying  microscopic theory. We will return to this point in section \ref{sec:positivity} and the concluding section \ref{sec:holoscreen}.

 In the rest of this section we will explicitly compute some simple uncrossed correlators. 
The relevant rule for these amplitudes is the ``bubble removal'' rule \eqref{eq:TOC removal} that follows from the orthogonality relation \eqref{eq:3j orthogonality} of \slt{} $3$j symbols \eqref{witten-diagram-3j-symbol}.
We will find that the K\"allén-Lehmann spectral decomposition of the two-point function takes the form of a fusion algebra that uniquely determines a compatible spectral
measure and organizes the computation of higher order time-ordered amplitudes.

\subsection{Invariant two-point function}
\label{sec:probe:two-point-function}

We now define the invariant two-point function by sewing together two contact three-point functions, with specified masses $m_{s_i}$, $i = 1,2,3$. This invariant two point function depends on three representation labels $s_1, s_2$ and $s_3$,
\bea
{\operatorname{Tr}\bigl(\Pi_1\Phi_2 \Pi_3\Phi_2\bigr)}\, \is \, \frac{1}{V}
   \int\prod_{i=1}^3 \d^2z_i\,
        |\langle 123|\Phi\rangle|^2  \, = \, \, |C_{123}|^2.
\label{eq:Phi-sewing}
\eea
Here $V$ is an infinite normalization factor that accounts for the volume of the diagonal
$\mathrm{PSL}(2,\mathbb C)$ orbit of three distinct boundary points
\bea
 V
 =\int_{\mathbb C^3}
 \frac{\d^2z_1\,\d^2z_2\,\d^2z_3}
 {|z_{12}|^2|z_{23}|^2|z_{31}|^2};
 \label{eq:boundary-volume}
\eea
dividing by this volume gauges the residual
global isometry. The definition of the trace operation ${\rm Tr}$ in \eqref{eq:Phi-sewing} is explained in Appendix \ref{app:observer-with-clock}. The viewpoint in the main text is that equation \eqref{eq:Phi-sewing} {\it defines} the trace operation ${\rm Tr}$ and that its Hilbert space interpretation will follow later from the resulting invariant correlators via the GNS construction.

We can view the sewing formula \eqref{eq:Phi-sewing} as splitting the invariant two-point correlator on the left-hand side by means of inserting a complete set of intermediate boundary-anchored position eigenstates. Pictorially
\bea
\label{eq:Theta-diagram}
\raisebox{-1.4cm}{\begin{tikzpicture}[
    x=0.75pt,
    y=0.75pt,
    scale=1.0, rotate=0,
    line width=1pt,
    every node/.style={font=\large, inner sep=0.75pt}
]
    \draw (35,0) circle[radius=38];
    \draw[red] (35,-38) -- (35,0);    
    \draw[red] (35,38) -- (35,0);
    \fill[\darkgreen] (35,-38) circle[radius=1.5pt];
    \fill[\darkgreen] (35,38) circle[radius=1.5pt];
     \node at (35,-49) {\small \textcolor{\darkgreen}{\scriptsize $X_1$}};
     \node at (35,49) {\small \textcolor{\darkgreen}{\scriptsize $X_2$}};
\end{tikzpicture}}\quad  = \quad  \raisebox{-1.4cm}{\begin{tikzpicture}[
    x=0.75pt,
    y=0.75pt,
    xscale=.95, yscale=.95, rotate=0,
    line width=1pt,
    every node/.style={font=\large, inner sep=0.75pt},
  glue/.style={
      circle,draw=blue,fill=white,
      line width=0.5pt,inner sep=.75pt
    }]
   \draw (0,0) arc (188:352:38);
    \draw[red] (38,-33) -- (38,0);  
    \fill[\darkgreen] (38,-33) circle[radius=1.5pt];
    \draw (76,20) arc (8:172:38);
    \draw[red] (38,54) -- (38,20);  
    \fill[\darkgreen] (38,53) circle[radius=1.5pt];
    \node[glue] at (38,0) {};
      \node[glue] at (0,0) {};  
      \node[glue] at (76,0) {};
      \node[glue] at (38,20) {};
      \node[glue] at (0,20) {};  
      \node[glue] at (76,20) {};
     \node at (38,-44) {\small \textcolor{\darkgreen}{\scriptsize $X_1$}}; 
     \node at (38,64) {\small \textcolor{\darkgreen}{\scriptsize $X_2$}};
      \node at (38,10) {\small \textcolor{blue}{$z_2$}};
      \node at (0,10) {\small \textcolor{blue}{$z_1$}};
      \node at (76,10) {\small \textcolor{blue}{$z_3$}};
\end{tikzpicture}}
\quad = \ \ 
   \vcenter{\hbox{%
  \begin{tikzpicture}[
    scale=0.6,
    line cap=round,
    line join=round,
    every node/.style={font=\normalsize},
    leg/.style={
      line width=0.75pt,
      preaction={draw=white,line width=3pt}
    },
    bulk/.style={circle,fill=\darkgreen,inner sep=1.25pt},
    glue/.style={
      circle,draw=blue,fill=white,
      line width=0.65pt,inner sep=1.2pt
    }
  ]
    \draw[thick,fill=black!3]
      (0,2.45) ellipse (3.10 and 0.85);
    \node[anchor=west] at (3.15,2.55) {$\mathscr I^{+}$};

    \coordinate (v1) at (-1.95,-0.85);
    \coordinate (v2) at ( 1.95,-0.85);

    \coordinate (p1) at (-1.95,2.40);
    \coordinate (p2) at (0,2.02);
    \coordinate (p3) at (1.95,2.40);

    \foreach \i in {1,3}{
      \draw[leg] (v1) -- (p\i) -- (v2);
    }
  \foreach \i in {2}{
      \draw[leg,red] (v1) -- (p\i) -- (v2);
    }
    \foreach \i in {1,2,3}{
  \node[glue] at (p\i) {};
}
\node[above right, inner sep=1pt,blue] at (p1) {$z_1$};
\node[above=4pt, inner sep=1pt,blue] at (p2) {$z_2$};
\node[above left, inner sep=1pt,blue] at (p3) {$z_3$};

   \foreach \j in {1,2}{
      \node[bulk] at (v\j) {};
      \node[below=4pt,\darkgreen] at (v\j) {\scriptsize $X_\j$};
    }
  \end{tikzpicture}%
}}
\eea   
Here the bulk and boundary positions $X_i$ and $z_i$ are all integrated over. This identity generalizes the familiar split representation of de Sitter Green functions to the case where the end-points of the bulk propagator are soldered onto the worldline of the observer. 

The invariant two point function reduces to the standard de Sitter Green function in the limit where the observer is infinitely more massive than the matter particle\footnote{We show this in \eqref{eq:two point function shifted}.} (while still being much lighter than the Planck mass $1/G_N$). In this limit, we can imagine placing the observer into a given position eigenstate $|X\rangle$ and compute the matter propagator
\bea
G_{s}(X,Y) = \langle \varphi_{s}(X) \varphi_{s}(Y)\rangle\, .
\eea
At finite observer mass, we can no longer treat the end-points of the matter propagator as fixed. In this case, the emission and absorption of the matter particle leads to a non-negligible recoil effect on the trajectory of the observer. This recoil can be accounted for by treating the observer as a massive particle with some mass $m_i = 2s_i$, $i=1,2$ for each segment, summing over all observer trajectories connecting the points $X$ and $Y$, and integrating over the interaction points $X$ and $Y$. This leads to a scalar Feynman $\Theta$-diagram depicted in equation \eqref{eq:Theta-diagram}. 
The resulting invariant two-point function \eqref{eq:Phi-sewing} represents an energy space amplitude.


 Using the explicit form of the contact diagram, we immediately find that
\bea
{\ \operatorname{Tr}(\Pi_1\Phi_2 \Pi_3\Phi_2)\, =\,  \spc |C_{123}|^2
 \, =\, \frac{\Gamma_8(s_1,s_2,s_3)}{\prod_{i=1}^3 \Gamma(1\pm 2\i s_i)} \ \equiv  \spc N_{123}\,\large{}^{\strut}_{\strut} }\, .
 \label{eq:dS3-eight-gamma}
\eea
The fusion coefficient $N_{abc}$ represents the finite outcome of the $\Theta$-diagram, and can be expressed in terms of bulk-to-bulk propagators as 
\bea
{\ \ N_{123} =\frac{1}{V}
   \int_{\mathcal C_+}\!\!\!\! \d^3X \d^3Y\,
        G_{s_1}(X,Y)G_{s_2}(X,Y)G_{s_3}(X,Y)\ \large{}_{\strut}^{\strut}}
        \label{eq:fusion-coeff-theta}\, .
 \eea
Here $\mathcal C_+$ denotes the future Hartle--Hawking contour. We will comment on the properties of the fusion coefficients $N_{abc}$ in the next subsection.

The invariant two-point
function in the time domain, with two Euclidean evolution intervals of length $\tau_1$ and $\tau_2$, is obtained by Fourier transforming the energy domain amplitude
\bea
\operatorname{Tr}\!\left(e^{-\tau_1H}\Phi_s(t)
                             e^{-\tau_2H}\Phi_s(0)\right)
 \, \is \int_0^\infty \!\! \d\mu(s_1)\,\d\mu(s_2)\,
 e^{-\tau_1\mathcal E_1-\tau_2\mathcal E_2}
 e^{\i t(\mathcal E_1-\mathcal E_2)}\, N_{s_1s_2s}\, .
 \label{eq:two-point--answer}
\eea
Here the energy and spectral measure are given by $\mathcal E_i = m_i$ and $\d\mu(s) = 4s^2 \d s$.

\subsection{Fusion algebra and spectral density}
\label{sec:probe:fusion}

The formulas \eqref{eq:dS3-eight-gamma} and \eqref{eq:fusion-coeff-theta} form the basis of our combinatorial rules for computing observer-anchored correlators. It may thus be useful to add some comments on the derivation of the result and point out some special properties of the fusion coefficients $N_{abc}$. The formula \bea
 G_s(r)
 =\frac{\sin(2sr)}{2 s \sinh r}
 \label{eq:probe:harmonic}
\eea 
for the antipodal Green function is reminiscent of the formula for an SL(2,$\mathbb{C})$ character. This is not a coincidence:
it points to the existence of the K\"allén-Lehmann relation (see \eqref{eq:probe:KL} below) as a reflection of the representation ring of the dS$_3$ isometry group SL(2,$\mathbb{C}$). 

The collection of Green functions $G_{s}(r)$ for all values of $s$ spans a complete generalized basis of functions on radial square-integrable functions on \(H^3\). This allows us to decompose the pointwise product of two Green functions into a linear sum. This leads to the K\"all\'en--Lehmann product formula~\cite{Bros:1995js,BrosEtAl2009}, which can be written in the form of a fusion algebra\footnote{For the sake of presentation, we rescale $N_{abc}$ given in \eqref{eq:dS3-eight-gamma} by a factor of $1/2\pi$ throughout this section.}
\bea
{\begin{aligned} \ 
 G_{a}(X,Y)\spc G_{b}(X,Y) & = \int_0^\infty\!\!\! \d\mu(c)\,N_{abc}\, G_{c}(X,Y).
\large{}^{\strut}_{\strut}  \end{aligned}}
 \label{eq:probe:KL}
\eea 
Here all functions should be read as functions of the invariant distance $r = {\rm arcosh}(-X\cdot Y)$ and all $s_i$ labels run over the positive half-line. To derive the above formula, we start by performing the integrals on the hyperbolic sections and then continue to the corresponding de Sitter quantities by using the contour prescription specified above. 

As functions of the radius $r$, the Green functions $G_s(r)$ satisfy the completeness equation 
\bea
\int_0^\infty\!\!\! \d\mu(s)\,G_s(r)G_s(r')
=\frac{\delta(r-r')}{\mathfrak{m}(r)},\qquad \mathfrak{m}(r)=\frac{4 \sinh^2 r}{\pi} 
\eea
with measure $\d\mathfrak{m}(r) = \mathfrak{m}(r) \d r$. The corresponding inverse orthogonality relation is
\bea
\int_0^\infty \!\!\! \d \mathfrak{m}(r)\,\,G_a(r)G_b(r)
=\frac{\delta(a-b)}{\mu(a)}, \qquad\quad \mu(a) = 4a^2\, .\quad
\eea
On the radial function space $\mathcal H_{\mathrm{radial}}
=L^2\bigl(\mathbb R_+,\d\mathfrak{m}(r)\bigr)$ the triple overlap \eqref{eq:fusion-coeff-theta} reduces to
\bea
N_{abc} \is \int_0^\infty\!\!\! \d\mathfrak{m}(r)\, G_a(r)G_b(r)G_c(r)\spc =\spc 
\frac{1}{2\pi}
\int_0^\infty \!\!\! \d r\,
\frac{\sin(2ar) \sin(2br)\sin(2cr)}{abc\sinh r}\, ,\quad
\label{eq:nabc-triple}
\eea
yielding the result \eqref{eq:dS3-eight-gamma}.

The fusion coefficients $N_{abc}$ generate a commutative, associative algebra. A quick way to see this is to multiply two three-point overlaps via the fusion product into a  normalized four-propagator overlap
\bea
{
\int_0^\infty \d\mu(s)\,N_{abs}N_{scd}
= \int_0^\infty\!\!\! \d\mathfrak{m}(r)\,
G_a(r)G_b(r)G_c(r)G_d(r).
}
\eea
Its full permutation symmetry proves all three equalities in the associativity relation
\begin{align}
 \int_0^\infty\!\!\! \d\mu(s)\,N_{abs}N_{scd}
 \, =\, \int_0^\infty\!\!\! \d\mu(s)\,N_{acs}N_{sbd}
 \,  =\ \int_0^\infty\!\!\! \d\mu(s)\,N_{ads}N_{sbc}.
 \label{eq:probe:associativity}
\end{align}
This demonstrates associativity of the fusion product.
Commutativity follows from $N_{abc}=N_{bac}$. Successive multiplication
is therefore independent of the choice of the order in which the fusion products are taken. We will use the above structure in the next subsection to formulate the general rules for computing observer TOCs.

The preceding construction diagonalizes the fusion algebra explicitly.
Define
\bea{
\mathsf S_s(r)=\frac{\sin(2sr)}{\sqrt{\pi}\,s},
\qquad
\mathsf S_{\mathbf1}(r)=\frac{2}{\sqrt{\pi}}\,\sinh r.\
}
\eea
These satisfy the orthogonality relations:
\bea
 \int_0^\infty\!\!\! \d\mu(s)\,
 \mathsf S_s(r)\mathsf S_s(r')=\delta(r-r'),\ \ & & \ \ 
 \int_0^\infty\!\! \d r\,\mathsf S_a(r)\mathsf S_b(r)
 =\frac{\delta(a-b)}{\mu(a)}.
 \label{eq:probe:Sorthogonality}
\eea
The three-point overlap consequently becomes
\bea
{\ 
 N_{abc}=\int_0^\infty\!\! \d r\,
 \frac{\mathsf S_a(r)\mathsf S_b(r)\mathsf S_c(r)}
      {\mathsf S_{\mathbf1}(r)},\qquad
 G_s(r)=\frac{\mathsf S_s(r)}{\mathsf S_{\mathbf1}(r)}\,.\ \large{}_{\strut}^{\strut}}
 \label{eq:probe:verlinde}
\eea
This has the form of a continuous Verlinde formula~\cite{Verlinde:1988sn}: multiplication
by $G_a(r)$ is diagonal in the $r$ representation, and its spectral
matrix elements are $N_{abc}$. Note, however, that the matrix $\mathsf{S}_s(r)$ is a map from the space of representation labels $s$ to the space of radial positions $r$. Hence in the current setting, it is not clear that it can be interpreted as a modular $\mathsf{S}$-matrix.

\def\nosfq{{}}

\subsection{Invariant $n$-point TOC}

With the help of the fusion algebra, it now becomes a trivial task to derive the combinatorial rules for computing general time-ordered $n$-point functions stated in equations \eqref{eq:propagator}, \eqref{eq:vertex} and \eqref{eq:TOC removal} in the Introduction. As a concrete example, let us consider the cosmological $n$-point  correlator considered in \cite{Collier:dS3} for $n$ particles with mass $s_i$ obtained by gluing together two $n$-point contact amplitudes, as depicted below
\begin{equation} \label{cosmological correlator definition}
    \ca{A}_{n}(s_1,\dots, s_n) \; = \quad 
 \begin{tikzpicture}[baseline=-0.55ex, scale=.6]
    \draw[thick,dashed]
        (3.2,0) arc[
            start angle=0, end angle=180,
            x radius=3.2, y radius=0.6
        ];

    \draw[thick] (0,3.1) -- (-2.2,0) -- (0,-3.1);
    \draw[thick] (0,3.1) -- ( 2.2,0) -- (0,-3.1);

    \foreach \x/\y in {
        -1.4/-0.20,
        -0.5/-0.34,
         0.5/-0.34,
         1.4/-0.20
    } {
        \draw[red] (0, 3.1) -- (\x,\y);
        \draw[red] (0,-3.1) -- (\x,\y);
    }

    \draw[thick]
        (-3.2,0) arc[
            start angle=180, end angle=360,
            x radius=3.2, y radius=0.6
        ];

    \node at (-1.8,-1.8)   {\footnotesize $s_1$};
    \node at (1.8,-1.8)   {\footnotesize $s_n$};
    
\end{tikzpicture}
\end{equation}
As shown, the $n$ bulk-to-boundary propagators all meet at a single bulk vertex, which is integrated over the Hartle--Hawking contour. We pick two of the bulk-to-boundary propagators on each side as observer worldlines. In this way, we can represent the correlator as a $2n$-point correlator anchored on the observer worldline, with no time evolution for all the intermediate observer's propagators. 

Let $m_1,\dots, m_{n+1}$ denote the mass labels of the observer on these intermediate segments. The amplitude thus involves an integral with the spectral measure $\d\mu(m)$ and no time-evolution weight over all these $n-1$ intermediate momenta. The integrand is given by the energy space $2n$-point TOC:
\begin{equation} \label{TOC n-point picture}
 \qquad   {\boldsymbol{A}}_\TT{TOC}(s_i| m_j) \ =  \ 
\begin{tikzpicture}[baseline=-0.55ex, scale=1.0]
    \draw[thick] (90:1) arc[start angle=90, end angle=270, radius=1];
    \draw[thick] (5,0)+(270:1) arc[start angle=-90, end angle=90, radius=1];
    \draw (90:1) -- (270:1);
    \draw[thick] (0,1) -- (1.7,1);
    \draw[thick] (0,-1) -- (1.7,-1);
    \draw[thick,dashed] (1.7,1) -- (3.3,1);
    \draw[thick,dashed] (1.7,-1) -- (3.3,-1);
    \draw[thick] (3.3,1) -- (5,1);
    \draw[thick] (3.3,-1) -- (5,-1);
    \draw[thick,red] (0,-1) -- (0,1);
    \draw[thick,red] (1.2,-1) -- (1.2,1);
    \draw[thick,red] (3.8,-1) -- (3.8,1);
    \draw[thick,red] (5,-1) -- (5,1);
    \node at (-1.25,0) {\footnotesize $m_1$};
    \node at (0.4,1.2)   {\footnotesize $m_2$};
    \node at (0.4,-1.3)   {\footnotesize $m_2'$};
    \node[red] at (0.3,0) {\footnotesize $s_1$};
    \node at (1.2+0.4,1.2)   {\footnotesize $m_3$};
    \node at (1.2+0.4,-1.3)   {\footnotesize $m_3'$};
    \node[red] at (1.2+0.3,0) {\footnotesize $s_2$};
    \node at (3.8+0.1+0.4,1.2)   {\footnotesize $m_{n}$};
    \node at (3.8+0.1+0.4,-1.3)   {\footnotesize $m_{n}'$};
    \node[red] at (3.8+0.125+0.3,0) {\footnotesize $s_{n-1}$};
    \node[red] at (5+0.125+0.3,0) {\footnotesize $s_{n}$};
    \node at (5+1.4,0) {\footnotesize $\; m_{n+1}$};
    \end{tikzpicture} 
\end{equation}
with observer energies $s_i=(m_1, m_2, \dots, m_{n}, m_{n+1})$ and massive particle energies $s_j = (s_1, s_2, \dots s_{n-1}, s_{n})$. 
Applying the fusion rules, we then deduce that the $2n$-point energy correlator factorizes as
\bea
    {\boldsymbol{A}}_\TT{TOC}(s_i| m_j)\is  N_{m_1 s_1 m_2}N_{m_2 s_2 m_3} \cdots N_{m_{n} s_{n} m_{n+1}} \, \prod_{i=2}^{n} \, \frac{\delta(m_{i}-m'_{i})}{\mu(m_{i})} \, .
\eea
The $n$-point cosmological correlator of \cite{Collier:dS3} is then recovered by going into the time domain for all the intermediate observer's propagators, and requiring that the remaining particles are all emitted and absorbed at the same two points:
\begin{equation} \label{cosmological correlator probe}
\mathcal{A}_n\left(s_1, \ldots, s_n\right)=\prod_{i=2}^{n} \int_0^{\infty} \mathrm{d} \mu\left(m_i\right) N_{m_1 s_1 m_2} N_{m_2 s_2 m_3} \cdots N_{m_{n} s_{n} m_{n+1}}
\end{equation}

As an important special case, 
 the time ordered four-point correlator takes the form
\bea
    {\boldsymbol{A}}_{\rm{TOC}}(s,s'|m_i)\ =\  \vcenter{\hbox{%
\begin{tikzpicture}[
    scale=0.75,
    line width=0.9pt,
    every node/.style={font=\normalsize, inner sep=0.75pt}
]
    \draw (0,0) circle[radius=1.4cm];

    \draw[red] (-0.7,-1.21) -- (-0.7,1.21);
    \draw[red] ( 0.7,-1.21) -- ( 0.7,1.21);

    \foreach \x in {-0.7,0.7}{
        \fill (\x,-1.21) circle[radius=1.6pt];
        \fill (\x, 1.21) circle[radius=1.6pt];
    }

    \node[above=3pt] at (0,-1.4) {\footnotesize $m_2'$};
    \node[right=3pt] at (1.3,0)  {\footnotesize $m_3$};
    \node[below=3pt] at (0,1.4) {\footnotesize $m_2$};
    \node[left=3pt]  at (-1.3,0) {\footnotesize $m_1$};

    \node[red,left=3pt]  at (-0.4,0) {\footnotesize $s_{\phantom{5}}$};
    \node[red,right=3pt] at (0.66,0.05)  {\footnotesize $s'_{\phantom{6}}$};
\end{tikzpicture}%
}}\quad
\eea
Splitting all propagators and integrating over the bulk points produces the integrated product of four \slt{} $3j$-symbols. The integral over $z_i$ can be performed using the orthogonality relation \eqref{eq:3j-four-symbol-orthogonality} of the $3j$-symbols.
On the support of the $\delta$ function, the vertex normalization factors factorize, yielding
\bea\label{eq:TOC-result}
  {\boldsymbol{A}}_{\rm{TOC}}(s,s'|m_i)\, =\, N_{s m_1  m_2} \, N_{s' m_2' m_3}\; \frac{\delta(m_2\! - m'_2)}{\mu(m_2)} \, . 
\eea
Equivalently, the orthogonality of the $3j$-symbol is the property leading to the bubble removal rule depicted in \eqref{eq:TOC removal}.

\bigskip

\def\sfive{s}
\def\ssix{s'}
\section{Out-of-time ordered amplitude}
\label{sec:probe:OTOC}
\vspace{-1mm}

We now turn to the crossed four-point function. In the probe limit the
geometry is fixed, but the observer can recoil when it emits or absorbs a
matter quantum~\cite{Kolchmeyer:2024fly,Chen:2026boh}. Our relational construction keeps track of this recoil by
allowing the observer representation to change at each insertion. The
additional ingredient, compared with the time-ordered amplitudes of
section \ref{sec:time-ordered-amplitudes}, is a change of fusion channel. We first identify the crossing
kernel and then take a heavy-observer limit, where the answer admits a
simple near-horizon scattering interpretation.

\subsection{Crossed amplitude}
\label{sec:OTOC:crossing}

\vspace{-1mm}

The invariant operator joins the observer and matter
state through a conformal three-point tensor. Once its three labels are
specified, its coordinate dependence is fixed by the global conformal
group of the future boundary, $\mathrm{PSL}(2,\mathbb C)$. This allows us to represent the energy space OTOC in terms of the crossing kernel relating dual bases of global 2D conformal blocks.

Consider the observer-anchored crossed four point function describing the exchange of two particles with matter labels $s,s'$.
\bea
 \mathcal A_{\smpc \rm OTOC}(\mathbf{t})\equiv {\rm Tr}\wick{\Bigl(\c1 \Phi_{s}(t_{1})\c2 \Phi_{s^{\pp}}(t_{2})\c1 \Phi_{s}(t_{3})\c2 \Phi_{s^{\pp}}(t_{4})\Bigr)}\large{}_{\strut}^{\strut} .
 \label{eq:A-OTOC}
\eea
Here the segment between $\Phi_s(t_3)$ and $\Phi_{s'}(t_2)$ involves backward time evolution. The Lorentzian OTOC for $T=t_3-t_2$ large involves a high energy collision between the two exchanged particles. For an intermediate range of values of $T$, the OTOC exhibits Lyapunov growth, analogous to the AdS OTOC, but with the important qualitative difference that the gravitational time shift can now lead to a time advance instead of a time delay. We wish to study this behavior by extending the formalism developed in the previous sections.

Inserting four projectors on observer energy eigenstates gives (here $s_5=s_1$)
\begin{align}
 \mathcal A_{\rm \smpc OTOC}(\mathbf{t})
 \, & =\int\!\spc \prod_{i=1}^4 \d\mu(s_i)\,
 e^{2\i \sum_i (s_i-s_{i+1}) t_i}
 \mathbf A_{\rm OTOC}(\mathbf{s})\, ,
 \label{eq:OTOC:spectral}\\[2mm]
 & \hspace{-11mm} \mathbf A_{\rm OTOC} (\mathbf s)\, 
 = \; \;  \rm{Tr}
 \bigl(\spc \Pi_{s_1}\Phi_s\spc \Pi_{s_2}\Phi_{s'}\spc \Pi_{s_3}\Phi_s\spc \Pi_{s_4}\Phi_{s'}\bigr) \, .
 \label{eq:dS3-OTO-plus-vertex}
\end{align}
Pictorially, this amplitude is represented by a tetrahedral configuration of six propagators connected by four vertices
\bea \label{6j picture propagator}
  & & \ {\boldsymbol{A}}_{\rm OTOC}(\mathbf s) \ \ =\  \ \begingroup
\def\diagramScale{1.05}
\pgfmathsetlengthmacro{\diagramLineWidth}{\diagramScale*.75pt}\vcenter{\hbox{%
\begin{tikzpicture}[
    x=0.75pt,
    y=0.75pt,
    scale=\diagramScale,
    yscale=-1,
    line width=\diagramLineWidth,
    every node/.style={
        font=\small,
        inner sep=0.75pt,
        text height=1.5ex,
        text depth=0.25ex
    }
]
    \draw (0,0) circle[radius=38];

    \coordinate (v1) at ({-38/sqrt(2)},{ 38/sqrt(2)});
    \coordinate (v2) at ({-38/sqrt(2)},{-38/sqrt(2)});
    \coordinate (v3) at ({ 38/sqrt(2)},{-38/sqrt(2)});
    \coordinate (v4) at ({ 38/sqrt(2)},{ 38/sqrt(2)});

    \draw[red] (v1) -- ({-3.8/sqrt(2)},{ 3.8/sqrt(2)});
    \draw[red] ({3.8/sqrt(2)},{-3.8/sqrt(2)}) -- (v3);

    \draw[blue] (v2) -- (v4);

    \foreach \i in {1,...,4}{
        \fill (v\i) circle[radius=1.5pt];
    }

    \node[anchor=north,yshift=-1pt] at (0,38)  {$s_1$};
    \node[anchor=east,xshift=-1pt]  at (-38,0) {$s_2$};
    \node[anchor=south,yshift=1pt]  at (0,-38) {$s_3$};
    \node[anchor=west,xshift=1pt]   at (38,0)  {$s_4$};

    \node[blue] at (-5,-18) {$s'$};
    \node[red]  at (-7,17)   {$s$};
\end{tikzpicture}%
}} \endgroup \ \ =\ \ 
\raisebox{-1cm}{\begin{tikzpicture}[scale=1.05,rotate=45]
            \node at (.7,-.5) {\small $s_4$};
            \node at (-.45,.75) {\small $s_1$};
            \node[blue] at (1,.75) {\small $s'$};
            \node[red] at (.32,1) {\small $s$};
            \node at (1.8,0.55) {\small $s_3$};
            \node at (0.55,1.8) {\small $s_2$};
            \draw[thick] (0,0) -- (1.5,-0.5);
            \draw[thick] (0,0) -- (-0.5,1.5);
             \draw[thick] (-0.5,1.5) -- (1.6,1.6);
            \draw[thick] (1.6,1.6) -- (1.5,-0.5); 
            \draw[thick,blue] (1.6,1.6) -- (0,0);
            \draw[thick,red] (-0.5,1.5) -- (.4,.6);
           \draw[thick,red] (.6,.4) -- (1.5,-0.5);
        \end{tikzpicture}} \quad
\\[2mm]
\label{6j propagators energy}
        \is 
        \int \prod_{i=1}^4 \d X_i \,
        G_{s_1}\nspc({1,4})\,
        G_{s_2}\nspc({1,2})
        G_{s_3}\nspc({2,3})\,
        G_{s_4}\nspc({3,4})\,
        G_{s}\nspc({1,3})\,
        G_{s'}\nspc({2,4}) \,.\quad
\eea
Here $G_s(i,j) \equiv G_A (X_i, X_j)$ and
all vertex positions are integrated over the Hartle--Hawking geometry $\ca{C}^+ = \TT{B}^3 \cup \TT{dS}^3_+$. Hence all coincident divergences are avoided. The labels $s_{1,2,3,4}$ parameterize the observer energy, while $s,s'$ parameterize the matter particle mass; the labels in $X_{1,2,3,4}$ correspond instead to the vertices of the tetrahedron. For the corresponding Euclidean tetrahedron graph in the pure recoil limit, see~\cite[sec.~2.5]{Chen:2026boh}.

\par 
Concretely, we can obtain an explicit expression for \eqref{6j propagators energy} by employing the split representation \eqref{eq:split representation-one} for the propagators, turning \eqref{6j picture propagator} into the Witten diagram:

\begin{equation}
    {\boldsymbol{A}}_{\rm OTOC}(\mathbf{s})\ =\ \ 
\quad = \
\resizebox{!}{1.8cm}{
\begin{tikzpicture}[
  baseline=2.55ex, scale=0.65,
  line cap=round, line join=round,
  leg/.style={
    line width=0.75pt,
    preaction={draw=white,line width=3pt}
  },
  bulk/.style={circle,fill=black,inner sep=1.2pt},
  glue/.style={
    circle,draw=black,fill=white,
    line width=0.65pt,inner sep=1.25pt
  },
  every node/.style={font=\small}
]
  \draw[thick,fill=blue!3]
    (0,2.45) ellipse (3.45 and 0.75);
  \node[anchor=west] at (3.55,2.65) {$\mathscr I^{+}$};

  \coordinate (v1) at (-2.55,-0.7);
  \coordinate (v2) at (-0.85,-1.30);
  \coordinate (v3) at ( 0.85,-1.30);
  \coordinate (v4) at ( 2.55,-0.70);

  \coordinate (p12) at (-2.60,2.25);
  \coordinate (p13) at (-1.55,2.55);
  \coordinate (p23) at (-0.40,2.65);
  \coordinate (p14) at ( 0.40,2.02);
  \coordinate (p24) at ( 1.55,2.55);
  \coordinate (p34) at ( 2.60,2.25);

  \foreach \a/\b in {1/2,3/4}{
    \draw[leg,gray!80!black] (v\a) -- (p\a\b) -- (v\b);
  }
\foreach \a/\b in {1/3}{
    \draw[leg,red] (v\a) -- (p\a\b) -- (v\b);}
\foreach \a/\b in {2/4}{
    \draw[leg,blue] (v\a) -- (p\a\b) -- (v\b);
  }\foreach \a/\b in {2/3,1/4}{
    \draw[leg,gray!80!black] (v\a) -- (p\a\b) -- (v\b);
  }
  \foreach \a/\b/\lab in {
    1/2/z_2,1/3/z,2/3/z_3,
    1/4/z_1,2/4/z',3/4/z_4}{
    \node[glue] at (p\a\b) {};
    \node[above=3pt,inner sep=1pt]
      at (p\a\b) {\textcolor{blue}{\scriptsize $\lab$}};
  }

  \foreach \i in {1,...,4}{
    \node[bulk] at (v\i) {};
    \node[below=1pt,gray!40!black] at (v\i) {$v_{\i}$};
  }
\end{tikzpicture}}
\label{eq:OTOC-witten-diagram}
\end{equation}
Each contact integral in the Witten diagram can be reduced to a conformal three-point function living on the $\mathscr{I}^+$ boundary via the identity \eqref{witten diagram identity}. The observer's OTOC in energy space thus turns into an integral over $\mathscr{I}^+$ of four conformal propagators, one per vertex.

It will be useful to strip off the OPE coefficients and decompose the OTOC into the product  
of four-vertex factors 
times the group theoretic SL(2,$\mathbb{C}$) $6j$-symbol
\bea
{\ \boldsymbol{A}_{\rm OTOC}(\mathbf{s}) 
\, = \,
C_{12s}C_{23s'}C_{34s}C_{41s'}\;  
\biggl\{\begin{matrix}\spc {s_1}\spc  &\spc s_2\spc & \spc{s'}\spc\\
\spc {s_3}\spc & \spc  s_4\spc &\spc {s\spc}
\end{matrix}\biggr\} .\ \Large{}_{\strut}^{\strut}}
\label{eq:dS3-OTO-deco} 
\eea
The explicit form of the vertex factors follows from the combinatorial rules for time-ordered amplitudes outlined in equations \eqref{eq:propagator} and \eqref{eq:vertex} and derived in section \ref{sec:time-ordered-amplitudes}:  
\bea\label{eq:OTOC vertex factor}
C_{12s}C_{23s'}C_{34s}C_{41s'}\;\is  \frac{\prod_{i =1}^4 \sqrt{\Gamma_8(v_i)}}{\prod_{j =1}^6 \Gamma(1\pm2\i s_j)}\, .
\eea
Here $\bigl(v_1,v_2,v_3,v_4\bigr)$ is short-hand for $\bigl((s_1,s_2,s), (s_2,s_3,s'),(s_3,s_4,s), (s_4,s_1,s')\bigr)$.

The dynamical $6j$ part of the OTOC is given by the fusion kernel that maps the s-channel conformal block describing the exchange of the matter particle with spin $\sfive$ to the t-channel conformal block describing the exchange of the matter particle with spin $\ssix$.  The kernel relating these two bases is then
given by the overlap of the two crossed SL(2,$\mathbb C)$
partial-waves~\cite{Liu_2019}
\bea
\biggl\{\begin{matrix}\spc {s_1}\spc  &\spc s_2\spc & \spc {s'}\spc\\
\spc {s_3}\spc & \spc  s_4\spc &\spc s\spc
\end{matrix}\biggr\}    \is 
\Biggl\langle\!\!  \raisebox{-5mm}{ \begin{tikzpicture}[scale=.7]
    \def\L{0.45}
    \draw[thick] ({-2*\L},{1.2*\L}) node[left] {\scriptsize $s_3$} -- ({-\L},0) -- (-{2*\L},-{1.2*\L}) node[left] {\scriptsize $s_4$};
    \draw[thick] ({-\L},0) -- ({\L},0) node[midway, above]{\small $s$};
    \draw[thick] ({2*\L}, {1.2*\L}) node[right] {\scriptsize $s_2$} -- ({\L},0) -- ({2*\L}, {-1.2*\L}) node[right] {\scriptsize $s_1$};
    \end{tikzpicture}} \Biggr|\! \raisebox{-7mm}{
    \begin{tikzpicture}[scale=.7]
    \def\L{0.45}
    \draw[thick] ({-1.2*\L},{2*\L}) node[left] {\scriptsize $s_1$} -- (0,{\L}) -- ({1.2*\L},{2*\L}) node[right] {\scriptsize $s_4$};
    \draw[thick] (0,{-\L}) -- (0,{\L}) node[midway, right]{\small ${s}'$};
    \draw[thick] (-{1.2*\L}, -{2*\L}) node[left] {\scriptsize $s_2$} -- (0,-{\L}) -- ({1.2*\L}, {-2*\L}) node[right] {\scriptsize $s_3$};
    \end{tikzpicture}}\Biggr\rangle \ = \; 
\frac{1}{V}    \int_{\mathbb C}{\prod_{i=1}^{4}\dd^2 z_i}
\; \Psi_{({\rm s})}(z_i)
{\Psi_{({\rm t})}(z_i)^*}\, .\qquad
\eea
Here ${\Psi_{({\rm s})}(z_i)}$ and ${\Psi_{({\rm t})}(z_i)}$ denote the full s-channel and t-channel conformal blocks.

The s- and t-channel conformal blocks can each be split into a product of two three point functions. This leads to the integral representation of the $6j$-symbol as the composite Witten diagram shown in \eqref{eq:OTOC-witten-diagram}, or equivalently, as the result of sewing together four conformal three-point ratios 
\bea \label{eq:dS3-6jp-tetra}
    \sixj{s_1}{s_2}{s'}{s_3}{s_4}{s}_{\mbc}  \is  \frac{1}{V}\Big( \prod_v e^{\i \phi_v}  \Big)  \int\! {\prod_{i=1}^{6}\dd^2 z_i} \langle \tilde{\ca{O}}_1 \tilde{\ca{O}}_2 \ca{O}_s \rangle \langle \ca{O}_2 \ca{O}_3 \tilde{\ca{O}}_{s'} \rangle \langle \tilde{\ca{O}}_s \tilde{\ca{O}}_3 \tilde{\ca{O}}_4 \rangle  \langle \ca{O}_4 \ca{O}_1 \ca{O}_{s'} \rangle \, \qquad\notag \\[-2mm]\\[-2mm]\notag
    \is\ \frac{1}{V} \int_{\mathbb C}\spc {\prod_{i=1}^{6}\dd^2 z_i} \, \biggl(\begin{array}{ccc}
        \tilde{s}_1 & \tilde{s}_2 & s \\
        z_1 & z_2 & z_5
    \end{array}\biggr)   \biggl(\begin{array}{ccc}
        s_2 & s_3 & \tilde{s}{}' \\
        z_2 & z_3 & z_6
    \end{array}\biggr)   \biggl(\begin{array}{ccc}
        \tilde{s}  & \tilde{s}_3 & \tilde{s}_4 \\
        z_5 & z_3 & z_4
    \end{array}\biggr)   \biggl(\begin{array}{ccc}
        s_4 & s_1 & s' \\
        z_4 & z_1 & z_6
    \end{array}\biggr) \, .
\eea
 In the second line we used the relation \eqref{3j symbol definition} between the SL(2,$\mathbb{C}$) Clebsch-Gordan coefficient and the conformal coordinate ratio. The expression \eqref{eq:dS3-6jp-tetra} is the standard definition of the SL(2,$\mathbb{C}$) $6j$-symbol and exhibits manifest tetrahedral symmetry. While fundamental, the formal integral \eqref{eq:dS3-6jp-tetra} is not yet practical for explicit computations. We will shortly proceed to evaluate the integrals, following \cite{Ismagilov2007RacahOperators}.

This completes our derivation of the rules for computing any time ordered and out of time ordered invariant correlators in  3D de Sitter. The general rules are summarized in equations \eqref{eq:propagator}-\eqref{eq:TOC removal} in the Introduction.  These rules for any diagram, crossed or uncrossed, uniquely follow from \slt{} representation theory.
 Given a general diagram, we use the split representation \eqref{eq:split representation-one} of the antipodal Green function and the Hartle--Hawking vertex identity \eqref{witten diagram identity}  to write it as an integral of \slt{} $3j$-symbols. The rules \eqref{eq:propagator}-\eqref{eq:vertex} for vertices and propagators follow from our choice of normalization \eqref{witten-diagram-3j-symbol}. The ``bubble removal'' rule \eqref{eq:TOC removal} follows from the same orthogonality relation \eqref{eq:3j orthogonality} we used in the computation of the four point TOC. Finally, the uncrossing rule \eqref{eq:uncrossing} follows from the recoupling identity \eqref{eq:uncrossing-3j} 
of the $3j$-symbols.

The formulas presented here all make use of the probe approximation with $G_N\to 0$. In an upcoming paper we will show that the results can be quite straightforwardly generalized to include $G_N$ effects, via the replacement of the Gamma functions via their $\sfq$-deformed analogues. Here we will focus on a different application, namely the specialization to observer anchored correlators in the heavy observer limit.

\subsection{OTOC as an SL(2,$\mathbb{C}$) 6\textit{j}-symbol}
\label{sec:OTOC:exact}
\vspace{-1mm}

Several explicit representations of the $\mathrm{SL}(2,\mathbb C)$
Racah coefficient are available. We use a symmetric Barnes
sum-integral, following \cite{Ismagilov2007RacahOperators, Derkachev:2019bcl,Derkachov_2022}.
The advantage of the symmetric expression is that it directly reflects the geometric structure of the $6j$-symbol: its arguments are the four vertex sums and
the three quadrilateral sums of a tetrahedron. In a separate paper, we will leverage this structure to give a semi-classical de Sitter gravity interpretation of the $\sfq$-deformed generalization of the $6j$-symbol.

\begin{figure}[t]
\centering
\begin{tikzpicture}[font=\normalsize, scale =.85]
  \foreach \x/\mode in {0/0,3.8/1,7.6/2,11.4/3}{
    \begin{scope}[xshift=\x cm]
      \coordinate (A) at (0,2.4);
      \coordinate (B) at (2.4,2.4);
      \coordinate (C) at (2.4,0);
      \coordinate (D) at (0,0);

      \draw[edge] (A)--(B)--(C)--(D)--cycle;
      \draw[edge] (A)--(C) (B)--(D);

      \ifcase\mode
        \foreach \v/\a/\b/\c in {A/B/C/D,B/A/C/D,C/A/B/D,D/A/B/C}{
          \draw[vertex]
            (\v)--($(\v)!6mm!(\a)$)
            (\v)--($(\v)!6mm!(\b)$)
            (\v)--($(\v)!6mm!(\c)$);
        }
        \node[text=vertexgreen,anchor=south east] at (.07,2.3) {$v_1$};
        \node[text=vertexgreen,anchor=south west] at (2.3,2.3) {$v_2$};
        \node[text=vertexgreen,anchor=north west] at (2.3,0.07) {$v_3$};
        \node[text=vertexgreen,anchor=north east] at (.07,0.07) {$v_4$};
      \or
        \draw[plaquette] (A)--(B)--(C)--(D)--cycle;
      \or
        \draw[plaquette] (A)--(D)--(B)--(C)--cycle;
      \or
        \draw[plaquette] (A)--(B)--(D)--(C)--cycle;
      \fi

      \ifnum\mode<2
        \draw[white,line width=2.5pt,line cap=butt]
          (1.03,1.37)--(1.37,1.03);
        \draw[edge] (1.02,1.38)--(1.38,1.02);
      \else
        \draw[white,line width=5.2pt,line cap=butt]
          (1.03,1.37)--(1.37,1.03);
        \draw[plaquette] (1.02,1.38)--(1.38,1.02);
      \fi

      \ifnum\mode=0
       \node at (1.2,-0.84)  {}; 
      \else
        \node at (1.2,-0.44) {\textcolor{red!80!black}{$p_{\mode}$}};
      \fi
    \end{scope}
  }
\end{tikzpicture}
\vspace{-4mm}
\caption{The four vertices and three plaquettes of a tetrahedron. }
\label{fig: plaquettes and vertices}
\end{figure}
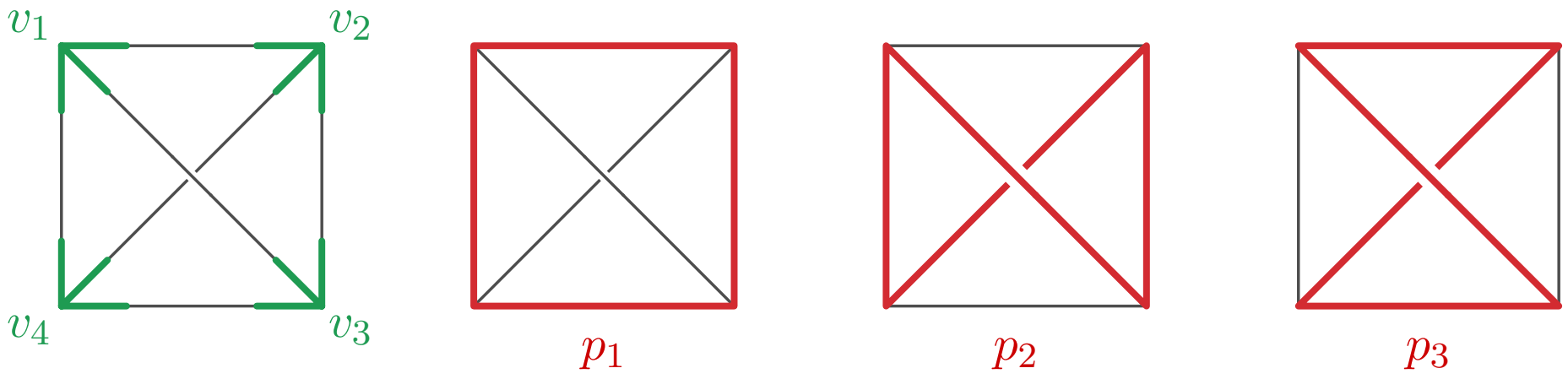

We define the vertex and plaquette variables (see figure \ref{fig: plaquettes and vertices})
\begin{align}
 v_1&=\i(s_1+s_2+s),& p_1&=\i(s_1+s_2+s_3+s_4), \nonumber\\
 v_2&=\i(s_2+s_3+s'),&
 p_2&=\i(s_1+s_3+s+s'),
 \nonumber\\
 v_3&=\i(s_3+s_4+s),& p_3&=\i(s_2+s_4+s+s'),\nonumber\\
 v_4&=\i(s_1+s_4+s'),&p_4&=0.
 \label{eq:vertex symm}
\end{align}
These four vertex and three plaquette combinations satisfy the balancing condition 
\bea
\sum_{r=1}^4 v_r=\sum_{j=1}^3 p_j.
\eea
Note that the $6j$-symbol is non-zero only if parity of the spin is preserved at each vertex, i.e. $\Re(v_i) \in \mathbb{Z}/2$. In the convention used in \eqref{eq:dS3-6jp-tetra}, the $6j$ amplitude can be expressed as
\bea
 {\   \sixj{s_1}{{s}_2}{s'}{s_3}{{s}_4}{{s}}_{\mbc}
 \, =\,
\biggl[\,{\prod_{j=1}^4\mathsf{V}(v_j)}
    \biggr]  \,S(p,v)\,.
 \ \large{}_{\strut}^{\strut}}
 \label{eq:6jsymm}
\eea 
The vertex 
factor is
\bea \label{my vertex q def}
   \mathsf{V}(v) \is \!\!\!\!
    \prod_{\substack{
    \sigma_1,\sigma_2,\sigma_3=\pm 1\\
    \sigma_1\sigma_2\sigma_3=-1
}}\! \sqrt{\frac{\Gamma\left(\frac{1}{2} + \i \sigma_1 s_{1} + \i \sigma_2 s_2+ \i \sigma_3 s_3\right)}{\Gamma\left(\frac{1}{2}-\i \sigma_1 s_{1}^* -\i \sigma_2 s_2^* - \i \sigma_3 s_3^* \right)}} \, ,
\eea
where $s_{1,2,3}$ are the three labels at the vertex $v$. The kernel $S(p,v)$ is given by the double Barnes integral/sum
\begin{equation}
    S(p,v)= \frac{\pi^2}{2} \sum_{m\in \mathbb{Z}}\int_{-\infty+ic}^{\infty+ic} \d \nu\,
 \prod_{j=1}^4
 \frac{\Gamma(\frac12+ v_j+z_+)\Gamma(p_j^*+ z_-)}
      {\Gamma(1+p_j+z_+)\Gamma(\frac12+v_j^*+ z_-)}, 
      \qquad \ \ z_\pm =\frac m2\pm \i\nu
      .
      \label{eq:Mellin Barnes symm}
\end{equation}
The integration contour is chosen so that $ -\frac{1}{2} < \text{Re}\{i\nu\}<0$, which separates the two pole families. 
Equations \eqref{eq:6jsymm}-\eqref{eq:Mellin Barnes symm} are manifestly symmetric under tetrahedral symmetry. This property will pay substantial dividends in the study of their $\sfq$-deformation and the relationship with tetrahedral volumes and semi-classical de Sitter gravity amplitudes \cite{Verlinde:2026upcoming}. 

\par For more concrete computations, the Mellin-Barnes integral \eqref{eq:Mellin Barnes symm} can be evaluated explicitly using Lemma $2$ of \cite{Ismagilov2007RacahOperators}.
One closes the $\i\nu$ integration contour to the left, and picks up the poles at $\i\nu=-v_s-(m+1)/2-n$, where $n\in \mathbb{Z}_{\geq 0}$ , $m+n + 2 \Re(v_s)\geq0$, and $s=1, \dots, 4$. The result is given by four families of ${}_4 F_3 \times {}_4 F_3$ functions, one per vertex: 
\begin{equation}
\begin{split}
  {S}(p,v)  & =  \pi^3 \sum_{r=1}^4\, R_r(p,v)\smpc \; {}_4F_3\!\left(
 \begin{matrix}\{\frac12-p_j+v_r\}_{j=1}^4\\ \{1-v_j+v_r\}_{j\ne r}\end{matrix};1\right) {}_4F_3\!\left(
 \begin{matrix}\{\frac12+p^*_j-v_r^*\}_{j=1}^4\\ \{1+v_j^*-v_r^*\}_{j\ne r}\end{matrix};1\right) ,
\\[2.5mm]
 & \qquad \qquad\ R_r(p,v)   \hspace{-1mm}  = \prod_{j\ne r}
 \frac{\Gamma(v_j-v_r)}{\Gamma(1+v_j^*-v_r^*)}
 \prod_{j=1}^4
 \frac{\Gamma(\frac12+p_j^*-v_r^*)}{\Gamma(\frac12+p_j-v_r)} \, .
 \label{eq:OTOC:residues}
\end{split}
\end{equation}
Note that in the spinless case the above answer simplifies, as the two hypergeometric functions coincide. The two
identical hypergeometric factors then arise from the two complex-coordinate
sectors of the scalar partial wave\footnote{This form also makes it possible to write the \slt\ $6j$-symbol as a paired set of $\mathrm{SU}(1,1)$ couplings.}.  
The above formulas are also invariant under shadow transformations of any label
and Regge transformations; these are helpful for relating different available explicit expressions for the $6j$-symbol.  Consistency of the crossings further requires the $6j$-symbol to satisfy orthogonality and the pentagon identity. 
For both identities, it is crucial that the sum includes spinning states.  
We have collected some of the properties of the \slt\ $6j$-symbols in Appendix \ref{app:sl2c identities}. We will now study the above explicit expression for the OTOC in the  limit where the observer's mass is much bigger than the energy of the matter particles.

\medskip

\subsection{Heavy observer limit}\label{sec:heavy observer}
\vspace{-1mm}

\par Thus far we mainly discussed the TOCs and OTOC in energy space, for generic values of the observer's masses $m_i = \sqrt{1+4s_i^2}$. To make contact with the experience of a semiclassical observer in $\rm{dS}_3$, we consider the limit where the energy on the observer legs is much bigger than the energy of the emitted particles. In particular, we will set 
\begin{equation}
s_{i}=M+\epsilon_i, \qquad\sum_i\epsilon_i=0, \qquad  M\to\infty.
\label{eq:energysum}
\end{equation}

We will need one extra ingredient to reproduce the experience of an observer. Our diagrammatic rules are derived using the antipodal propagator as a building block.  As illustrated in figure \ref{fig:holoscreen}, the resulting dictionary corresponds to placing the holographic screen on the halfway point between the north and south pole observers. This identification is found to be compatible with infinite KMS temperature.
A de Sitter observer, however, is located at the pole and expected to measure one-sided correlators and feel an ambient physical temperature $\beta = 2\pi$~\cite{Gibbons:1977mu}.

There are two possible ways of describing the experience of the observer worldline from the perspective of our holographic screen. One method is to define the reconstructed observer operators by translating the screen observables by one quarter of a thermal circle, shifting the argument of all operators by $t \to t \pm \frac{\i\pi}{2}$. This prescription was used in \cite{Narovlansky:2023lfz} in the context of the dS/SYK proposal. Here we will follow a slightly different but equivalent route of placing a thermal factor $e^{-2\pi H}$ into the trace\footnote{We will first keep $\beta$ generic to highlight the effect of this insertion, and then specialize to $\beta=2\pi$.}. As we now show, doing this turns the antipodal two-point function into a regular podal two-point propagator, with the proper $\beta=2\pi$ KMS periodicity $G_P(t) = G_P(-2\pi \i - t)$. The temperature also shifts the argument of the four point TOC and OTOC in a way that will be important for the positivity discussion of section \ref{sec:positivity}.

\subsubsection*{Two-point function}
\vspace{-1mm}
Let us start with the two-point function. In the heavy mass limit, the observer worldlines dynamically decouple and the invariant two-point function reduces to the matter propagator evaluated at a fixed proper time difference\footnote{In preparation for the discussion of section \ref{sec:positivity}, let us rename $\Phi_s \to \tred{W}$ and $\Phi_{s'} \to \tdb{V}$ the operators for the emission/absorption of a matter particle with weight $s$ and $s'$ respectively.} 
\bea \label{eq:two point function shifted}
\; \boldsymbol{A}_s(t_1,t_2) & \equiv & {\rm Tr}\bigl(e^{-\beta H }\wick{\c1{\tred{W(t_2)}}\c1{{\tred{W(t_1)}}}} \bigr)\label{2pt observer}
= {e^{-2\beta M} }G_s(t_{21}+\i\beta/2).
\eea
Note that when $\beta = 0$, we recover the unit normalized antipodal Green's function,
\bea
G_s(t)\equiv \frac{\sin(2 st)}{2s \sinh(t)}, \qquad G_s(0)=1,
\eea 
which indeed has infinite KMS temperature. At $\beta = 2\pi$ we get the usual Bunch-Davies Green function, corresponding to the two-point function of a one-sided  observer. 

To derive the above result, it is useful to parametrize the energies by
\begin{equation}
s_1=M+\omega/2, \qquad s_2=M -\omega/2, \qquad M\gg \,\omega.
\end{equation}
In the $M\to\infty$ limit, the amplitude becomes 
\bea
\label{eq:two-point-fourier}
 & & {\boldsymbol{A}}_s(t_1,t_2)\,  =\, \int_\mathbb{R} \d \omega \,  e^{-2 \i \omega(t_{21} + \i \beta/2)}  {\boldsymbol{A}}_s(\omega) 
 \\[3mm]
 \label{spectral-two-point}
 {\boldsymbol{A}}_s(\omega)\spc  \is \spc  e^{-2\beta M}
 \, \frac{\pi \rho(s)}{2 \cosh(\pi (s \pm \omega))},\qquad \ \rho(s) = \frac{1}{\Gamma(1 \pm 2 \i s)}\, .
\eea
The above expression \eqref{eq:two-point-fourier} can be recognized as the Fourier integral representation of the antipodal two-point function \eqref{2pt observer}.
Finally, it will also be useful to decompose the two point function as
 \bea
 \label{eq:green-k-factors}
{\ G_{s}(t)
= {2} \rho(s)
  \int_0^\infty \!\! \d p\spc p \spc
  K_{2\i s}(pe^{t/2})K_{2\i s}(pe^{-t/2}) \ ,\large{}_{\strut}^{\strut}}
  \eea
where we recognize  horizon wavefunctions integrated over the Kruskal momenta $p$ (see Appendix~D of~\cite{Chen:2026boh}).

\subsubsection*{Four-point TOC}

\vspace{-1mm}
Next we consider the four-point TOC 
\bea
{\mathcal A}_{\mathrm{TOC}}(\boldsymbol{t}) \is 
 \; {\rm Tr} \Bigl[ e^{- \beta H} \wick{\c1{\tdb{V(t_4)}} \c1{\tdb{V(t_3)}}\c2{\tred{W(t_2)}}\c2{\tred{W(t_1)}}}  \Bigr] \,.
\eea
We find that in the heavy mass limit, it factorizes into the product of two two-point functions, however, with a non trivial shift 
\bea\label{eq:factorization TOC}
\; {\mathcal A}_{\mathrm{TOC}}(\boldsymbol{t}) \is {e^{-2 \beta M}}G_{s'}(t_{43}+\i\beta/4) G_s(t_{21}+\i\beta/4)  \, . 
\eea
To derive this result, we parameterize the principal series parameters as follows
\begin{equation}
\begin{split}
    s_1 & = M  -\textstyle\frac{k}{2} - \frac{\omega} 4 - \frac{\nu}{4},  \qquad
    s_2  = M  -\textstyle{\frac{k}{2} + \frac{3\omega}{4}  - \frac{\nu}{4}},  \\[2mm]
    s_3 & = M  +\textstyle \frac{k}{2} - \frac{\omega}{4}  - \frac{\nu}{4},  \qquad
    s_4  = M  +\textstyle \frac{k}{2} - \frac{\omega}{4} + \frac{3\nu}{4}.
\end{split}
\end{equation}
Here $\omega$ and $\nu$ are the jumps $\omega = s_2 - s_1$ and $\nu = s_4 - s_3$ across the matter insertions, while $k = s_3 - s_1$. The energy space amplitude factorizes for $M \to \infty$ into the product of two spectral two-point amplitudes \eqref{spectral-two-point}.  The trace then turns into the product
of  two integrals that give the shifted propagators in equation \eqref{eq:factorization TOC}.

The expression \eqref{eq:factorization TOC} looks perhaps slightly counter-intuitive, since usually the four-point TOC factorizes due to thermalization when the $(3,4)$ and $(1,2)$ operator insertions are separated by more than a few thermal time scales. In our setup, factorization happens for a different reason: the TOC factorizes when $M\to \infty$ (at $G_N= 0$), even at small time separations. In the large mass limit with {\it fixed} average worldline energy (given by the large mass $M$) the energy space amplitude is a factorized function of the energy differences of the observer's worldlines. This causes the Boltzmann weight $e^{-\beta H}$ in the trace to distribute evenly among the four intermediate time domains, leading to the extra $+ \i \beta/4$ shift in \eqref{eq:factorization TOC}.

\subsubsection*{Four-point OTOC}
\vspace{-1mm}
\label{sec:OTOC:heavy}
Next we consider the four point OTOC in the time domain. We first set $\beta=0$:
\bea\label{eq:4 pt OTOC general}
{\mathcal F}_{\mathrm{OTOC}}(\boldsymbol{t}) \is {\rm Tr}\Bigl(
  \wick{
    \c2{\tdb{V(t_4)}}
    \c1{\tred{W(t_3)}}
    \c2{\tdb{V(t_2)}}
    \c1{\tred{W(t_1)}} } \Bigr)\, .
\eea
To write the spectral OTOC, we keep the matter  labels $s$ and $s'$ fixed and take the four observer energy labels large and nearly equal:
\bea
 s_i\is M+\epsilon_i,
 \qquad Q=\epsilon_1-\epsilon_2+\epsilon_3-\epsilon_4, \qquad \sum_{i=1}^4 \epsilon_i =0\, .
 \label{eq:OTOC:heavyscaling}
\eea
The finite energies $\epsilon_i$ encode the recoil inside a narrow microcanonical window. The combination $Q$ can be identified as the scramblon momentum mediating the shockwave interaction between the two matter particles.

\par To compute the heavy mass limit of the $6j$  \eqref{eq:OTOC:residues} it is convenient to use its shadow invariance to replace $s_1 \to -s_1$ and $s_4 \to -s_4$. In this orientation, $v_1$ and $v_3$ remain finite, and only the two associated pole families ($r=1,3$ in \eqref{eq:OTOC:residues}) survive at leading order.  The combination $v_3-v_1=\i Q$ gives the ratio of $\Gamma$ functions in \eqref{eq:OTOC:S} below; the other combinations are of order $M$ and can be simplified using Stirling's formula. Finally, the  $_{4}F_3$ factors multiplying the vertices go to $1$ in the heavy mass limit. The energy space OTOC can then be organized in terms of a scattering event between two asymptotic wavefunctions $\Psi_s$ and $\Psi_t$, mediated by a scramblon interaction encoded in a scattering matrix $\ca{S}(\i Q)$: 
\bea
& &\mathbf A_{\mathrm{OTOC}}(\mathbf{s})=\mathcal{N}\left(  \ca{S}(\i Q) \Psi_s \Psi_t^*+\ca{S}(-\i Q) \Psi_s^* \Psi_t\right), \quad \mathcal{N}=\frac{\pi^3 \rho(s) \rho\left(s^{\prime}\right)}{64 M^6}.
\label{eq:mathcaln}
\eea
 The above expression holds for spinless particles, with the star denoting complex conjugation. 
The notation $\Psi_s,\Psi_t$ labels the two channels of the four-point conformal block. Explicitly, the $\ca{S}$-matrix and the asymptotic wavefunctions read
\bea
& & \qquad \mathcal{S}(\i Q)
\, = \, (2M)^{2\i Q}\frac{\Gamma(\i Q)}{\Gamma(1-\i Q)},
 \label{eq:OTOC:S}\\[2mm]
& & \Psi_s
 = \Gamma\!\left(\spc \tfrac12+\i \epsilon_{21}\pm \i s\spc \right)
   \Gamma\!\left(\spc \tfrac12+\i \epsilon_{43}\pm \i s\spc \right),
 \nonumber\\[1.5mm]
 & &\Psi_t
=  \Gamma\!\left(\spc \tfrac12+\i\epsilon_{14}\pm \i s'\smpc \right)
   \Gamma\!\left(\spc \tfrac12+\i \epsilon_{32}\pm \i s'\smpc \right).
 \label{eq:W-semi-class}
\eea
To pass to the time domain, it is convenient to  introduce the energy differences 
\begin{equation}
\omega = \frac{1}{2} (\epsilon_2-\epsilon_1 - \epsilon_4 + \epsilon_3), \qquad \ \nu = \frac{1}{2} (\epsilon_1+\epsilon_2-\epsilon_3-\epsilon_4).
\end{equation}
The two asymptotic wavefunctions then factorize as $\Psi_s= \Psi_s(\omega, Q)$ and $\Psi_{t}= \Psi_{s'}(\nu, -Q)$, and the measure factors of the four observer energies cancel with the $M$-dependent factor.  The normalized OTOC integral then becomes\footnote{Here we renormalized $\mathbf{A}_{\rm OTOC}$ by a factor of $64M^6$. This factor arises from the measure via
\begin{equation}
    \frac{\prod_{i=1}^4 \mu\left(s_i\right)}{\mu(M)} \sim 64 M^6, \quad \mu(s)=4 s^2,
\end{equation}
where dividing by $\mu(M)$ is due to the choice of microcanonical window.}
\bea \label{OTOC general time dependence}
\mathcal{F}_{\mathrm{OTOC}}(t)=\int_{\mathbb{R}^3} \frac{\d Q \d \omega \d \nu}{(2 \pi)^3} e^{2 \i Q t+2 \i \omega t_{13}+2 \i \nu t_{42}} \mathbf{A}_{\mathrm{OTOC}}(Q, \omega, \nu) \, ,
\eea
with $2t = t_4 -t_3+t_2-t_1$. We will often choose the special configuration with $t_{13} = t_{42} = 0$. 

The formulas \eqref{eq:OTOC:S}-\eqref{OTOC general time dependence} should be compared with the known expressions for the shockwave amplitude in dS$_3$ in the recoil limit~\cite{Chen:2026boh} (see also the dS$_2$ recoil calculation of~\cite{Kolchmeyer:2024fly}). The precise relationship can be made transparent by rewriting the scattering matrix as an integral over the impact parameter $\phi$ of a two-particle collision at the dS$_3$ horizon
\bea 
\label{scattering amplitude i epsilon}
 & & \qquad \ca{S}(\i Q) = e^{\mp \pi Q}  \ca{S}_\pm(\i Q),\\[3mm]
\ca{S}_\pm(\ii Q) \is (4M)^{2 \i Q} \Gamma(2 \i Q) \int_{-\pi}^{\pi}\! \frac{\d \phi}{\pi} \, (4 \cos(\phi) \pm \i 0)^{-2 \i Q}.\qquad
\label{eq:s-integrals}
\eea
The $\cos(\phi)$ changes sign inside the integration region, which requires an $\ii \epsilon$-prescription.
The resulting two scattering kernels $\ca{S}_\pm(\ii Q)$ are identical to the energy kernel of the observer OTOC derived from semi-classical de Sitter gravity considerations~\cite{Chen:2026boh}.
Indeed, performing the Fourier integral over $Q$ leads to 
\bea
    \int\! \d Q \, e^{2\i Q t} \LL[\LL( \frac{pq}{4}\RR)^{\!-2 \i Q} \ca{S}(\i Q) + {\rm c.c.} \RR] = \int_{-\pi}^{+\pi}\!\!\! \d \phi \smpc\LL[ e^{\mp \i  \frac{pq\smpc e^{t}}{4M}\! \cos(\phi)}+e^{\pm \i \frac{pq e^{-t}}{4M}\! \cos(\phi)}  -1 \RR]\, ,\quad
    \label{eq:kruskal-fourier}
\eea 
which can be recognized as the s-wave scattering amplitude  
between two de Sitter shockwaves with Kruskal momentum $p_+=p$ and $p_-=q$ \cite{tHooft:1987vrq, 'tHooft:1990fr, Chen:2026boh}. Note, however, that our amplitude ${\cal F}_{\rm OTOC}(\boldsymbol{t})$ in \eqref{eq:mathcaln}-\eqref{OTOC general time dependence} does not correspond to either of the two observer-centric OTOCs: its kernel $S(\ii Q)$ differs from the observer kernels ${\mathcal S}_\pm(\ii Q)$ by a relative factor of $e^{\pm \pi Q}$.   

\def\y{{\textcolor{gray!70!black}{y}}}
Setting $t_{13}=t_{24} = 0$, one can easily perform the $\omega,\nu$ integrals in \eqref{OTOC general time dependence}. This yields 
\bea
   & & \hspace{-8mm} {\mathcal F}_{{\mathrm{OTOC}}}(t) \, = \,  \rho(s)\rho(s^\prime) \int_{\mathbb{R}}\frac{dQ}{2\pi} e^{2\ii Q\smpc t}\Bigl[\spc \mathcal{S}(\ii Q)\psi_{s}\psi_{s^{\prime}}+ \mathcal{S}(-\ii Q)\psi^*_{s}\psi^*_{s^{\prime}}\spc \Bigr],\\[2.5mm]
   & & \qquad \quad 
   \psi_{s}\, =\, \frac{\Gamma(1-\i Q)^{2}\Gamma(1-\i Q\pm2 \i s)}{\Gamma(2-2\i Q)}\, .
\eea
Performing the $Q$ integral gives 
\bea \label{eq:OTOC-result}
& & \ {\mathcal F}_{{\mathrm{OTOC}}}(t)\, = \, B\biggl(\frac{e^{t}}{4M}\biggr)+B\biggl(\frac{e^{-t}}{4M}\biggr)-1,\\[3mm] \label{eq:B-integral}
            B(z) \is 4 \rho(s)\rho(s') \int^{\infty}_{0}\!\!\dd p\spc \, \dd q\,\bigl( p K_{2\i s}(p)^{2}\bigr)\bigl( qK_{2\i s'}(q)^{2}\bigr)\, J_{0}(zpq)\,.
\eea
This integral form 
of the OTOC highlights the structure of the shockwave interaction. The two factors $p K_{2\i s}(p)^2$ and $q K_{2\i s'}(q)^2$ are the asymptotic wavefunctions of the shockwaves with Kruskal momentum $p$ and $q$. The Bessel function $J_{0}(e^{\pm T} pq/ 4M)$ encodes the scattering interaction between them, which is exponential in their time of flight. 
Indeed, removing the $J_{0}$ factor from the integrand in \eqref{eq:B-integral} reduces the integral to the factorized product of two thermal two-point functions 
    $G_{s}(t_{31})  G_{s'}(t_{42})$  
evaluated at $t_{31} = t_{42} = 0$, yielding the normalized TOC amplitude $\mathcal A_{\rm TOC}(0) = 1$. 

\par If we turn the temperature $\beta$ back on, the calculation of the heavy mass OTOC carries through almost unchanged. The only effect of the temperature is to introduce an imaginary shift $t_{i,i+1} \to t_{i,i+1} - \i \beta/4$,  so that $t_{13} \to t_{13} - \i \beta/2$ and $t_{24} \to t_{24} - \i \beta/2$ in \eqref{OTOC general time dependence}. If we specialize to the configuration $t_{13} = t_{24} = \i \beta/2$, when the matter operators are inserted at opposite points of the thermal circle, the answer takes the form
\bea\label{eq:4 pt OTOC beta generic}
 {\rm Tr}\Bigl( 
  \wick{ \y
    \c2{\tdb{V(t)}} \y 
    \c1{\tred{W(0)}}\y
    \c2{\tdb{V(t)}}\y
    \c1{\tred{W(0)}} } \Bigr) = {\mathcal F}_{\mathrm{OTOC}}(t),  \qquad \y = e^{-\frac\beta 4 H},
\eea
with ${\mathcal F}_{\mathrm{OTOC}}$ the $\beta = 0$ OTOC \eqref{eq:OTOC-result}. Here we renormalized the $\beta = 2\pi$ correlator with an overall factor of $e^{-2\beta M}$, which by our energy constraint is the only effect of the $\y$ insertions.

Equation \eqref{eq:4 pt OTOC beta generic} is a useful hint for how  ${\mathcal F}_{\rm OTOC}$ relates to the de Sitter OTOC measured by an observer at the center of the static patch. There are two different observer-anchored real-time de Sitter OTOCs, denoted by 
$\ca{F}_{12}$ and $\ca{F}_{14}$ in  \cite{Chen:2026boh}. They are given by the integral expression \eqref{OTOC general time dependence} with the scattering kernel $\mathcal S(\ii Q)$ replaced by $\mathcal S_\pm(\ii Q)$. The integrals ${\mathcal S}_\pm$ in \eqref{eq:s-integrals}
depend on a $\pm \i 0$ prescription that specifies the choice of Lorentzian continuation. Our definition of the OTOC in terms of the SL(2,$\mathbb{C}$){} $6j$-symbol, on the other hand, leads to a single unique amplitude~$\ca{F}_{\rm OTOC}(t)$. The Lorentzian observer OTOCs are related to our basic OTOC by an imaginary time shift\footnote{Here we rescale $\ca{F}_{12}(t)$ and $\ca{F}_{14}(t)$ of \cite{Chen:2026boh} so that $\ca{F}_{12}(0) = \ca{F}_{14}(0) = 1$ at leading order.}:
\bea \label{eq:otoc-time-shift}
   {\quad \ca{F}_{12}(t) = \ca{F}_{\rm OTOC}\Big(t+ \frac{\i\pi}{2}\Big)  \,, \qquad \ca{F}_{14}(t) = \ca{F}_{\rm OTOC}\Big(t- \frac{\i\pi}{2}\Big) \, .\quad\large{}_{\strut}^{\strut}}
\eea
These time shifts can be recovered from \eqref{eq:4 pt OTOC beta generic} by setting the temperature seen by the observer to $\beta = 2\pi$, and positioning a pair of operators at the north pode and a pair at the south pode. The choice of $\pm \i 0$ then corresponds to the two different ways of ordering $\tdb{V}\tred{W}$ and $\tred{W}\tdb{V}$ along each observer's worldline. 

The $\beta = 0$ $\ca{F}_{\rm OTOC}(t)$ can be given an interpretation from the point of view of an observer at $\beta = 2\pi$ as an OTOC where one of the two pairs of operators is located half-way through the thermal circle. In pictures:
\begin{equation*}
\def\CircleRadius{1.25cm} 
\pgfmathsetmacro{\CircleScale}{\CircleRadius/(1.4cm)}
\begin{tikzpicture}[
    scale=\CircleScale,
    transform shape,
    line width=0.9pt,
    every node/.style={font=\footnotesize, inner sep=1pt}
]
    \newcommand{\chordcircle}[3]{%
        \draw (0,0) circle[radius=1.4cm];
        \draw[blue] (#1:1.4) -- (#2:1.4);
        \draw[red]  (0:1.4) -- (180:1.4);
        \foreach \a in {#1,#2,0,180}
            \fill (\a:1.4) circle[radius=1.6pt];

        \node[right=5pt, red] at (0:1.33)   {$W(0)$};
        \node[left=5pt, red]  at (180:1.33) {$W(-\i\pi)$};

        \node[anchor=base, font=\large] at (0,-2.45)
            {$\ca{F}_{#3}(t)$};
    }

    \begin{scope}
        \chordcircle{10}{190}{12}
        \node[above right=5pt, blue] at (0:1.33)   {$V(t)$};
        \node[below left=5pt, blue]  at (180:1.33) {$V(t-\i\pi)$};
    \end{scope} 
    \begin{scope}[shift={(6,0)}]
        \chordcircle{90}{270}{\mathrm{OTOC}}
        \node[above=5pt, blue] at (90:1.33)  {$V(t-\i\pi/2)$};
        \node[below=5pt, blue] at (270:1.33) {$V(t-3\i\pi/2)$};
    \end{scope}
    \begin{scope}[shift={(12,0)}]
        \chordcircle{-10}{-190}{14}
        \node[below right=5pt, blue] at (0:1.33)   {$V(t)$};
        \node[above left=5pt, blue]  at (180:1.33) {$V(t-\i\pi)$};
    \end{scope}
   \end{tikzpicture}
\end{equation*}
Here the figures indicate the Euclidean time configuration when $t$ is real.
Given that $\ca{F}_{\rm OTOC}(t)$ is defined purely via \slt{} representation theory, this indicates that the holographic screen sits  halfway through the north and south static patch observers. The amplitudes $\ca{F}_{12}(t)$ and $\ca{F}_{14}(t)$ are then obtained by moving the two $\tdb{V}$ operators by $\pm \i \pi/2$, away from the holographic screen and onto the observer worldlines.



\medskip

\section{Positivity bounds}\label{sec:positivity}

\vspace{-1.5mm}

\par In the previous sections, we have developed combinatorial rules for computing correlators in 3D de Sitter space, anchored on the dynamical worldline of a static patch observer. The rules that govern the structure of the time-ordered and out-of-time ordered correlators are uniquely specified by \slt{} representation theory. The coherent and consistent structure of the amplitudes points towards the existence of a unitary quantum system on which the invariant operators that emit and absorb particles act as hermitian operators. It is then natural to ask if our de Sitter correlators can arise from a holographic quantum theory. In this section we will study the TOC and OTOC in the heavy observer mass limit \eqref{OTOC general time dependence} and provide concrete evidence that the observer correlators we have computed are indeed compatible with the existence of such a holographic theory. From here on, 
$\tred{W}$ and $\tdb{V}$ denote operators that govern the emission/absorption of matter particles by the observer with labels $s$ and $s'$ respectively.

Given the central role of the observer worldline, it might be logical to assume that the holographic dictionary identifies local worldline operators with local operators in the dual quantum system. However, our combinatorial rules instead indicate that the basic observables in the microscopic theory are placed on a holographic screen depicted in figure \ref{fig:holoscreen} that sits halfway between two antipodal static patch observers. In particular, the two point function is identified with the antipodal de Sitter propagator
\bea
{\rm Tr}\bigl( \wick{\c1{\tred{W(t)}}\c1{\tred{W(0)}}}\bigr) \is {G_s(t), \qquad \qquad G_s(0)} = 1.
\eea
The corresponding normalized antipodal TOC is normalized~to 
\bea
{\mathcal A}_{\rm TOC}(t) \is  {\rm Tr}\Bigl(
  \wick{ \c1{\tdb{V(\mbox{$t$})}}
    \c1{\tdb{V(t)}} \c1{\tred{W(\mbox{$0$})}}
    \c1{\tred{W(0)}}}\Bigr) = {G_{s'}(0)}{G_s(0)} = 1.
    \label{eq:TOC def}
\eea 
Similarly, our basic OTOC
\bea
 \label{beta=0 OTOC}
{\mathcal F}_{\rm OTOC}(t) =  {\rm Tr}\Bigl(
  \wick{ \c2{\tdb{V(\mbox{$t$})}}
    \c1{\tred{W(\mbox{$0$})}}
    \c2{\tdb{V(t)}}
    \c1{\tred{W(0)}} }\Bigr)
\eea 
is related to the two possible choices for the observer anchored OTOCs $\mathcal{F}_{12}(t)$ and $\mathcal{F}_{14}(t)$ via the imaginary time shift
\eqref{eq:otoc-time-shift}.
We will argue that the amplitude ${\mathcal F}_{\rm OTOC}(t)$ is a natural candidate to be identified with an OTOC of the microscopic theory. 

The Lorentzian OTOCs $\ca{F}_{12}$ and $\ca{F}_{14}$ encode the shockwave scattering process as seen from the perspective of a local de Sitter observer situated at the center of the static patch. From the observer's perspective, the s-wave amplitude between two positive-static-patch-energy modes looks like a gravitational scattering process between two negative-Kruskal-momentum modes near the horizon~\cite{Aalsma:2020aib,Aalsma:2021kle,Chen:2026boh}. As a result, the amplitudes $\ca{F}_{12}$ and $\ca{F}_{14}$ initially grow larger
\bea
|\mathcal{F}_{12}(t)| \geq |\mathcal{F}_{12}(0)|, \qquad  
|\mathcal{F}_{14}(t)| \geq |\mathcal{F}_{14}(0)|\,.
\label{eq:anti-scrambling-Fs}
\eea
This behavior should be contrasted with the decreasing amplitudes that describe the shockwave scattering near AdS black hole horizons~\cite{Shenker:2013pqa,Shenker:2014cwa}. The growing behavior \eqref{eq:anti-scrambling-Fs} is often referred to as anti-scrambling~\cite{Harlow:2026pwe,Cui:2026bcd,Milekhin:2026tbi}.

Our $\ca{F}_{\rm OTOC}$, on the other hand, is the unique \slt-invariant amplitude that sits in between the two analytic continuations $\ca{F}_{12}$ and $\ca{F}_{14}$ via the $\pm \i \pi/2$ time shift \eqref{eq:otoc-time-shift}. As we will see, this imaginary time shift turns the anti-scrambling  behavior into regular scrambling behavior that respects the  positivity bounds of \cite{Maldacena:2015waa,Chen:2026boh}. 
 In particular, we will show that the basic OTOC \eqref{eq:basic-otoc} satisfies the Cauchy-Schwarz inequality 
and exhibits normal scrambling behavior
\bea
|{\mathcal F}_{\rm OTOC}(t)|  & \leq& |{\mathcal A}_{\rm TOC}(t)|,\qquad \quad
|{\mathcal F}_{\rm OTOC}(t)| \, \leq\,  |{\mathcal {F}_{\rm OTOC}}(0)|.
\eea
As we will see, these unitarity and scrambling bounds are perfectly compatible with the anti-scrambling behavior  \eqref{eq:anti-scrambling-Fs} of the Lorentzian observer anchored OTOCs defined by the relation \eqref{eq:otoc-time-shift}. This opens the possibility that our amplitude can be represented as a tracial OTOC of a regular unitary quantum system. For a related tracial OTOC obtained by integrating over observer masses above a threshold, see Appendix~F of~\cite{Chen:2026boh}.

\subsection{Positivity at $\beta = 0$}

\vspace{-1mm}

\par
\begin{figure}
    \begin{center}
    \hspace{-0.2 in}
    \begin{minipage}{0.45\textwidth}
        \centering\includegraphics[height=5.6cm]{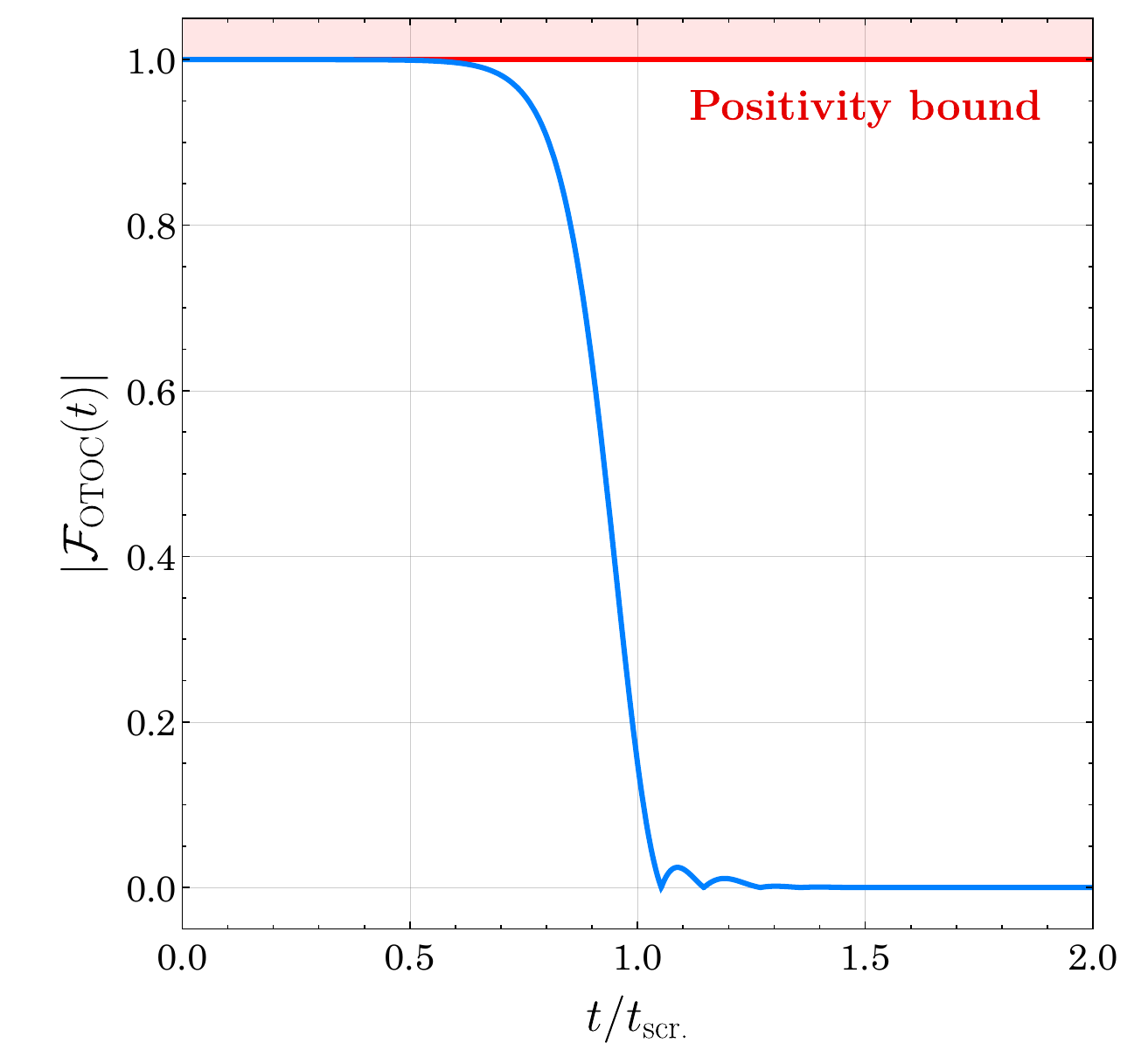}
    \end{minipage}
    \begin{minipage}{.04\textwidth}
        $\;$
    \end{minipage}
    \begin{minipage}{0.45\textwidth}
        \centering\raisebox{.1mm}{\includegraphics[height=5.6cm]{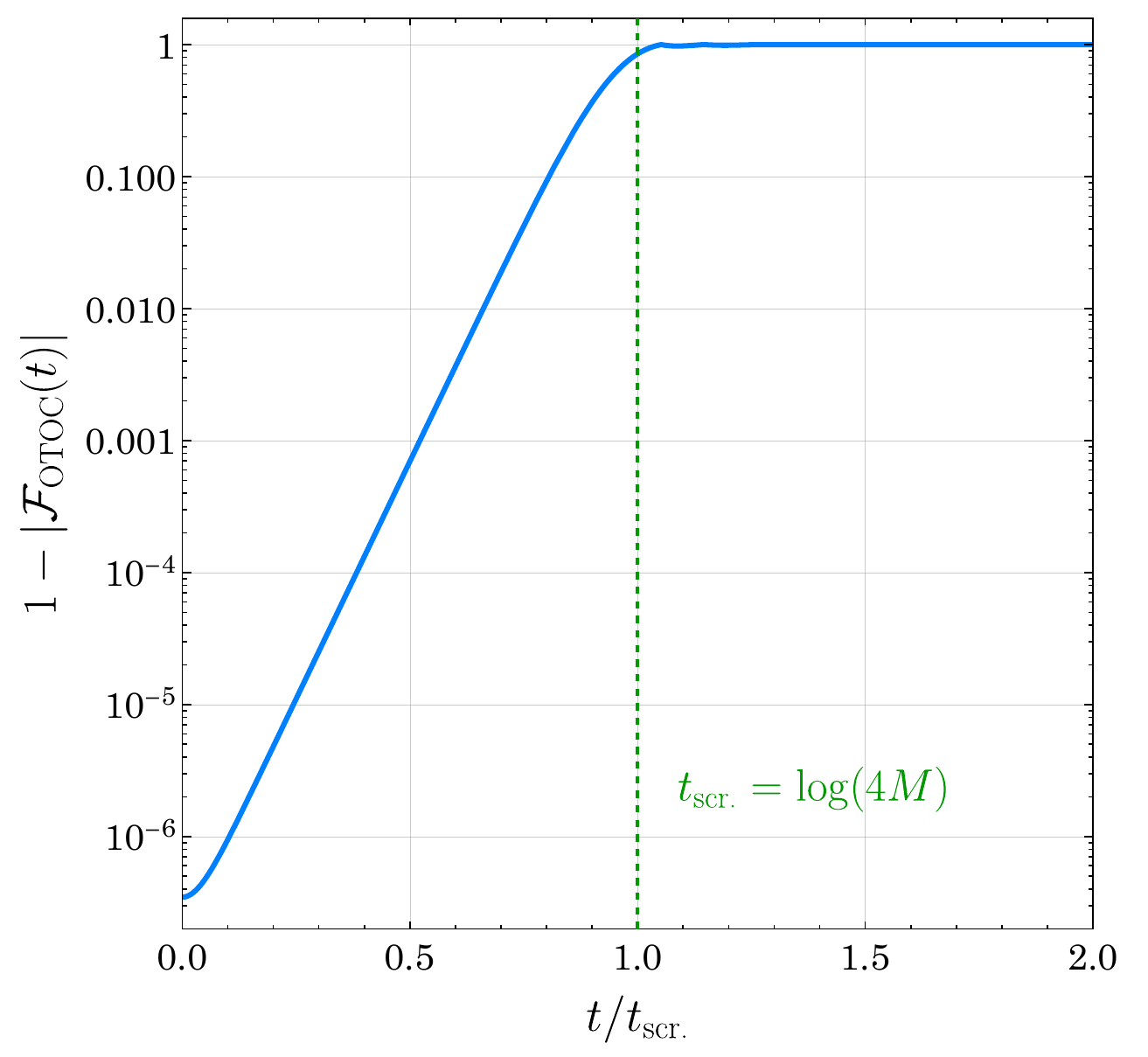}}
    \end{minipage}
    \end{center}
    \vspace{-5mm}
    \caption{The OTOC $\ca{F}_{\rm OTOC}(t)$ at $\beta =0 $, $M = 1000$, $s = s' = 1$, as a function of Lorentzian time $t$. The OTOC starts at $\ca{F}_{\rm OTOC}(0) = 1$ and then decreases exponentially in time up to $t \sim t_{\rm scr.} = \log(4M)$, before decaying to $0$. This scrambling behavior is compatible with the positivity bound $\abs{\ca{F}_{\rm OTOC}(t)} \le 1$.}
    \label{fig: beta=0 plot}
\end{figure}

 Let us start by studying the positivity of the trace at $\beta = 0$. Without loss of generality, let us rotate the thermal circle so that $t_1 = 0$ and rename $t_2 \to t$. The $\beta=0$ OTOC is given in \eqref{beta=0 OTOC}.
As the thermal circle has no size, the strip of analyticity of the OTOC is reduced to the line of Lorentzian time $t \in \mathbb{R}$. A plot of the $\beta=0$ OTOC as a function of Lorentzian time $t$ is shown in figure \ref{fig: beta=0 plot}. Note that initially, as the time increases up to around the order of the scrambling time, the OTOC decreases; we will refer to this behavior as ``scrambling''. 

\par The positivity bound is obtained by viewing the OTOC as an inner product between two two-particle states, obtained by slicing the thermal circle in half. Then, one can apply the Cauchy--Schwarz inequality to the resulting inner product, bounding the OTOC by the norm of the two individual states; such a norm precisely computes a four-point TOC. In principle there can be  infinitely many ways in which to slice the thermal circle, leading to families of bounds that must all be simultaneously satisfied. However, at $\beta = 0$ there is no thermal circle, and thus positivity leads only to a single bound.

\par To write the OTOC as a two-particle states overlap, it is convenient to employ the operator-state correspondence. Defining the operator
\begin{equation}
    A \equiv \tdb{V(t)} \tred{W(0)}\, ,
\end{equation}
we can rewrite the OTOC \eqref{beta=0 OTOC} as the inner product
\begin{equation} 
    {\mathcal F}_{\rm OTOC}(t) = {\rm Tr}\big[ A^2 \big] \, .
\end{equation}
The Cauchy--Schwarz inequality then implies the bound
\begin{equation}
    \big\vert {\mathcal F}_{\rm OTOC}(t) \big\vert \le \big\vert {\rm Tr}\big[A A^{\dag} \big] \big\vert\, .
\end{equation}
By traciality, the two-particle inner product ${\rm Tr}\big[ A A^{\dag} \big]$ is a (trivial) four-point TOC, which can be evaluated using \eqref{eq:TOC def}. Therefore, we land on the positivity bound
\begin{equation} \label{beta=0 positivity bound}
    \big\vert {\mathcal F}_{\rm OTOC}(t) \big\vert \le \big\vert G_s(0) G_{s'}(0) \big\vert = 1  \, .
\end{equation}

\par It is easy to prove that the above bound is always satisfied. As discussed below \eqref{eq:OTOC-result}, the shockwave interaction is encoded into the $J_{0}$ factor in \eqref{eq:B-integral}. For real time~$t$
\bea
    \LL\vert J_0\LL(\frac{e^{\pm t} p q}{4M}\RR) \RR\vert \le 1 \qquad \forall t \in \mathbb{R} \, ,
\eea
and thus we can bound the OTOC by replacing $J_0 \to 1$ in \eqref{eq:B-integral}, i.e. by turning off the interaction between the two shockwaves. As discussed below equation \eqref{eq:B-integral}, setting $J_0 =1$ turns the OTOC into the product of the two free particle propagators. Therefore, we land on the positivity bound 
\bea
    \big\vert \ca{F}_{\rm OTOC}(t) \big\vert \le \big\vert G_s(0) G_{s'}(0) \big\vert = 1  \, .
\eea
Note that the bound is saturated only at $t=0$ at leading order, when $J_0 = 1+ O(M^{-1})$. As we increase the time $t$, the OTOC starts decreasing exponentially up to the scrambling time $t \sim t_{\rm scr} = \log(4M)$. Finally, as $t \to \infty$, $J_0 \to 0$ and the OTOC plateaus to $0$. A plot of the $\beta=0$ OTOC as a function of Lorentzian time $t$ is shown in figure \ref{fig: beta=0 plot}, together with the corresponding positivity bound.

\medskip

\subsection{Positivity at $\beta = 2\pi$}



The previous discussion proves positivity for the infinite temperature OTOC, which we argued is a natural observable in a microscopic theory. This OTOC, however, exhibits regular scrambling and does not immediately reproduce the observable  on the worldline. In fact, as illustrated in figure \ref{fig:holoscreen}, a natural dictionary for the $\beta=0$ observables places the holographic screen on the halfway point on the thermal circle. In section \ref{sec:heavy observer} we showed that the holographic screen can be moved to the observer worldline by inserting a thermal factor $e^{-2\pi H}$ into the observer trace\footnote{A different but equivalent dictionary put forward in \cite{Narovlansky:2023lfz} shifts the argument of all operators by $t \to t \pm \frac{\i\pi}{2}$.}, in accordance with the expectation that a de Sitter observer feels an ambient physical temperature $\beta = 2\pi$. 

\par This motivates us to discuss the positivity of the OTOC at $\beta = 2\pi$. 
 We write the argument of the basic OTOC \eqref{beta=0 OTOC} as $t-\i\tau$, with $\tau=0$ at the center of the strip, where the four insertions are equally spaced on the thermal circle as in \eqref{eq:4 pt OTOC beta generic}. The observer ordering with each $\tdb{V}$ immediately to the left of a $\tred{W}$ corresponds to $\tau=-\pi/2$. Choosing $t_1=t_3=0$, we obtain 
\bea\label{beta=2pi OTOC}
 {\rm Tr}\Bigl( 
  \wick{ \y
    \c2{\tdb{V(t-\i\tau)}} \y 
    \c1{\tred{W(0)}}\y
    \c2{\tdb{V(t-\i\tau)}}\y
    \c1{\tred{W(0)}} } \Bigr) = {\mathcal F}_{\mathrm{OTOC}}(t-\i\tau),  \qquad \y = e^{-\frac\pi 2 H}.
\eea
At the edges of the strip $\tau=\pm\pi/2$, the shockwave kernel $J_0$ in \eqref{eq:B-integral} is enhanced,
\bea
    \Bigl\vert J_0\Bigl(\frac{ p q}{4M}\, e^{ t\pm \i \pi/2}\Bigr) \Bigr\vert \, \ge\, 1, \qquad \forall t \in \mathbb{R} \, ,
\eea
so that the OTOC can now grow bigger than $1$.

\begin{figure}[t]
    \begin{center}
    \hspace{-0.2 in}
    \begin{minipage}{0.45\textwidth}
        \centering\includegraphics[height=6cm]{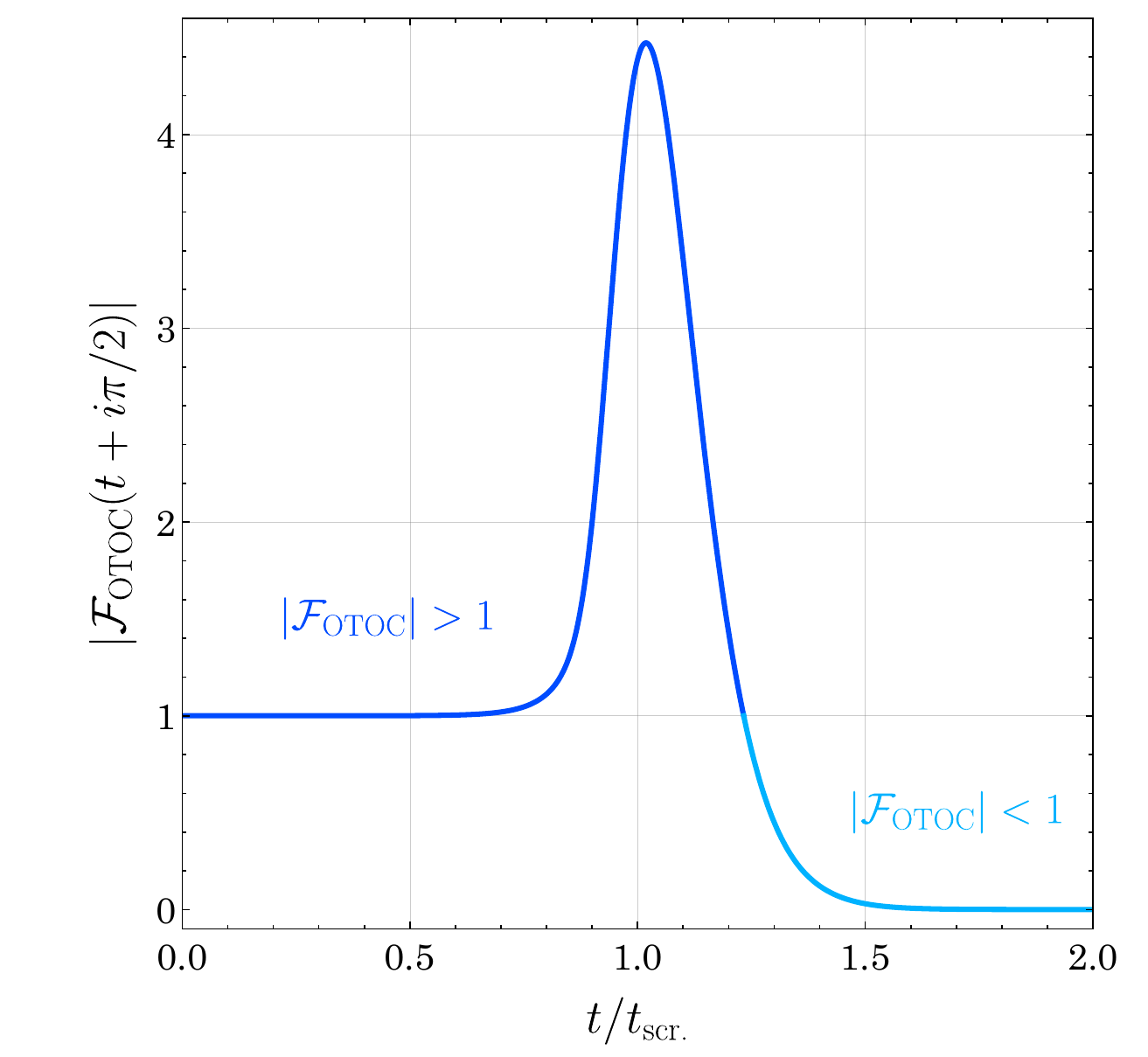}
    \end{minipage}
    \begin{minipage}{.04\textwidth}
        $\;$
    \end{minipage}
    \begin{minipage}{0.45\textwidth}
        \centering\includegraphics[height=6cm]{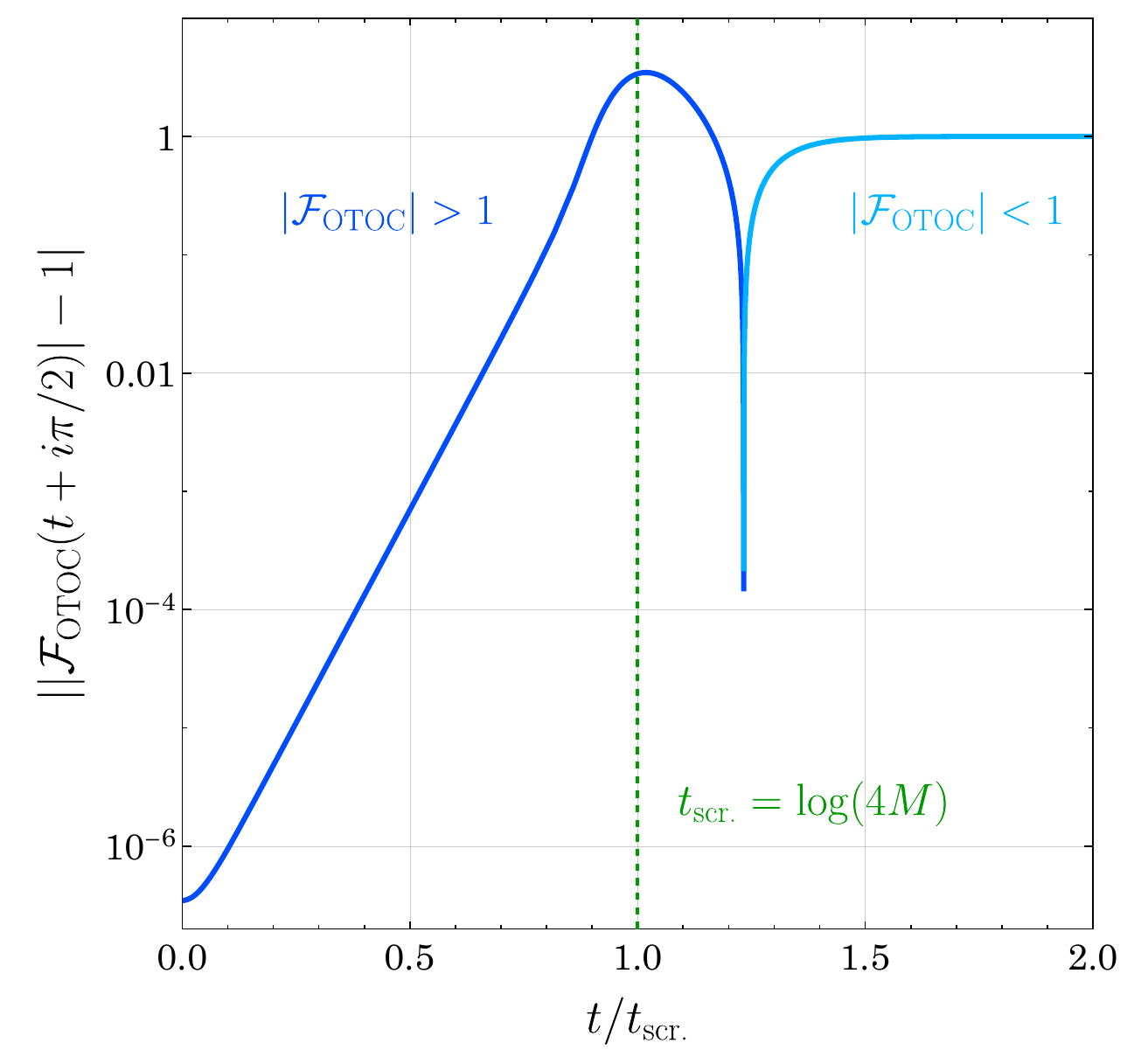}
    \end{minipage}
    \end{center}
    \vspace{-5mm}
    \caption{The OTOC $\ca{F}_{\rm OTOC}(t + \i \pi/2) = {\mathcal F}_{12}(t)$ at $\beta = 2\pi $, $M = 1000$, $s = s' = 1$, as a function of time. At this edge of the strip ($\tau=-\pi/2$), the observer OTOC initially grows exponentially in time above one, for a time $t \sim t_{\rm scr.}$, then decays. The thermal positivity bound at this Euclidean separation allows the initial growth, as shown in figure \ref{fig: strip-positivity}.}
    \label{fig: beta=2pi plot}
\end{figure}

More specifically, one finds that the OTOC in these cases enters an initial exponentially growing phase starting at $\ca{F}_{\rm OTOC}(\pm\i\pi/2)=1+O(M^{-2})$ for $t=0$ and continuing up to $t\sim t_{\rm scr.}=\log(4M)$. Then afterwards, like the $\beta = 0$ OTOC, it decays back to $0$. This is the expected anti-scrambling behavior of the scattering amplitude  of two time-advancing shockwaves~\cite{Hotta:1992qy,Aalsma:2020aib,Chen:2026boh}. A plot of $\ca{F}_{\rm OTOC} \left(t + \frac{\i \pi}{2} \right)$ for $t > 0$ is shown in figure \ref{fig: beta=2pi plot} (compare with figure \ref{fig: beta=0 plot}).

\begin{figure}[t]
    \begin{center}
\hspace{0.4 in}    \includegraphics[height=6.6cm]{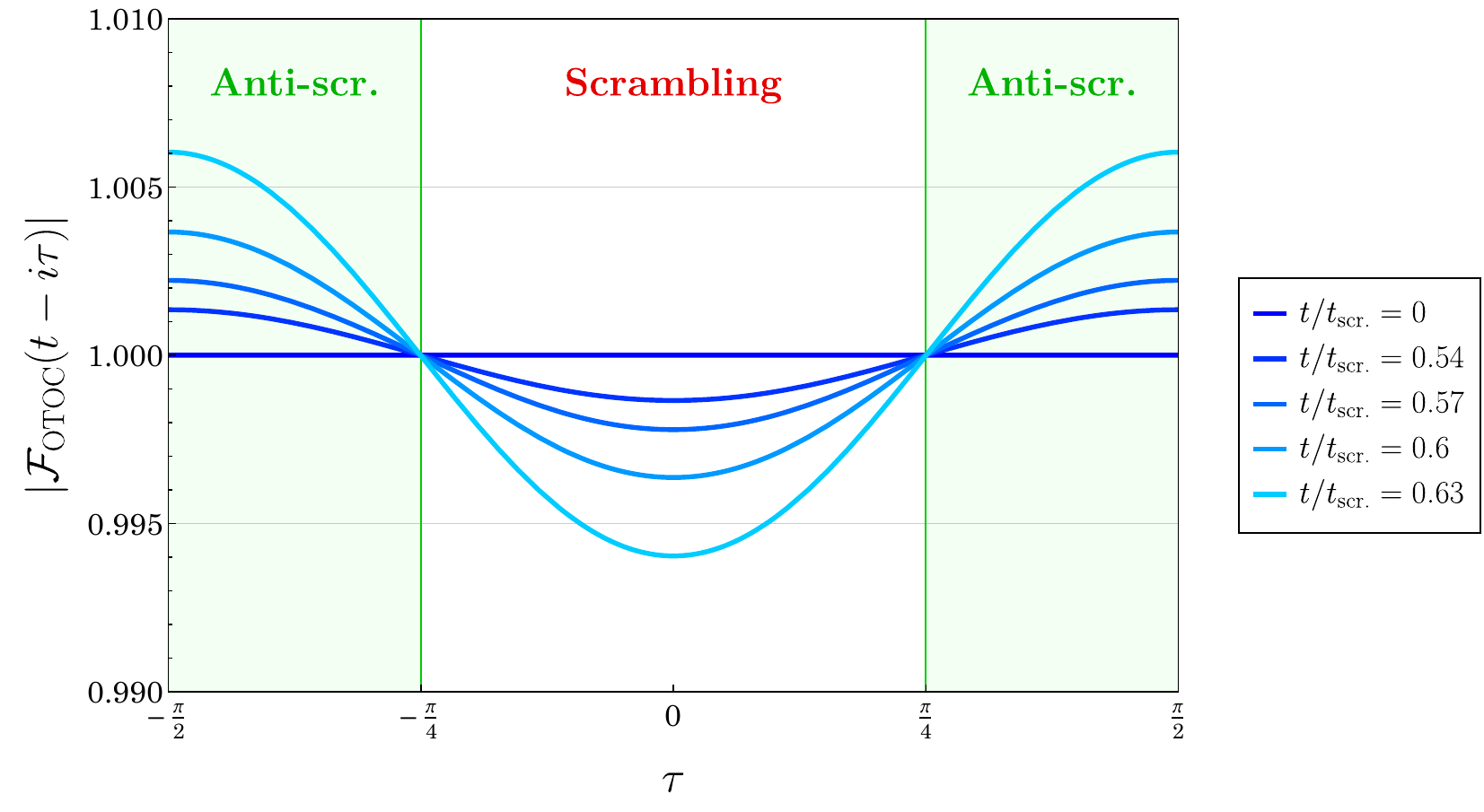}
    \end{center}
    \vspace{-4mm}
    \caption{The OTOC $\ca{F}_{\rm OTOC}(t-\i\tau)$ at $\beta=2\pi$, as a function of $\tau\in[-\pi/2,\pi/2]$ for different values of $t$. The OTOC initially scrambles in the central region $|\tau|<\pi/4$ and anti-scrambles near the two podes, $\pi/4<|\tau|\leq\pi/2$.}
    \label{fig: anti_scrambling}
\end{figure}

We can now study the whole strip $z=t-\i\tau$ with $t\in\mathbb{R}$ and $-\pi/2\leq\tau\leq\pi/2$. Writing $F(z)=\mathcal{F}_{\rm OTOC}(z)$, one finds that $F$ is even $F(z)=F(-z)$ and, at $t=0$, has the following large-$M$ expansion
\bea
F(-\ii\tau)=1-\frac{2a \cos(2\tau)}{(4M)^2}+O(M^{-4}),
\qquad
a=\mbox{\Large $\frac{(1+4s^2)(1+4{s'}^2)}{9}$}, \qquad |\tau|\leq\pi/2.
\eea
Figure \ref{fig: anti_scrambling} shows how the OTOC varies across the strip. The sign of the leading change in $|F(t-\i\tau)|$ with increasing $t$ is set by $-\cos(2\tau)$, giving the two regimes
\bea
|\tau| & < & \frac{\pi}{4} \qquad\qquad \mbox{(decreasing $\Leftrightarrow$ scrambling)},\\[3mm]
\frac{\pi}{4}<|\tau| & \leq & \frac{\pi}{2} \qquad\qquad \mbox{(increasing $\Leftrightarrow$ anti-scrambling)}.
\eea
At $\tau=\pm\pi/4$ the leading order vanishes. At the edges $\tau=-\pi/2$ and $\tau=+\pi/2$, the operators are inserted along the Lorentzian observer worldline. By \eqref{eq:otoc-time-shift} the two edge values are $\ca{F}_{12}(t)$ and $\ca{F}_{14}(t)$, respectively. The time dependence at the center and at the $\tau=-\pi/2$ edge is shown in figures \ref{fig: beta=0 plot} and \ref{fig: beta=2pi plot}, respectively.

\par As before, the positivity bound is obtained by slicing the OTOC and writing it as an inner product between two two-particle states, and applying the Cauchy--Schwarz inequality. For $\beta = 2\pi $ there are continuously many ways in which one can slice the thermal circle in half. All the bounds must then be simultaneously satisfied by the OTOC. In particular, we can organize the possible cuts into two qualitatively different families: we can either cut the thermal circle grouping together the matter operators $(12) - (34)$ or the matter operators $(14) - (23)$. The strictest positivity bound is then obtained by minimizing over all the possible angles of such cuts.

\par Once again, it is practical to use the operator-state correspondence to derive the positivity bound. The two-particle states obtained by grouping together the pairs of operators $(12)-(34)$ and $(14)-(23)$ are created respectively by the operators
\bea
\qquad \qquad    A_{\alpha}^{12} &  \equiv &  e^{\alpha H} \spc \y\spc 
    \tdb{V(t-\i \tau)}\spc y\spc 
    \tred{W(0)}\, e^{-\alpha H}  \,\notag \\[-2mm]
    & & \hspace{6cm}  \y = e^{-\frac \pi 2 H}\,.
    \\[-2mm]
\qquad \qquad    A_{\alpha'}^{14} &  \equiv  & 
e^{-\alpha' H} 
\tred{W(0)}\spc \y\spc
\tdb{V(t-\i \tau)}\spc
\y\spc 
e^{\alpha' H} \, \notag
\eea
Successive insertions divide the thermal circle into alternating arcs of length $\pi/2-\tau$ and $\pi/2+\tau$. The cut angles therefore range over $\alpha\in[0,\pi/2-\tau]$ and $\alpha'\in[0,\pi/2+\tau]$, respectively. The OTOC can be then cast as the ``inner products''
\begin{equation}  \label{eq:F-def inner prod}
    \ca{F}_{\rm OTOC} \bigl(t - \i \tau\bigr) = {\rm Tr}  \bigl[ \LL( A_{\alpha}^{12} \RR)^2 \bigr] = {\rm Tr}  \bigl[ \LL( A_{\alpha'}^{14} \RR)^2 \bigr]\, .
\end{equation}
The Cauchy--Schwarz inequality then implies the bounds
\begin{equation}
\begin{split}
    \big\vert \ca{F}_{\rm OTOC} \bigl(t - \i \tau\bigr) \big\vert &\; \le\;  \big\vert {\rm Tr}  \bigl[ \LL( A_{\alpha}^{12} \RR)^\dag A_{\alpha}^{12} \bigr] \big\vert \,, \\[3mm]
    \big\vert \ca{F}_{\rm OTOC} \bigl(t - \i \tau\bigr) \big\vert & \; \le\;  \big\vert {\rm Tr}  \bigl[ \LL( A_{\alpha'}^{14} \RR)^\dag A_{\alpha'}^{14} \bigr] \big\vert \, .
\end{split}
\end{equation}
The above traces compute four-point TOC (rather than OTOC) correlators. 

Pictorially, the requirement that OTOC $\le$ TOC can be drawn for the $(12) - (34)$ 
and  $(14) - (23)$ split as  (here $\theta = \tau+\pi/2$)
\bea
    \begin{tikzpicture}[
    scale=1.05, line width=0.9pt,
    every node/.style={font=\footnotesize, inner sep=1pt}
]
    \def\circleSep{6} 

    \newcommand{\drawchords}[2]{%
        \draw (0,0) circle[radius=1.4cm];
        \draw[blue] (90:1.4) -- (#1:1.4);
        \draw[red]   (0:1.4) -- (#2:1.4);
        \draw[green!50!black,dashed] (-40:2) -- (140:2);
        \foreach \a in {0,90,#1,#2}
            \fill (\a:1.4) circle[radius=1.6pt];
    }

    \drawchords{270}{180}
    \node[right=4pt] at (6:1.33)   {$0$};
    \node[above=5pt]       at (90:1.33)  {$\theta$};
    \node[left=3pt]        at (180:1.33) {$\pi$};
    \node[below=4pt]       at (270:1.3) {$\pi+\theta$};

    \draw[->,green!50!black] (-40:1.7)
        arc[start angle=-40,end angle=0,radius=1.7cm];
    \node[green!50!black,anchor=west] at (-20:1.95) {$\alpha$};

    \node[font=\normalsize] at ({\circleSep/2},0) {\ \ \large $ \le $\ \ } ;

    \begin{scope}[shift={(\circleSep+1.4,0)}]
        \drawchords{-170}{-80}
        \node[right=4pt] at (6:1.33)    {$0$};
        \node[above=5pt]       at (90:1.33)   {$\theta$};
        \node[below=3pt] at (-80:1.37)  {$2\pi-2\alpha$};
        \node[below=5pt]       at (-176:2.4) {$2\pi - \theta - 2\alpha$};
    \end{scope}
\end{tikzpicture}\ \,  \\[5mm]
   \begin{tikzpicture}[
    scale=1.05, line width=0.9pt,
    every node/.style={font=\footnotesize, inner sep=1pt}
]
    \def\circleSep{7.4} 

    \newcommand{\drawchords}[3]{%
        \draw (0,0) circle[radius=1.4cm];
        \draw[blue] (#1:1.4) -- (#2:1.4);
        \draw[red]   (0:1.4) -- (#3:1.4);
        \draw[green!50!black,dashed] (220:2) -- (40:2);
        \foreach \a in {0,#1,#2,#3}
            \fill (\a:1.4) circle[radius=1.6pt];
    }
    \drawchords{90}{270}{180}
    \node[right=4pt] (leftZero) at (0:1.33) {$0$};
    \node[above=5pt]      at (90:1.33)  {$\theta$};
    \node[above left=2pt] at (180:1.33) {$\pi$};
    \node[below=6pt]      at (270:1.3) {$\pi+\theta$};
    \draw[->,green!50!black] (180:1.7)
        arc[start angle=180,end angle=220,radius=1.7cm];
    \node[green!50!black,anchor=east] at (200:1.88) {$\alpha'$};
    \begin{scope}[shift={(\circleSep,0)}]
        \drawchords{270}{170}{80}
        \node[right=3pt] at (0:1.4)   {$0$};
        \node[above=3pt] at (80:1.4)  {$2\alpha'$};
        \node[left=3pt] (longLabel) at (150:1.33) {$\pi-\theta+2\alpha'$};
        \node[below=4pt] at (270:1.3) {$\pi+\theta$};
    \end{scope}
    \path (leftZero.east) -- (longLabel.west) coordinate[midway] (gap);
    \node[font=\normalsize] at (gap |- 0,0) {\ \large $ \le$};
\end{tikzpicture}\ \notag
\eea
The TOC can be evaluated with the help of \eqref{eq:factorization TOC}. The two CS inequalities yield the respective positivity bounds
\begin{equation}
\begin{split}
    \big\vert \ca{F}_{\rm OTOC} \big(t - \i \tau\big) \big\vert & \le \Big\vert G_{s'}\Big(2 \i \tau + 2 \i \alpha - \frac{\ii\pi}{2} \Big) G_{s}\Big(-2 \i \alpha + \frac{\i  \pi}{2}\Big) \Big\vert \, ,  \\[3mm]
    \big\vert \ca{F}_{\rm OTOC} \big(t - \i \tau\big) \big\vert & \le \Big\vert G_{s'}\Big(-2 \i \tau + 2 \i \alpha' - \frac{\i\pi}{2} \Big) G_{s}\Big(-2 \i \alpha' + \frac{\i \pi}{2}\Big) \Big\vert  \, ,
\end{split}
\end{equation}
which must be satisfied for all $\alpha\in[0,\pi/2-\tau]$ and $\alpha'\in[0,\pi/2+\tau]$.

\par Setting $\alpha'=\pi/2-\alpha$ reverses the signs of both propagators' arguments. Since the antipodal propagators are even, the two cuts give the same bound on the respective intervals $[0,\pi/2-\tau]$ and $[-\tau,\pi/2]$ in $\alpha$. Minimizing over their union, $\ca{A}=[\min(0,-\tau),\max(\pi/2-\tau,\pi/2)]$, gives
\bea \label{chaos bound}
    \Big\vert \ca{F}_{\rm OTOC} \big(t - \i \tau\big) \Big\vert  \,  \le \,\inf_{\alpha \in \ca{A}} \, \Big\vert G_{s'}\Big(2 \i \tau + 2 \i \alpha - \frac{\ii\pi}{2} \Big) G_{s}\Big(-2 \i \alpha + \frac{\i  \pi}{2}\Big) \Big\vert\, .
\eea
Crucially, the positivity bound is the strictest ($\abs{\ca{F}_{\rm OTOC}} \le 1)$ in the middle of the strip $\tau = 0$, while its maximum sits at the edges $\tau=\pm\pi/2$. Therefore, analyticity cannot be used to obtain a stronger bound on the OTOC than what positivity alone requires.

\begin{figure}[t]
    \begin{center}
    \hspace{0.5 in}\includegraphics[height=6.7cm]{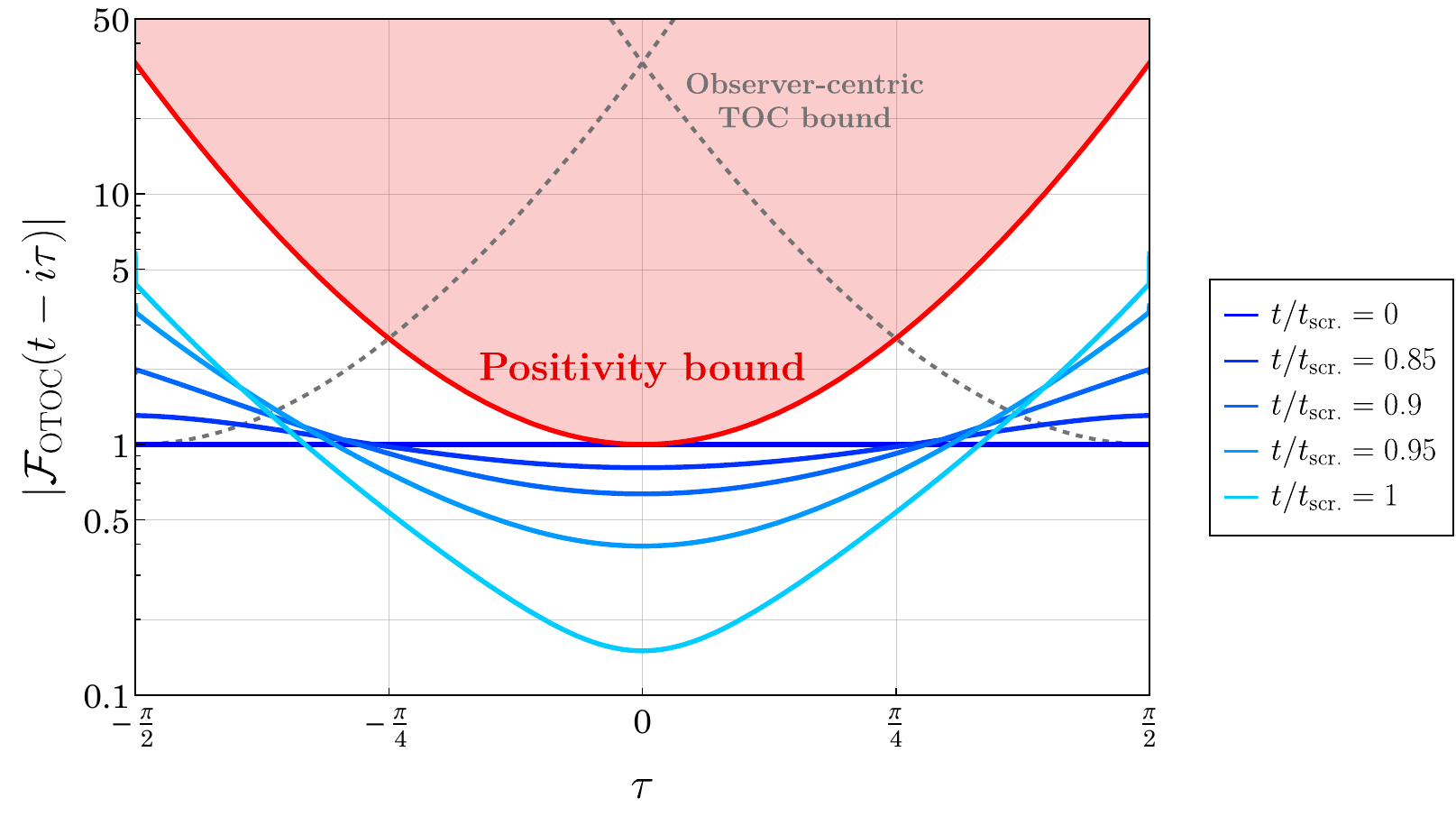}
    \end{center}
    \vspace{-5mm}
    \caption{Logarithmic plot of $\ca{F}_{\rm OTOC}(t-\i\tau)$ at $\beta=2\pi$, $M=1000$, $s=s'=1$, as a function of $\tau\in[-\pi/2,\pi/2]$ for fixed $t$. The OTOC always satisfies the positivity bound \eqref{chaos bound} in the whole analyticity strip. At the center of the strip, the bound is strictest $\abs{\ca{F}_{\rm OTOC}} \le 1$: this is where the OTOC scrambles and decays in time. At the edges of the strip, the OTOC exhibits anti-scrambling behavior and grows bigger than one. However, the positivity bound is at its weakest in this regime, and positivity is still preserved. The dashed gray lines show the bounds one would obtain by assuming that the TOC factorizes by thermalization into the product of observer centric $\beta=2\pi$ two-point functions. Either bound would be violated by the OTOC in the anti-scrambling regime \cite{Chen:2026boh}.}
    \label{fig: strip-positivity}
\end{figure}

\par It can be proven that the positivity bound \eqref{chaos bound} is always satisfied by the OTOC throughout the entire analyticity strip for fixed $s,s^\prime$ and sufficiently large $M$. Similarly to the $\beta=0$ positivity discussion, the main idea behind the proof is to find an upper bound on the shockwave interaction term $J_0$ in \eqref{eq:B-integral}. However, some additional care is needed due to the fact that one of the $B$ functions in \eqref{eq:OTOC-result} is growing and the other decaying. The complete proof is straightforward but rather lengthy, so we relegate it to appendix \ref{app:analysis-of-F}.  We provide a numerical plot of the $\beta=2\pi$ OTOC in figure \ref{fig: strip-positivity}, showing that it indeed satisfies the positivity bound. 
For the limiting special case $\beta = 2\pi$ and  $s = s'$, the TOC bound reads
\begin{equation}
    \LL\vert \ca{F}_{\rm OTOC}\bigl(t - \i \tau\bigr) \RR\vert  \, \le\, \LL(\frac{\sinh(2s\tau)}{2s\sin\tau}\RR)^2 \, .
\end{equation}
The right-hand side tends to $1$ at $\tau=0$ and reaches $[\sinh(\pi s)/(2s)]^2$ at $\tau=\pm\pi/2$. Near these edges the OTOC starts at $1+O(M^{-2})$ and initially grows with $t$, as allowed by the larger bound.

\section{Concluding remarks}
\label{sec:holoscreen}
\vspace{-1mm}

In this work, we have developed general rules to compute amplitudes in which a 3D de Sitter observer emits and absorbs particles at specified times on their clock. We worked in the probe limit $G_N\to 0$, where the effect of emitting/absorbing a particle is captured by the recoil of the observer trajectory. In energy space, such amplitudes are given by trivalent ``webs'' of propagators. The trivalent vertices describe the process of emission/absorption of a matter particle by an observer, changing its energy in the process; the locations of the vertices are then integrated over the whole Hartle--Hawking geometry $\ca{C}^+ = \TT{B}^3 \cup \TT{dS}_3$ to produce an invariant amplitude.

The building block of the observer amplitudes is the antipodal propagator. Using the split representation, which can be interpreted as a completeness relation for the observer, we defined the Hartle--Hawking vertex for the emission/absorption of a particle. The choice of antipodal propagator has two immediate consequences. First, we avoid UV divergences, as the antipodal propagator does not have any singularity when both endpoints are in the Hartle--Hawking contour $\mathcal{C}^+$; second, the vertex can be computed by deforming the contour $\mathcal{C}^+$ to $H^3$, thus reducing the vertex to a conformal three point function, i.e. an \slt{} $3j$-symbol. 
This reduces the problem of computing the observer correlator to \slt{} representation theory.
Orthogonality of the $3j$-symbols gives all time-ordered correlators, which display a fusion algebra structure. Out of time order correlators are uncrossed using the \slt{} $6j$-symbol.

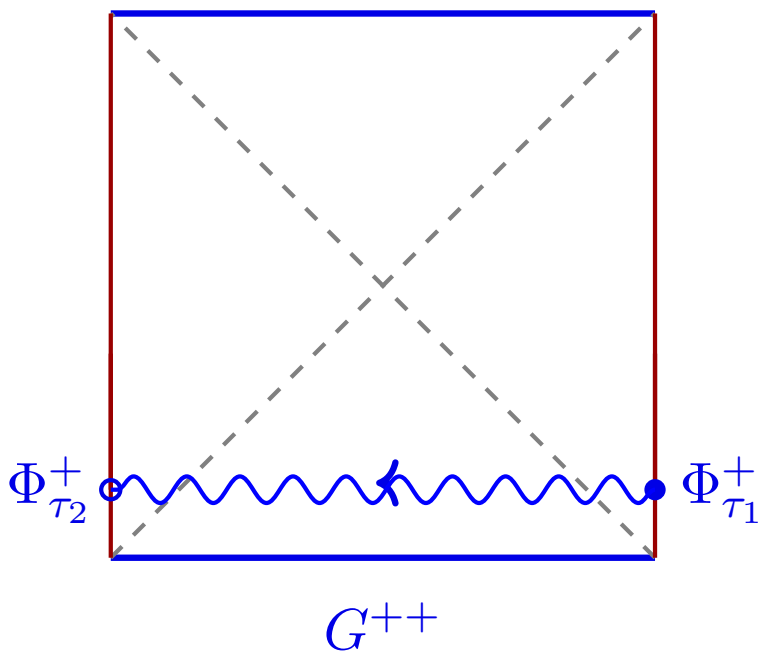
\begin{figure}[t]
 \begin{center}
 \medskip
${}$~~~~~\begin{tikzpicture}[scale=.9]
\path[draw=blue,thick, snake it] (6,1.5) arc (138:222:2.25cm);
\path[draw=blue,very thick,<-] (5.32,.06) arc (179:181:1cm);
\draw[very thick,\darkblue] (2,-2) -- (6,-2);
\draw[very thick,\darkblue] (2,2) -- (6,2);
\draw[thick,dashed,gray] (2,-2) -- (6,2);
\draw[thick,dashed,gray] (6,-2) -- (2,2);
\draw[thick,\darkred] (6,-2) -- (6,2);
\draw[thick,\darkred] (2,-2) -- (2,2);
\draw[thick,\darkred] (6,-1.5) -- (6,1.-1.5);
\draw[thick,\darkred] (2,-1.5) -- (2,1.-1.5);
\filldraw[\darkblue] (6,-1.55) circle (2pt);
\draw[thick, \darkblue] (6,1.5) circle (2pt);
\draw (6.5,-1.5) node {\rotatebox{0}{\textcolor{\darkblue}{ 
${\Phi}^+_{\tau_1}$}}};
\draw (6.5,1.5) node {\rotatebox{0}{\textcolor{\darkblue}{
${\Phi}^-_{\tau_2}$}}};
\draw (4,-2.5) node {\rotatebox{0}{\textcolor{\darkblue}{
$G^{-+}$}}};
\end{tikzpicture}~~~~~~~~~~~\begin{tikzpicture}[scale=.9]
\draw[very thick,\darkblue] (2,-2) -- (6,-2);
\draw[very thick,\darkblue] (2,2) -- (6,2);
\draw[ thick,dashed,gray] (2,-2) -- (6,2);
\draw[ thick,dashed,gray] (6,-2) -- (2,2);
\draw[thick,\darkred] (6,-2) -- (6,2);
\draw[thick,\darkred] (2,-2) -- (2,2);
\draw[thick,\darkred] (6,-1.5) -- (6,1.-1.5);
\draw[thick,\darkred] (2,-1.5) -- (2,1.-1.5);
\draw[very thick,<-,\darkblue] (3.95,-1.45)--(4.05,-1.45);
\filldraw[\darkblue] (6,-1.5) circle (2pt);
\draw[thick, \darkblue] (2,-1.5) circle (2pt);
 \path[draw=blue,thick, snake it] (6,-1.5) -- (2,-1.5);
\draw (6.5,-1.5) node {\rotatebox{0}{\textcolor{\darkblue}{ 
${\Phi}^+_{\tau_1}$}}};
\draw (1.55,-1.5) node {\rotatebox{0}{\textcolor{\darkblue}{ 
${\Phi}^+_{\tau_2}$}}};
\draw (4,-2.5) node {\rotatebox{0}{\textcolor{\darkblue}{
$G^{++}$}}};
\end{tikzpicture}
\end{center}
\vspace{-4mm}
\caption{The two types of de Sitter Green's functions. We interpret ${\Phi}^+$ as the operator that emits particles from the north pole and absorbs particles from the south pole and vice versa for ${\Phi}^-$ \cite{Narovlansky:2023lfz}. }
\label{fig:shifted}
\end{figure}

The antipodal prescription also suggests where to place the holographic screen. At $\beta=0$ in the heavy-observer limit, the two-point function reduces to the antipodal Green function. This places the screen halfway along the Euclidean half-circle that prepares the de Sitter vacuum, at Euclidean time $\pi/2$ from either pole, as shown in figure \ref{fig:holoscreen}.
In section \ref{sec:heavy observer} we showed that turning on a temperature $\beta=2\pi$ is sufficient to reproduce worldline observables in the heavy observer limit. Here, following \cite{Narovlansky:2023lfz}, we take a slightly different approach to clarify the meaning of our operators and their relation to a putative holographic screen. To reconstruct the observations of the observer at one of the poles from this prescription, we introduce two Euclidean time-shifted operators
\bea
{\Phi}_s^{+}(t)
 & \equiv & 
{\Phi}_{s}\Bigl(t- \frac{\ii\pi} 2\Bigr) 
, \qquad\ \ \ 
{\Phi}^{-}_{s}(t)  
\equiv {\Phi}_{s}\Bigl(t + \frac {\ii\pi}2\Bigr) , \qquad 
{\Phi}^-_s(t) =
{\Phi}^+_s(t+ \ii \pi \spc).
\eea
Geometrically, $\Phi^+_{s}$ and ${\Phi}^-_{s}$  sit on opposite sides of the thermal half circle. The two-point functions of the reconstructed observer operators ${\Phi}^\pm_s(t)$ can be assembled into a $2\times 2$ matrix 
\bea
\label{gabtwo}
\ G^{\smpc ab}_{s}(t) \is {\rm Tr}\bigl( \spc {\Phi}^{\smpc a}_s (t) \spc {\Phi}^{\smpc b}_s (0)\spc \bigr), \qquad a,b = \pm\, .
\eea
A possible bulk interpretation of the matrix of two-point functions is as follows \cite{Narovlansky:2023lfz}. Consider a free complex scalar field $\varphi_s^+(X) = \varphi_s^-(X)^*$ in de Sitter and   impose the antipodal $\mathbb{Z}_2$ identification  $\varphi_s^-(X) \equiv    \varphi_s^+(X_A)\,$. The 2$\times$2 matrix of microscopic two-point functions \eqref{gabtwo} then reproduces the  matrix of Bunch-Davies
propagators of the complex scalar field if we identify ${\Phi}_s^{\spc a}$ with the corresponding charged field operator $\varphi_s^a$ acting along the worldline at the north pole of the static patch, see figure \ref{fig:shifted}. 

 The antipodal prescription has important consequences for the positivity of the OTOC. The two natural OTOC amplitudes on the observer worldline --- corresponding to different orderings of the matter insertions --- are related to the ``fundamental'' OTOC coming from \slt{} representation theory by an imaginary time shift
\bea
 {\mathcal F}_{12}(t)={\mathcal F}_{\mathrm{OTOC}}(t+\i\pi/2),
 \qquad
 {\mathcal F}_{14}(t)={\mathcal F}_{\mathrm{OTOC}}(t-\i\pi/2).
\eea
These shifts place the worldline observables at the boundary of the analyticity strip of $\mathcal{F}_{\rm{OTOC}}$.
In the middle of the strip $\mathcal{F}_{\rm{OTOC}}$ exhibits scrambling, with an initial decrease consistent with the positivity bound which is strongest there. At the edge of the strip, $\mathcal{F}_{\rm{OTOC}}$ exhibits an anti-scrambling behavior with an initial increase; positivity is still preserved as the corresponding TOC bound is at its weakest on the boundary, see figure \ref{fig: strip-positivity}.

The real-time positivity bound has a particularly clear physical origin in the energy basis. The TOC and the OTOC are mapped to each other via the crossing kernel ${\mathcal S}$ that implements an exchange relation. In energy space, we can write, schematically \cite{Jackson:2014nla,Kitaev_2018} 
\begin{equation}
|\tred{W}\tdb{V}\rangle={\mathcal S} |\tdb{V}\tred{W}\rangle\, ,
\end{equation}
where the states on each side have matched external energy sectors. The energy space crossing kernel ${\mathcal S}$ is the symmetric $\mathrm{SL}(2,\mathbb C)$ $6j$ kernel. As summarized in Appendix \ref{app:sl2c identities}, the $6j$-symbol and therefore the ${\mathcal S}$-matrix act unitarily on the representation space, including the sum over intermediate spins. With $|\psi\rangle=|\tdb{V}\tred{W}\rangle$ and the trace inner product, we have \cite{Kitaev_2018}
\bea
\operatorname{Tr}\!\left([\tred{W},\tdb{V}]^\dagger[\tred{W},\tdb{V}]\right)
 =\|(1-{\mathcal S})\psi\|^2
 =\langle\psi|(2-{\mathcal S}-{\mathcal S}^\dagger)|\psi\rangle \geq 0 .
\eea
For the normalized correlator the left-hand side is $2[1-\operatorname{Re}{\mathcal F}_{\mathrm{OTOC}}(t)]$, and the 
above inequality is equivalent to the Cauchy--Schwarz bound $|{\mathcal F}_{\mathrm{OTOC}}(t)|\leq1$.

The analysis and diagrammatic rules in this paper assumed that gravity is turned off. However, the combinatorial formalism gives us a direct window into how to turn on gravity. In 3D de Sitter, gravitational backreaction takes the form of non-trivial SL(2,$\mathbb{C}$) holonomies that encode the defect angles created by massive worldlines~\cite{Verlinde:2024chords}.
Experience with other systems with topological braid interactions suggests that all we need to do is replace the SL(2,$\mathbb{C}$) Plancherel measure, $3j$ and $6j$-symbols by their $\sfq$-deformed analogues \cite{Teschner:2012em}.
Indeed, part of the raison d'$\hat{\rm e}$tre of quantum 
groups is to preserve the unitarity of the crossing kernel in 3D systems of worldlines with non-trivial braiding properties.  De Sitter gravity has the special property that the effect of this holonomy remains nontrivial even when the particle-induced deficit angles vanish: the observer can still recoil. The de Sitter expansion amplifies the resulting coordinate shift by \(e^t\), so holding \(e^t/M\) fixed retains non trivial physics. Hence the probe limit retains an imprint of gravitational scattering.  In an upcoming paper we extend this reasoning to the regime $G_N>0$ by constructing a $\sfq$-deformed crossing kernel that implements this braid action and is unitary, so that we can carry the above squared-commutator argument over directly~\cite{Verlinde:2026upcoming}.

The positivity analysis shows how a unitary theory on the displaced holographic screen can accommodate the time advance seen by a de Sitter observer. It remains an outstanding challenge to identify a quantum system that reproduces all time-ordered de Sitter amplitudes  and the required de Sitter OTOC. In forthcoming work~\cite{Verlinde:2026SYK} we will show that the coupled  DSSYK construction of \cite{Narovlansky:2023lfz} provides a natural starting point. The physical operators defined in \cite{Narovlansky:2023lfz} are shown to reproduce the antipodal two-point function, and it is straightforward to generalize this result to generic TOCs. It remains to verify whether the physical operators' OTOC gives the crossing kernel found here. Some early progress in the probe limit was reported in \cite{Narovlansky:2025dynamics}.

\section*{Acknowledgements}
We thank Andreas Blommaert, Jeevan Chandra, Yiming Chen, Wentao Cui,   Xi Dong, Daniel Harlow, David Kolchmeyer, Hong Liu, Don Marolf,  Vladimir Narovlansky, Pietro Pelliconi, Douglas Stanford, Joerg Teschner, Zhenbin Yang, and Ying Zhao for helpful discussions and comments.
This research is supported by NSF grant 2609862. J.X. is  supported by the U.S. Department of Energy, Office of Science, Office of High Energy Physics, under Award Number DE-SC0011702 and by the John Templeton Foundation under Grant Number 63670.
\def\sone{1}
\def\tstwo{\tilde{2}}

\bigskip

\appendix

\section{An observer carrying a clock}\label{app:observer-with-clock}

\vspace{-1.5mm}

In this appendix, we study in more detail the quantum mechanical model for an observer carrying a clock. We will derive the invariant correlators of section~\ref{sec:probe:two-point-function} following the operator rules, which agrees with the one derived with the diagrammatic rules. In this model, the observer carries a dynamical clock with energy $\mathcal E$ and time $\mathcal T$~\cite{Chandrasekaran:2022cip,Witten:2023xze,Maldacena:2024spf}. Its Euclidean action is
\begin{equation}
    I_{\rm obs}=\frac12\int_0^1\!\dd u\,
    \left(e^{-1}g_{\mu\nu}\dot X^\mu\dot X^\nu+e\,m^2(\mathcal E)
    +\i\mathcal T\dot{\mathcal E}\right).
\end{equation}
As in \eqref{eq:worldline-action}, we choose $m(\mathcal E)=\mathcal E$. An observer segment in the principal series sector $s$ therefore has clock energy $\mathcal E_s=m_s=\sqrt{1+4s^2}$. Fixing the einbein to $e=2T$ leaves an integral over the modulus $T$ of the open worldline. For endpoints $(X_i,\mathcal E_i)$, with $\mathcal E_i=\mathcal E_{s_i}$, the transition amplitude is
\begin{equation}
    \mathcal M_{1\to2}=\int_0^\infty\!\dd T
    \int_{(X_1,\mathcal E_1)}^{(X_2,\mathcal E_2)}
    \mathcal D X\,\mathcal D\mathcal E\,\mathcal D\mathcal T\;e^{-I_{\rm obs}} .
\end{equation}
Integrating over $\mathcal T$ enforces $\dot{\mathcal E}=0$. In a basis normalized with respect to $\dd\mathcal E$, the remaining path integral gives
\begin{equation}
    \mathcal M_{1\to2}=\delta(\mathcal E_1-\mathcal E_2)\,
        G^{\rm E}_{s_1}(X_1,X_2).
\end{equation}
Here $G^{\rm E}_s$ is the ordinary Euclidean Green function with both endpoints on the sphere. To relate it to the antipodal propagator $G_s$ used in the diagrammatic rules, let $Z=X\cdot Y$ and use the function $F_s$ defined in \eqref{eq:probe:BD}. Then
\begin{equation}
  \begin{aligned}
    G^{\rm E}_s(X,Y)&=\frac{s}{2\pi\sinh(2\pi s)}F_s\!\left(\frac{1+Z}{2}\right),\\[1.5mm]
    G_s(X,Y)&=\frac{2\pi\sinh(2\pi s)}{s}\,G^{\rm E}_s(X,-Y)
            =F_s\!\left(\frac{1-Z}{2}\right).
  \end{aligned}
\end{equation}
The factor multiplying $G^{\rm E}_s(X,-Y)$ fixes $G_s(X,X)=1$, as in \eqref{eq:probe:harmonic}.

To mark a point on the worldline, couple a source $J(X)$ to a function $f(\mathcal T)$ of the clock time. The source multiplies the path-integral weight by
\begin{equation}
    \exp\!\left[-T\int_0^1\!\dd u\,J(X(u))f(\mathcal T(u))\right].
\end{equation}
Differentiating the resulting amplitude $\mathcal M^f_{1\to2}[J]$ cuts the worldline at $X$:
\begin{equation}
    -\left.\frac{\delta\mathcal M^f_{1\to2}[J]}{\delta J(X)}\right|_{J=0}
    =\widetilde f\!\left(\tfrac12(\mathcal E_1-\mathcal E_2)\right)
       G^{\rm E}_{s_1}(X_1,X)\,G^{\rm E}_{s_2}(X,X_2)\,.
\end{equation}
Here $\widetilde f(\omega)=\int\!\dd\mathcal T\,e^{\i\omega\mathcal T}f(\mathcal T)/(2\pi)$, with the factor of $1/2$ in its argument following from the clock term in $I_{\rm obs}$. Energy is conserved separately on each segment and can change at the insertion. For an event at clock time zero we take $f(\mathcal T)=2\pi\delta(\mathcal T)$, so that $\widetilde f=1$.

We now prepare the Hartle--Hawking cap and take the two endpoints to $z_1,z_2\in\mathscr I^+$. Let $q_i$ extract the $\Delta_{s_i}=1+2\i s_i$ boundary component of segment $i$, with its normalization fixed by \eqref{eq:dS3-b-t0-b-kernel}. At clock time zero the marked amplitude with two outgoing legs is
\begin{equation}
    -\lim_{X_i\to z_i}q_1q_2
    \left.\frac{\delta\mathcal M^f_{1\to2}[J]}{\delta J(X)}\right|_{J=0}
      =\Psi^+_{s_1}(X;z_1)\Psi^+_{s_2}(X;z_2)\,.
\end{equation}
To read this amplitude as an operator matrix element, we turn one leg into an incoming leg by the shadow pairing $\Delta_s\leftrightarrow 2-\Delta_s$.\footnote{On a boundary wavefunction $h$ of dimension $\Delta$, the normalized scalar shadow transform is
\begin{equation}\label{eq:app-scalar-shadow}
    (\mathsf S_\Delta h)(z)=\frac{\Delta-1}{\pi}\int_{\mathbb C} \dd^2w\, |z-w|^{-2(2-\Delta)}h(w).
\end{equation}
For $\Delta=\Delta_s=1+2\i s$ it maps to weight $\widetilde\Delta_s=2-\Delta_s$ and is unitary on $L^2(\mathbb C,\dd^2z)$.}

For an incoming state $|a,z_a\rangle$ and an outgoing state $|b,z_b\rangle$ in the observer Hilbert space $\mathcal H_f$, this gives
\begin{equation}\label{eq:observer-insertion-kernel}
    \langle b,z_b|\mathcal{V}(X)|a,z_a\rangle
      =\langle b,z_b|X\rangle\langle X|a,z_a\rangle .
\end{equation}
The two observer legs meet at $X$, with fixed clock energy along each segment.

For the real scalar in \eqref{eq:dS3-Phi-position}, write $\varphi_s=\varphi_s^++\varphi_s^-$ on real spacetime. Here $+$ denotes creation and $-$ annihilation with respect to the Bunch--Davies vacuum $|0\rangle_m$. At fixed $s$ there is one family of oscillators on $\mathcal H_m$, with
\[
    a_{s,z}|0\rangle_m=0,\qquad
    [a_{s,z},a^\dagger_{s,w}]=\delta^{(2)}(z-w).
\]
We expand the creation part in the outgoing wavefunctions of \eqref{eq:HHvertex}. For $X\in\mathcal C_+$ and its complex conjugate $\bar X\in\mathcal C_-$,
\[
    \varphi_s^+(X)=\int_{\mathbb C}\!\dd^2z\,
       a^\dagger_{s,z}\,\Psi_s^+(X;z),\qquad
    \varphi_s^-(\bar X)=\varphi_s^+(X)^\dagger .
\]
With the normalization of \eqref{eq:Phi-sewing}, the creation part couples to the observer through the emission vertex
\begin{equation}\label{eq:V-def}
    \mathcal V_{s,z}=\int_{\mathcal C_+}\!\dd^3X\,
       \Psi_s^+(X;z)\,\mathcal V(X)\,.
\end{equation}
Equation \eqref{eq:observer-insertion-kernel} gives its matrix element as the Hartle--Hawking vertex \eqref{eq:HHvertex} with the incoming observer leg shadowed,
\begin{equation}
    \langle j,z_j|\mathcal V_{s,z}|i,z_i\rangle
       =\int_{\mathcal C_+}\!\dd^3X\,\Psi_s^+(X;z)\,
         \langle j,z_j|X\rangle\langle X|i,z_i\rangle \,.
\end{equation}

In the common contour notation of \eqref{eq:dS3-Phi-position}, the same parameter labels $X$ on the creation contour and $\bar X$ on the reflected annihilation contour. The adjoint conjugates all three legs and the volume element $\dd^3X$, giving the absorption vertex $\mathcal V_{s,z}^\dagger$. The invariant insertion is therefore
\begin{equation}\label{eq:Phis}
    \Phi_s=\int_{\mathbb C}\!\dd^2z\,
       \bigl(a^\dagger_{s,z}\otimes\mathcal V_{s,z}
             +a_{s,z}\otimes\mathcal V_{s,z}^\dagger\bigr)\,.
\end{equation}

\subsection*{Hartle--Hawking state}

\vspace{-1mm}

The other observable available to the observer is the Hamiltonian $H$, with $H|a,z\rangle=\mathcal E_a|a,z\rangle$ as in \eqref{eq:energy-eigenvalue}. With $\dd\mu(a)=4a^2\dd a$ and $\int\dd\mu(b)\,\delta_\mu(a,b)h(b)=h(a)$, the observer basis satisfies
\begin{equation}
    \langle a,z|b,w\rangle=\delta_\mu(a,b)\,\delta^{(2)}(z-w),
    \qquad
    \Pi_a=\int_{\mathbb C}\!\dd^2z\,|a,z\rangle\langle a,z|,
    \qquad
    \mathbf 1_f=\int_0^\infty\!\dd\mu(a)\,\Pi_a .
\end{equation}
The Hartle--Hawking no-boundary saddle pairs the matter vacuum with the identity on $\mathcal H_f$. We denote the formal density matrix for this state by $\rho_\Omega=|0\rangle_m{}_m\langle0|\otimes\mathbf 1_f/V$. Following \eqref{eq:Phi-sewing}, we write the expectation of an observable $A$ in the invariant algebra generated by $H$ and the $\Phi_s$ as
\begin{equation}
    \operatorname{Tr}(A)=\frac1V\int_0^\infty\!\dd\mu(a)\int_{\mathbb C}\!\dd^2z\,
        \langle a,z|\,{}_m\langle0|A|0\rangle_m\,|a,z\rangle .
\end{equation}
The factor $V$ divides out the volume of the residual isometry orbit in \eqref{eq:boundary-volume}.

\subsection*{Invariant two-point function}

\vspace{-1mm}

Let $|s,z\rangle_m=a^\dagger_{s,z}|0\rangle_m$. Acting on the matter vacuum and an observer state $|i,z_i\rangle$, \eqref{eq:Phis} gives
\begin{equation}
    \Phi_s\bigl(|0\rangle_m\otimes|i,z_i\rangle\bigr)
       =\int_{\mathbb C}\!\dd^2z\,|s,z\rangle_m
          \otimes\mathcal V_{s,z}|i,z_i\rangle \,.
\end{equation}
After the observer projection $\Pi_j$, the annihilation term returns the matter to its vacuum. The single contraction \({}_m\langle0|a_{s,w}a^\dagger_{s,z}|0\rangle_m=\delta^{(2)}(w-z)\) gives
\begin{equation}
    {}_m\langle0|\Phi_s\Pi_j\Phi_s|0\rangle_m
       =\int_{\mathbb C}\!\dd^2z\,
           \mathcal V_{s,z}^\dagger\Pi_j\mathcal V_{s,z}\,.
\end{equation}
Inserting the observer basis then gives the squared matrix element
\begin{equation}\label{eq:app-vertex-norm}
    \operatorname{Tr}(\Pi_i\Phi_s\Pi_j\Phi_s)
       =\frac1V\int_{\mathbb C^3}\!\dd^2z\,\dd^2z_i\,\dd^2z_j\,
          \bigl|\langle j,z_j|\mathcal V_{s,z}|i,z_i\rangle\bigr|^2 .
\end{equation}
This is the sewing rule \eqref{eq:Phi-sewing}. Sewing the vertex to its reflected adjoint pairs the two observer legs by \eqref{eq:completeness} and the matter leg by the antipodal split representation \eqref{eq:split representation-one}. In the contour notation of \eqref{eq:fusion-coeff-theta}, the result is
\begin{equation}\label{eq:app-real-two-point}
    \operatorname{Tr}(\Pi_i\Phi_s\Pi_j\Phi_s)
       =\frac1V\int_{\mathcal C_+}\!\dd^3X\,\dd^3Y\,
         G_i(X,Y)G_j(X,Y)G_s(X,Y)=N_{ijs}\,.
\end{equation}

For higher-point functions, Wick contractions of the bulk matter field specify how to sew the observer vertices. In the crossed four-point diagram of \eqref{eq:OTOC-witten-diagram}, applying the split representation to the six bulk propagators reduces each of the four bulk vertex integrals to a boundary three-point function. After factoring out the four vertex coefficients, the remaining boundary integral is the tetrahedral contraction of four $3j$ symbols, which gives the $\mathrm{SL}(2,\mathbb C)$ $6j$ symbol in \eqref{eq:dS3-6jp-tetra}.

\section{Positivity throughout the strip}
\label{app:analysis-of-F}
\vspace{-1mm}

We work with the heavy-observer amplitude
\[
 F(t)=B(e^t/4M)+B(e^{-t}/4M)-1
\]
at fixed real $s,s'$. 
We use the normalization $B(0)=1$. We show that for sufficiently large $M$, $F(t)$ satisfies
\begin{equation}\label{eq:bound-F}
 |F(x+\i\eta)|\le C(\eta),\qquad
 C(\eta)=\inf_{\substack{\eta_1+\eta_2=2\eta\\|\eta_1|,|\eta_2|<\pi}}
 c_s(\eta_1)c_{s'}(\eta_2),\qquad |\eta|\le\pi/2 ,
\end{equation}
where $c_s(u)=\sinh(2su)/(2s\sin u)$, with continuous values at $s=0$
or $u=0$. The bound is tightest on the real axis. Away from it there
is a useful uniform margin,
\begin{equation}\label{eq:strip-margin}
 C(\eta)\ge 1+\eta^2/3\, .
\end{equation}
Indeed, Euler's product gives $u/\sin u\ge 1+u^2/6$ for $|u|<\pi$.
Multiplying the two factors and using $\eta_1^2+\eta_2^2\ge 2\eta^2$
proves \eqref{eq:strip-margin}.

 With
$\rho(s)=|\Gamma(1+2is)|^{-2}$, the normalized version of
\eqref{eq:B-integral} reads
\begin{equation}\label{eq:normalized-B}
 B(R)=\int \d\nu_s(p)\,\d\nu_{s'}(q)\,J_0(Rpq),\qquad
 \d\nu_s(p)=2\rho(s)\,pK_{2is}(p)^2\,\d p,\qquad \int \d\nu_s=1.
\end{equation}
All momentum integrals run from zero to infinity.
To continue to $Re^{\i\eta}$, choose any split
$\eta_1+\eta_2=2\eta$ as in \eqref{eq:bound-F} and rotate the two momenta
through $-\eta_1/2$ and $-\eta_2/2$. The argument of $J_0$ stays real.
The continued integral is
\begin{align}
 B(Re^{\i\eta})&=\int \d\nu_{s,\eta_1}(p)\,\d\nu_{s',\eta_2}(q)\,J_0(Rpq),
 \label{eq:split-rotation}\\
 \d\nu_{s,u}(p)&=2\rho(s)e^{-iu}pK_{2is}(e^{-iu/2}p)^2\, \d p,\qquad
 \int \d\nu_{s,u}=1,\quad \int |\d\nu_{s,u}|=c_s(u). \nonumber
\end{align}
The last identity is the split representation of the two-point function
at imaginary time. The rotated integral defines the analytic continuation:
one may absorb a further small complex change of $t$ by rescaling both
momenta by $e^{-\delta t/2}$ in the two weights. The resulting integrals
converge locally uniformly by the exponential decay of $K$ in the right
half-plane. Equal rotations also give continuous values at $|\eta|=\pi/2$.

By evenness and complex conjugation it suffices to take $x\ge0$. Put
$R=e^x/(4M)$ and $r=e^{-x}/(4M)$. The large argument $R$ must be kept
exact. Since $-1/2\le J_0(y)\le1$ on the real axis, subtracting $1/4$
centers this interval. Taking the infimum over rotations gives
\begin{equation}\label{eq:bound-growing}
 |B(Re^{\i\eta})-1/4|\le \tfrac34 C(\eta)\,.
\end{equation}

For the other branch $r\le(4M)^{-1}$ uniformly in $x$. Equal rotations
in \eqref{eq:split-rotation} and
$|J_0(y)-1+y^2/4|\le y^4/64$ give
\begin{equation}\label{eq:small-B-uniform}
 |B(re^{-\i\eta})-1+a r^2e^{-2i\eta}|\le b r^4,\qquad
 a=\frac{(1+4s^2)(1+4{s'}^2)}{9}.
\end{equation}
Here $a$ is one quarter of the product of the two second moments,
$\int p^2d\nu_s=2(1+4s^2)/3$. The constant $b$ is independent of $\eta$
and $M$.\footnote{One explicit choice is
$b=1024\,\rho(s)\rho(s')/225$. Indeed,
$|K_{2 \i s}(p e^{\i\eta/2})|\le K_0(p/\sqrt{2})$ on the closed strip,
by the integral representation of $K$. The fourth-moment remainder
then follows from $\int_0^\infty p^5 K_0(p)^2\,\d p=16/15$.}

It remains to compare this correction with the margin
\eqref{eq:strip-margin}. Using
$|1/4+w|\le1/4+\operatorname{Re}w+2|w|^2$ and
$1-\cos(2\eta)\le2\eta^2$, we find
\[
 |B(re^{-\i\eta})-3/4|
 \le \tfrac14-a r^2+(2a^2+b)r^4+2a r^2\eta^2 .
\]
If $(4M)^2\ge\max\{2a+b/a,\,24a\}$, the quartic term is at most
$a r^2$ and the last term is at most $\eta^2/12$. Hence the small branch
is bounded by $(1+\eta^2/3)/4\le C(\eta)/4$. Adding
\eqref{eq:bound-growing} proves \eqref{eq:bound-F} on the closed strip.
This sufficient mass estimate applies to the heavy-observer expression
for $F$, with $e^{|x|}/M$ kept to all orders.

\subsection*{Comment on the MSS bound}
\label{app:screen-mss}
\vspace{-1mm}
We have shown that the OTOC $F(t)$ is bounded in the strip including on its boundaries, and is analytic in the interior. Therefore, one can perform an argument similar to that in \cite{Maldacena:2015waa}. The difference here is that the maximal value of $F(t)$ for given $\mathrm{Im}(t)$ is not at $\rm{Re}(t)=0$, thus the corresponding bound does not bound the Lyapunov exponent. 

We spell out more details here. Let $c = {\rm sup} |F|$ be the maximal value of $F$ within the strip, then the absolute value of $f= F/c$ is bounded by $1$. The conformal map:
\begin{equation}
    z = \frac{1- \sinh t}{1 + \sinh t}\,,
\end{equation}
maps the symmetric half-strip $| {\rm Im}t | \leq \frac{\pi}{2 },\, \mathrm{Re}(t)\geq 0 $ to the disk $|z|\leq 1$. The Schwarz-Pick theorem implies
\begin{equation} \label{eq:SP-bound}
    \frac{|\dd f|}{1 - |f(z)|^2} \leq \frac{|\dd z| }{1- |z|^2}\,.
\end{equation}
If we apply this inequality for $t = x + \i\eta$, we find 
\begin{equation} \label{eq:MSS-bound-1}
    \frac{1}{1 -|f| } \left|\frac{\dd f}{\dd t}\right| \leq \frac{|z(t)^\prime|}{1 - |z(t)|^2}(1+|f|) = \frac{1+|f|}{2}\frac{|\cosh t|}{\sinh x \cos \eta}\,. 
\end{equation}
This bound is not very useful in bounding $f$ at initial real time $x\sim 0$, since the right hand side diverges when $x=0$. Note that $f$ is bounded and analytic in the full symmetric strip for both negative and positive $\mathrm{Re}(t)$, therefore, we can use an alternative map 
\begin{equation}
    z(t) =  \tanh\Big(\frac{t}{2}\Big),
\end{equation}
which maps the entire symmetric strip $\mathrm{Im}t \leq \frac{\pi}{2}$ onto the disk.  The corresponding bound \eqref{eq:SP-bound} for $x=0$ becomes:
\bea \label{eq:MSS-bound-2}
    \frac{\left|f^{\prime}(\i \eta)\right|}{1-f(\i \eta)} \leq \frac{1+f(\i \eta)}{2 \cos \eta}, \quad|\eta|<\pi / 2 .
\eea
One can check this bound is satisfied for $s=s^\prime =1$ and $M=100$. However, this does not bound either the growth or decrease exponent of the initial OTOC.  Indeed, in a small neighborhood containing $x=0$, \, $|\eta| < \pi/2$,  $F \simeq 1$ whereas 
\begin{equation}
    \frac{1}{1-f} = \frac{c}{c- F} >0
\end{equation}
for $c>1$~\footnote{This is always the case for an initially growing OTOC.}. The denominator reads $c-F(i \eta)=(c-1)-(F(i \eta)-1) $.  Therefore, When $|F-1| \ll c-1$, the denominator is set by $c-1$. In this regime the Schwarz-Pick inequality alone gives no bound on the initial exponential growth rate of $F-1$ from its initial value.  In particular, the bound \eqref{eq:MSS-bound-2} is trivially satisfied at $ t = \pm \frac{\i \pi}{2}$ and $t=0$ for $\mathrm{Re}(t)=0$ since $f^\prime =0$  at these points. 

\section{\slt{} identities for the diagrammatic rules}\label{app:sl2c identities}
\vspace{-1mm}
In the main text, we use the split representation  and the Hartle--Hawking vertex identity \eqref{witten diagram identity} to reduce the computation of any invariant observer correlator to a problem in \slt{} representation theory. In this Appendix, we collect the relevant identities underlying the diagrammatic rules \eqref{eq:propagator}-\eqref{eq:bubble} following \cite{Ismagilov2007RacahOperators,Derkachev:2019bcl, Derkachov_2022}, as well as some useful properties of the \slt{} $6j$-symbol. 
We label representations by $\alpha=u-in/2$, with
Plancherel density 
\bea
\mu(\alpha)=4u^2+n^2. 
\eea
We take $u>0$, choosing one
representative of each shadow pair $\alpha,\tilde\alpha=-\alpha$ up to
sets of measure zero. The \slt{} $3j$- and $6j$- symbols are given in \eqref{3j symbol definition} and \eqref{eq:6jsymm} respectively.
In the following, we write
\bea
 \int \d\mu(\alpha)\,f(\alpha)
 \is \frac{1}{2\pi^4} \sum_{n \in \mathbb{Z}}\int_0^\infty \d u\,(4u^2+n^2)\,f(u-\i n/2),\\[1.5mm]
 \delta_\mu(\alpha,\beta)
 \is \frac{2\pi^4}{\mu(\alpha)}\delta_{nm}\delta(u-v) ,
 \quad \beta=v-\frac{\i m}2 .
\eea
The spin sum is over the parity allowed by the two legs being coupled.
For spinless external legs this includes every integer $n$.

\subsubsection*{The open bubble}
\vspace{-1mm}

\par The bubble removal \eqref{eq:TOC removal} follows from the orthogonality of the $3j$-symbols
\begin{equation}\label{eq:3j orthogonality}
\begin{split}
\int_{\mathbb C}\spc {\prod_{i=1}^{2}\dd^2 z_i} \, \biggl(\begin{array}{ccc}
        \tilde{s}_1 & \tilde{s}_2 & \tilde{s} \\
        z_1 & z_2 & z
    \end{array}\biggr)   \biggl(\begin{array}{ccc}
        s_1 & s_2 & s' \\
        z_1 & z_2 & z'
    \end{array}\biggr)  = \delta_\mu(s,s') \delta^{(2)}(z - z') \,.
    \end{split}
\end{equation}
\bea
 \int \d\mu(\alpha)\int_{\mathbb C} \d^2z\,  \biggl(\begin{array}{ccc}
        \tilde{s}_1 & \tilde{s}_2 & \tilde{\alpha}\\
        z_1 & z_2 & z
    \end{array}\biggr)   \biggl(\begin{array}{ccc}
        s_1 & s_2 & \alpha \\
        w_1 & w_2 & z
    \end{array}\biggr) \is \delta^{(2)}(z_1-w_1)\,\delta^{(2)}(z_2-w_2)\,.
\eea
These identities are the distributional inverses to each other. The first
is the bubble-removal rule used for the TOC. Sewing the remaining
legs gives the closed diagram of section \ref{sec:probe:two-point-function}, with the common group volume
divided out as in \eqref{eq:boundary-volume}. 

The $3j$-symbols also satisfy the orthogonality relation
\bea\label{eq:3j-four-symbol-orthogonality}
\frac{1}{V}\int_{\mathbb C}\spc {\prod_{i=1}^{6}\dd^2 z_i} \, \biggl(\begin{array}{ccc}\!m_2 & m_1\! & s \\
        z_1 &\! z_4\! & z_5
    \end{array}\!\biggr)   \biggl(\!\begin{array}{ccc}
        \tilde{m}_2 & m_3 & s' \\
        z_1 &\! z_2 & z_6
    \end{array}\!\biggr)   \biggl(\!\begin{array}{ccc}
         m_2' & \tilde{m}_3 & \tilde{s}' \\
        z_3 & z_2 & z_6
    \end{array}\!\biggr)   \biggl(\!\begin{array}{ccc}
        \tilde{m}_2' & \tilde{m}_1 & \tilde{s} \\
        z_3 & z_4 & z_5
    \end{array}\!\biggr)  \is  \delta_\mu(m_2, m_2') \,.\qquad 
\eea 
This relation is used in section \ref{sec:time-ordered-amplitudes}.

\subsubsection*{The crossing kernel}
\vspace{-1mm}

A four-point partial wave is obtained by sewing along a leg and its shadow,
\bea
 \Psi^{(12)(34)}_\alpha
 =\int_{\mathbb C}\d^2z\, W_{12}^{\alpha}(z_1,z_2;z)
                         W_{34}^{\tilde\alpha}(z_3,z_4;z), \qquad 
 W_{12}^{\alpha}(z_1,z_2;z)
\equiv \biggl(\begin{array}{ccc} s_1 & s_2 & \tilde\alpha\\  z_1 & z_2 & z \end{array}\biggr).
\eea
Pairing $(23)(41)$ in the same way gives the crossed channel
\begin{equation}\label{eq:partial-wave-recoupling}
 \Psi^{(12)(34)}_\alpha
   =\int \d\mu(\beta)\,K_{\beta\alpha}\,
                       \Psi^{(23)(41)}_\beta \, ,\qquad K_{\beta\alpha}=\biggl\{\begin{array}{ccc} s_1&s_2&\beta\\
s_3&s_4&\alpha\end{array}\biggr\} \, .
\end{equation}
The uncrossing \eqref{eq:uncrossing} follows from the above recoupling identity of the $6j$-symbol 
\begin{equation}\label{eq:uncrossing-3j}
\begin{aligned}
&\int_{\mathbb C}\! \d^2 z\,
\biggl( \begin{array}{ccc}
    s_4 & s_1 & s \\
    z_4 & z_1 & z
\end{array}\biggr)
\biggl( \begin{array}{ccc}
    s_2 & s_3 & \tilde{s} \\
    z_2 & z_3 & z
\end{array}\biggr)=
\int \d\mu(\alpha)
\sixj{s_2}{s_3}{\alpha}{s_4}{s_1}{s}
\int_{\mathbb C}\! \d^2 z\,
\biggl( \begin{array}{ccc}
    s_1 & s_2 & \alpha \\
    z_1 & z_2 & z
\end{array}\biggr)
\biggl( \begin{array}{ccc}
    s_3 & s_4 & \tilde{\alpha}\\
    z_3 & z_4 & z
\end{array}\biggr)
\end{aligned}\, .
\end{equation}

\medskip

\subsection*{Symmetries, unitarity, and consistency}

\vspace{-1mm}

In the symmetric form given in equations \eqref{eq:6jsymm}-\eqref{eq:Mellin Barnes symm}, the scalar $6j$-symbol has 
tetrahedral symmetry and is invariant under a shadow reflection of any
leg (up to an overall $\pm 1$ sign in the case of spinning particles). It also is invariant under Regge symmetry. A representative Regge transformation keeps the two opposite channel
labels fixed and sends each of the four external labels $s_i$ to
$\tfrac12\sum_{j=1}^4 s_j-s_i$.

Consistency of the crossings requires the $6j$-symbol to satisfy orthogonality and the pentagon identity. The orthogonality reads
\bea \label{6j orthogonality}
   \int  \d \mu(\alpha) \, \sixj{s_1}{s_2}{\alpha}{s_3}{s_4}{s}_{\mbc}  \sixj{\tilde{s}_1}{\tilde{s}_2}{\tilde{\alpha}}{\tilde{s}_3}{\tilde{s}_4}{\tilde{s}'}_{\mbc} \is \delta_\mu(s, s')\, .
\eea
The pentagon identity instead reads
\bea \label{6j pentagon}
   \int \! \d \mu(\alpha) \sixj{s_1}{s_2}{\alpha}{s_3}{\tilde{s}_4}{s_0}_{\mbc} \sixj{s_1}{\alpha}{s_7}{s_5}{\tilde{s}_6}{s_4}_{\mbc} \sixj{s_2}{s_3}{s_8}{s_5}{\tilde{s}_7}{\alpha}_{\mbc}  \is \sixj{s_0}{s_3}{s_8}{s_5}{\tilde{s}_6}{s_4}_{\mbc} \sixj{s_1}{s_2}{s_7}{s_8}{\tilde{s}_6}{s_0}_{\mbc}\, . \qquad \Large{}_{\strut}^{\strut} 
\eea
Notice that, in both cases, it is crucial that the sum includes spinning states, where the sum runs over either $n \in \mathbb{Z}$ or $n \in \mathbb{Z} + 1/2$ depending on the parity of vertices. Unitarity of the $6j$-symbol would not be satisfied if we were to restrict to spinless particles only.


\bibliographystyle{JHEP}
\bibliography{ref}

@misc{anegawa2023shockwavesdelayhyperfast,
      title={Shock waves and delay of hyperfast growth in de Sitter complexity}, 
      author={Takanori Anegawa and Norihiro Iizuka},
      year={2023},
      eprint={2304.14620},
      archivePrefix={arXiv},
      primaryClass={hep-th},
      url={https://arxiv.org/abs/2304.14620}, 
}

@article{Verlinde:2024zrh,
    author = "Verlinde, Herman and Zhang, Mengyang",
    title = "{SYK correlators from 2D Liouville-de Sitter gravity}",
    eprint = "2402.02584",
    archivePrefix = "arXiv",
    primaryClass = "hep-th",
    doi = "10.1007/JHEP05(2025)053",
    journal = "JHEP",
    volume = "05",
    pages = "053",
    year = "2025"
}

@article{Jackson:2014nla,
    author = "Jackson, Steven and McGough, Lauren and Verlinde, Herman",
    title = "{Conformal Bootstrap, Universality and Gravitational Scattering}",
    eprint = "1412.5205",
    archivePrefix = "arXiv",
    primaryClass = "hep-th",
    doi = "10.1016/j.nuclphysb.2015.10.013",
    journal = "Nucl. Phys. B",
    volume = "901",
    pages = "382--429",
    year = "2015"
}

@article{tHooft:1987vrq,
    author = "'t Hooft, Gerard",
    title = "{Graviton Dominance in Ultrahigh-Energy Scattering}",
    doi = "10.1016/0370-2693(87)90159-6",
    journal = "Phys. Lett. B",
    volume = "198",
    pages = "61--63",
    year = "1987"
}

@article{Verlinde:2026SYK,
    author = "Kim, Dongyeob and Marini, Tommaso and Tietto , Damiano and Verlinde, Herman and Xu, Jiuci",
    title = {Work in progress},
    eprint = "",
    archivePrefix = "arXiv",
    primaryClass = "hep-th",
    doi = "",
    journal = "",
    volume = "",
    pages = "",
    year = ""
}

@article{Verlinde:2026upcoming,
    author = "Kim, Dongyeob and Marini, Tommaso and Tietto , Damiano and Verlinde, Herman and Xu, Jiuci",
    title = {On the geometry of de Sitter worldline correlators},
    eprint = "",
    archivePrefix = "arXiv",
    primaryClass = "hep-th",
    doi = "",
    journal = "",
    volume = "",
    pages = "",
    year = ""
}

@article{Loparco:2023rug,
    author = "Loparco, Manuel and Penedones, Joao and Salehi Vaziri, Kamran and Sun, Zimo",
    title = {{The K{\"a}ll{\'e}n-Lehmann representation in de Sitter spacetime}},
    eprint = "2306.00090",
    archivePrefix = "arXiv",
    primaryClass = "hep-th",
    doi = "10.1007/JHEP12(2023)159",
    journal = "JHEP",
    volume = "12",
    pages = "159",
    year = "2023"
}

@article{Kitaev_2018,
   title={The soft mode in the Sachdev-Ye-Kitaev model and its gravity dual},
   volume={2018},
   ISSN={1029-8479},
   url={http://dx.doi.org/10.1007/JHEP05(2018)183},
   DOI={10.1007/jhep05(2018)183},
   number={5},
   journal={Journal of High Energy Physics},
   publisher={Springer Science and Business Media LLC},
   author={Kitaev, Alexei and Suh, S. Josephine},
   year={2018},
   month=May }

@article{Bousso_2002,
   title={Conformal vacua and entropy in de Sitter space},
   volume={65},
   ISSN={1089-4918},
   url={http://dx.doi.org/10.1103/PhysRevD.65.104039},
   DOI={10.1103/physrevd.65.104039},
   number={10},
   journal={Physical Review D},
   publisher={American Physical Society (APS)},
   author={Bousso, Raphael and Maloney, Alexander and Strominger, Andrew},
   year={2002},
   month=May }

@article{Gibbons:1977mu,
    author = {Gibbons, G. W. and Hawking, S. W.},
    title = {{Cosmological event horizons, thermodynamics, and particle creation}},
    doi = {10.1103/PhysRevD.15.2738},
    journal = {Phys. Rev. D},
    volume = {15},
    pages = {2738--2751},
    year = {1977}
}

@article{Anninos:CosmologicalObservatories,
    author = {Anninos, Dionysios and Galante, Dami{\'a}n A. and Maneerat, Chawakorn},
    title = {{Cosmological observatories}},
    eprint = {2402.04305},
    archivePrefix = {arXiv},
    primaryClass = {hep-th},
    doi = {10.1088/1361-6382/ad5824},
    journal = {Class. Quant. Grav.},
    volume = {41},
    pages = {165009},
    year = {2024}
}

@article{Blommaert:ObserverQuantization,
    author = {Blommaert, Andreas and Tietto, Damiano and Verlinde, Herman},
    title = {{An observer's quantization of 3d de Sitter}},
    eprint = {2606.26241},
    archivePrefix = {arXiv},
    primaryClass = {hep-th},
    year = {2026}
}

@article{Leblond:2002ns,
    author = {Leblond, Frederic and Marolf, Donald and Myers, Robert C.},
    title = {{Tall tales from de Sitter space I: Renormalization group flows}},
    eprint = {hep-th/0202094},
    archivePrefix = {arXiv},
    doi = {10.1088/1126-6708/2002/06/052},
    journal = {JHEP},
    volume = {06},
    pages = {052},
    year = {2002}
}

@article{Hotta:1992qy,
    author = {Hotta, M. and Tanaka, M.},
    title = {{Shock-wave geometry with nonvanishing cosmological constant}},
    doi = {10.1088/0264-9381/10/2/012},
    journal = {Class. Quant. Grav.},
    volume = {10},
    pages = {307--314},
    year = {1993}
}

@article{Aalsma:2020aib,
    author = {Aalsma, Lars and Shiu, Gary},
    title = {{Chaos and complementarity in de Sitter space}},
    eprint = {2002.01326},
    archivePrefix = {arXiv},
    primaryClass = {hep-th},
    doi = {10.1007/JHEP05(2020)152},
    journal = {JHEP},
    volume = {05},
    pages = {152},
    year = {2020}
}

@article{Shenker:2014cwa,
    author = {Shenker, Stephen H. and Stanford, Douglas},
    title = {{Stringy effects in scrambling}},
    eprint = {1412.6087},
    archivePrefix = {arXiv},
    primaryClass = {hep-th},
    doi = {10.1007/JHEP05(2015)132},
    journal = {JHEP},
    volume = {05},
    pages = {132},
    year = {2015}
}

@article{Narovlansky:2025dynamics,
    author = {Narovlansky, Vladimir},
    title = {{Towards a microscopic description of de Sitter dynamics}},
    eprint = {2506.02109},
    archivePrefix = {arXiv},
    primaryClass = {hep-th},
    year = {2025}
}

@article{Goto:2026ipq,
    author = {Goto, Kanato and Milekhin, Alexey and Verlinde, Herman and Xu, Jiuci},
    title = {{Generalized Free Fields in de Sitter from 1D CFT}},
    eprint = {2605.03037},
    archivePrefix = {arXiv},
    primaryClass = {hep-th},
    year = {2026}
}

@article{Hartle:1983ai,
    author = {Hartle, J. B. and Hawking, S. W.},
    title = {{Wave Function of the Universe}},
    doi = {10.1103/PhysRevD.28.2960},
    journal = {Phys. Rev. D},
    volume = {28},
    pages = {2960--2975},
    year = {1983}
}

@article{Sleight:2019hfp,
    author = {Sleight, Charlotte},
    title = {{A Mellin Space Approach to Cosmological Correlators}},
    eprint = {1906.12302},
    archivePrefix = {arXiv},
    primaryClass = {hep-th},
    doi = {10.1007/JHEP01(2020)090},
    journal = {JHEP},
    volume = {01},
    pages = {090},
    year = {2020}
}

@article{BrosEtAl2009,
    author = {Bros, Jacques and Epstein, Henri and Gaudin, Michel and Moschella, Ugo and Pasquier, Vincent},
    title = {{Triangular invariants, three-point functions and particle stability on the de Sitter universe}},
    eprint = {0901.4223},
    archivePrefix = {arXiv},
    primaryClass = {hep-th},
    doi = {10.1007/s00220-009-0875-4},
    journal = {Commun. Math. Phys.},
    volume = {295},
    pages = {261--288},
    year = {2010}
}

@article{Verlinde:1988sn,
    author = {Verlinde, Erik},
    title = {{Fusion rules and modular transformations in 2D conformal field theory}},
    doi = {10.1016/0550-3213(88)90603-7},
    journal = {Nucl. Phys. B},
    volume = {300},
    pages = {360--376},
    year = {1988}
}

@article{Verlinde:2024chords,
    author = {Verlinde, Herman},
    title = {{Double-scaled SYK, chords and de Sitter gravity}},
    eprint = {2402.00635},
    archivePrefix = {arXiv},
    primaryClass = {hep-th},
    doi = {10.1007/JHEP03(2025)076},
    journal = {JHEP},
    volume = {03},
    pages = {076},
    year = {2025}
}

@article{Collier:dS3,
    author = {Collier, Scott and Eberhardt, Lorenz and M{\"u}hlmann, Beatrix},
    title = {{A microscopic realization of $\mathrm{dS}_3$}},
    eprint = {2501.01486},
    archivePrefix = {arXiv},
    primaryClass = {hep-th},
    doi = {10.21468/SciPostPhys.18.4.131},
    journal = {SciPost Phys.},
    volume = {18},
    pages = {131},
    year = {2025}
}

@article{Derkachev:2019bcl,
    author = "Derkachev, S. {\`E}. and Spiridonov, V. P.",
    title = "{The $6j$-symbols for the $SL(2,\mathbb C)$ group}",
    journal = "Teor. Mat. Fiz.",
    volume = "198",
    number = "1",
    pages = "32--53",
    year = "2019"
}

@article{Sleight_2021,
   title={From dS to AdS and back},
   volume={2021},
   ISSN={1029-8479},
   url={http://dx.doi.org/10.1007/JHEP12(2021)074},
   DOI={10.1007/jhep12(2021)074},
   number={12},
   journal={Journal of High Energy Physics},
   publisher={Springer Science and Business Media LLC},
   author={Sleight, Charlotte and Taronna, Massimo},
   year={2021},
   month=Dec }

@article{Di_Pietro_2022,
   title={Analyticity and unitarity for cosmological correlators},
   volume={2022},
   ISSN={1029-8479},
   url={http://dx.doi.org/10.1007/JHEP03(2022)023},
   DOI={10.1007/jhep03(2022)023},
   number={3},
   journal={Journal of High Energy Physics},
   publisher={Springer Science and Business Media LLC},
   author={Di Pietro, Lorenzo and Gorbenko, Victor and Komatsu, Shota},
   year={2022},
   month=Mar }

@article{Harlow:2026pwe,
    author = "Harlow, Daniel and Zhao, Ying",
    title = "{Anti-scrambling and euclidean folds from observer correlators in de Sitter space}",
    eprint = "2607.14215",
    archivePrefix = "arXiv",
    primaryClass = "hep-th",
    month = "7",
    year = "2026"
}

@article{Cui:2026bcd,
    author = "Cui, Wentao and Kolchmeyer, David K.",
    title = "{A de Sitter Anti-Scrambling Algebra}",
    eprint = "2607.13665",
    archivePrefix = "arXiv",
    primaryClass = "hep-th",
    reportNumber = "MIT-CTP/6067",
    month = "7",
    year = "2026"
}

@article{Chen:2026boh,
    author = "Chen, Yiming and Stanford, Douglas and Tang, Haifeng and Yang, Zhenbin",
    title = "{Negative shocks versus static patch holography}",
    eprint = "2607.14042",
    archivePrefix = "arXiv",
    primaryClass = "hep-th",
    month = "7",
    year = "2026"
}

@article{Milekhin:2026tbi,
    author = "Milekhin, Alexey and Narovlansky, Vladimir and Xu, Jiuci",
    title = "{Out-of-time-ordered Correlators in de Sitter Revisited}",
    eprint = "2607.13137",
    archivePrefix = "arXiv",
    primaryClass = "hep-th",
    month = "7",
    year = "2026"
}

@article{Teschner:2012em,
    author = {Teschner, J{\"o}rg and Vartanov, Grigory},
    title = "{6j symbols for the modular double, quantum hyperbolic geometry, and supersymmetric gauge theories}",
    eprint = "1202.4698",
    archivePrefix = "arXiv",
    primaryClass = "hep-th",
    reportNumber = "DESY-12-035",
    doi = "10.1007/s11005-014-0684-3",
    journal = "Lett. Math. Phys.",
    volume = "104",
    pages = "527--551",
    year = "2014"
}

@article{Berkooz:2018jqr,
    author = "Berkooz, Micha and Isachenkov, Mikhail and Narovlansky, Vladimir and Torrents, Genis",
    title = "{Towards a full solution of the large N double-scaled SYK model}",
    eprint = "1811.02584",
    archivePrefix = "arXiv",
    primaryClass = "hep-th",
    doi = "10.1007/JHEP03(2019)079",
    journal = "JHEP",
    volume = "03",
    pages = "079",
    year = "2019"
}

@article{Maldacena:2015waa,
      author         = "Maldacena, Juan and Shenker, Stephen H. and Stanford,
                        Douglas",
      title          = "{A bound on chaos}",
      year           = "2015",
      eprint         = "1503.01409",
      archivePrefix  = "arXiv",
      primaryClass   = "hep-th",
      SLACcitation   = "%%CITATION = ARXIV:1503.01409;%%",
}

@article{Freedman:1998tz,
      author         = "Freedman, Daniel Z. and Mathur, Samir D. and Matusis,
                        Alec and Rastelli, Leonardo",
      title          = "{Correlation functions in the CFT(d) / AdS(d+1)
                        correspondence}",
      journal        = "Nucl.Phys.",
      volume         = "B546",
      pages          = "96-118",
      doi            = "10.1016/S0550-3213(99)00053-X",
      year           = "1999",
      eprint         = "hep-th/9804058",
      archivePrefix  = "arXiv",
      primaryClass = "",
}

@article{Aalsma:2021kle,
    author = "Aalsma, Lars and Cole, Alex and Morvan, Edward and van der Schaar, Jan Pieter and Shiu, Gary",
    title = "{Shocks and Information Exchange in de Sitter Space}",
    eprint = "2105.12737",
    archivePrefix = "arXiv",
    primaryClass = "hep-th",
    month = "5",
    year = "2021"
}

@article{Shenker:2013pqa,
      author         = "Shenker, Stephen H. and Stanford, Douglas",
      title          = "{Black holes and the butterfly effect}",
      journal        = "JHEP",
      volume         = "03",
      year           = "2014",
      pages          = "067",
      doi            = "10.1007/JHEP03(2014)067",
      eprint         = "1306.0622",
      archivePrefix  = "arXiv",
      primaryClass   = "hep-th",
      reportNumber   = "SU-ITP-13-08",
      SLACcitation   = "%%CITATION = ARXIV:1306.0622;%%"
}

@article{Bros:1995js,
    author = "Bros, Jacques and Moschella, Ugo",
    title = "{Two point functions and quantum fields in de Sitter universe}",
    eprint = "gr-qc/9511019",
    archivePrefix = "arXiv",
    reportNumber = "SACLAY-SPH-T-94-160",
    doi = "10.1142/S0129055X96000123",
    journal = "Rev. Math. Phys.",
    volume = "8",
    pages = "327--392",
    year = "1996"
}

@article{Witten:2023xze,
    author = "Witten, Edward",
    title = "{A Background Independent Algebra in Quantum Gravity}",
    eprint = "2308.03663",
    archivePrefix = "arXiv",
    primaryClass = "hep-th",
    month = "8",
    year = "2023"
}

@article{Maldacena:2024spf,
    author = "Maldacena, Juan",
    title = "{Real observers solving imaginary problems}",
    eprint = "2412.14014",
    archivePrefix = "arXiv",
    primaryClass = "hep-th",
    month = "12",
    year = "2024"
}

@article{Chandrasekaran:2022cip,
    author = "Chandrasekaran, Venkatesa and Longo, Roberto and Penington, Geoff and Witten, Edward",
    title = "{An algebra of observables for de Sitter space}",
    eprint = "2206.10780",
    archivePrefix = "arXiv",
    primaryClass = "hep-th",
    doi = "10.1007/JHEP02(2023)082",
    journal = "JHEP",
    volume = "02",
    pages = "082",
    year = "2023"
}

@article{Kolchmeyer:2024fly,
    author = "Kolchmeyer, David K. and Liu, Hong",
    title = "{Chaos and the Emergence of the Cosmological Horizon}",
    eprint = "2411.08090",
    archivePrefix = "arXiv",
    primaryClass = "hep-th",
    reportNumber = "MIT-CTP/5805",
    month = "11",
    year = "2024"
}

@article{Liu_2019,
   title={d-dimensional SYK, AdS loops, and 6j symbols},
   volume={2019},
   ISSN={1029-8479},
   url={http://dx.doi.org/10.1007/JHEP03(2019)052},
   DOI={10.1007/jhep03(2019)052},
   number={3},
   journal={Journal of High Energy Physics},
   publisher={Springer Science and Business Media LLC},
   author={Liu, Junyu and Perlmutter, Eric and Rosenhaus, Vladimir and Simmons-Duffin, David},
   year={2019},
   month=Mar }

@article{Derkachov_2022,
   title={Elliptic hypergeometric function and $6j$-symbols for the {$SL(2,{\mathbb C})$} group},
   volume={213},
   ISSN={1573-9333},
   url={http://dx.doi.org/10.1134/S0040577922100087},
   DOI={10.1134/s0040577922100087},
   number={1},
   journal={Theoretical and Mathematical Physics},
   publisher={Pleiades Publishing Ltd},
   author={Derkachov, S. E. and Sarkissian, G. A. and Spiridonov, V. P.},
   year={2022},
   month=Oct, pages={1406–1422} }

@article{Ismagilov2007RacahOperators,
  author       = {Ismagilov, R. S.},
  title        = {Racah operators for principal series of representations of the group {$\mathrm{SL}(2,\mathbb{C})$}},
  journal      = {Sbornik: Mathematics},
  journaltitle = {Sbornik: Mathematics},
  shortjournal = {Sb. Math.},
  year         = {2007},
  volume       = {198},
  number       = {3},
  pages        = {369--381},
  doi          = {10.1070/SM2007v198n03ABEH003840},
  url          = {http://mi.mathnet.ru/eng/sm1532},
  mrnumber     = {2354280},
  zbl          = {1149.22011},
  scopus       = {2-s2.0-34547843455},
  eprinttype   = {scopus}
}

@article{Narovlansky:2023lfz,
    author = "Narovlansky, Vladimir and Verlinde, Herman",
    title = "{Double-scaled SYK and de Sitter holography}",
    eprint = "2310.16994",
    archivePrefix = "arXiv",
    primaryClass = "hep-th",
    doi = "10.1007/JHEP05(2025)032",
    journal = "JHEP",
    volume = "05",
    pages = "032",
    year = "2025"
}

@article{Anninos_2012,
   title={Static patch solipsism: conformal symmetry of the de Sitter worldline},
   volume={29},
   ISSN={1361-6382},
   url={http://dx.doi.org/10.1088/0264-9381/29/7/075002},
   DOI={10.1088/0264-9381/29/7/075002},
   number={7},
   journal={Classical and Quantum Gravity},
   publisher={IOP Publishing},
   author={Anninos, Dionysios and Hartnoll, Sean A and Hofman, Diego M},
   year={2012},
   month=Mar, pages={075002} }

@article{Mertens_2017,
   title={Solving the Schwarzian via the conformal bootstrap},
   volume={2017},
   ISSN={1029-8479},
   url={http://dx.doi.org/10.1007/JHEP08(2017)136},
   DOI={10.1007/jhep08(2017)136},
   number={8},
   journal={Journal of High Energy Physics},
   publisher={Springer Science and Business Media LLC},
   author={Mertens, Thomas G. and Turiaci, Gustavo J. and Verlinde, Herman L.},
   year={2017},
   month=Aug }

\end{document}